%% file: main.tex
\documentclass[11pt]{article}
\usepackage[a4paper,margin=2.3cm]{geometry}
\usepackage{amsmath,amssymb,booktabs,graphicx,array}
\usepackage[super,sort&compress,comma]{natbib}
\usepackage{setspace,placeins}
\usepackage[font={small,stretch=1.02},labelfont=bf,labelsep=period]{caption}
\usepackage{xcolor}
\usepackage[hidelinks]{hyperref}
\hypersetup{
  pdftitle={Charge and spin inconsistencies limit size extrapolation in machine-learned potentials},
  pdfauthor={Jianrui Geng, Xiao-Ming Cao}
}
\input{jctc_numbers}

\input{nc_numbers_nc}

\newcommand{\Eq}[1]{equation~(\ref{#1})}

\title{Charge and spin inconsistencies limit size extrapolation in machine-learned potentials}
\author{Jianrui Geng$^{1}$ and Xiao-Ming Cao$^{1,2,*}$\\[8pt]
\small $^{1}$State Key Laboratory of Green Chemical Engineering and Industrial Catalysis,\\[-1pt]
\small Centre for Computational Chemistry and Research Institute of Industrial Catalysis,\\[-1pt]
\small East China University of Science and Technology, Shanghai, China\\[3pt]
\small $^{2}$State Key Laboratory of Synergistic Chem-Bio Synthesis,\\[-1pt]
\small School of Chemistry and Chemical Engineering, Shanghai Jiao Tong University, Shanghai, China\\[3pt]
\small $^{*}$Correspondence: \href{mailto:xmcao@sjtu.edu.cn}{\texttt{xmcao@sjtu.edu.cn}}}
\date{}

\begin{document}
\maketitle
\onehalfspacing

\begin{abstract}
\noindent Machine-learned potentials trained on small systems are deployed on large charged and open-shell ones.
Distant fragments keep integer charges and spins, so a model's own fragment energies give the exact energy of separated
assemblies without reference data. All nine public potentials tested violate this, even for accurately described
molecules. Global charge and spin labels add linearly growing errors: two molecules 50~\AA\ apart sharing one hole can
both respond as cations (9~eV; 575~eV for 64). Charge normalization recreates density-functional delocalization
error at least five times the training functional's. These errors grow as single-molecule energies predict
and persist with more data. They misplace holes, collapse fundamental gaps and miss
electrolyte-cluster ionization energies by up to \ecSixtyMissMax~eV even where small clusters agree; a self-consistent defect
model misassigns quartz E$'$ charge states. A prototype with integer fragment states and smooth coupling restores size
consistency and gaps for one excess charge.
\end{abstract}

Machine-learned interatomic potentials (MLIPs) are trained on small systems and deployed on large
ones.\cite{levine2025omol25,wood2025uma,batatia2026polar,anstine2025,kabylda2026so3lrtauri} Foundation models now treat
ions, radicals and charged defects by taking the total charge $Q$ and spin multiplicity $M$ as inputs, which adds a
requirement that can fail without any new local atomic environment: combining the electronic states of separate
fragments into the right global state. When two molecules 50~\AA\ apart share one hole ($Q=+1$), it belongs exactly on
the molecule with the lower ionization potential (IP), and the pair IP equals that monomer IP. A model can violate this rule even when it predicts both molecules accurately.

Exact theory imposes three requirements on charge- and spin-aware potentials, and a fourth on any correction. Size consistency fixes the energy of non-interacting fragments under
global charge and spin conservation. Exact density functional theory (DFT) requires the energy to be piecewise linear in fractional electron number (a mixture of integer-electron states) and flat across degenerate spin states;\cite{perdew1982fractional,perdew1983gap,sham1983gap,vydrov2007,morisanchez2008,morisanchez2009flatplane,cohen2008,cohen2008prb}
violating this spuriously stabilizes fractional charges (delocalization error) and, for many distant fragments, collapses fundamental gaps, the energy to transfer an electron between them.\cite{lundberg2005,ruzsinszky2006,hait2018,morisanchez2008,cohen2008prb} The variational principle requires a model's charges or densities to minimize its own energy, including at fixed electron chemical potential. And a correction must keep the
energy continuous, so that forces remain its gradient.

MLIPs encode electronic states by adding global $(Q,M)$ embeddings to every atom,\cite{levine2025omol25,wood2025uma} normalizing
or equilibrating atomic charges to sum to $Q$,\cite{unke2019physnet,zubatyuk2021,anstine2025,batatia2026polar,rappe1991,ko2021,xie2020bpopnn,ko2025qet} or
learning self-consistent updates.\cite{baldwin2026designspace} Previous work has reported spurious long-range charge transfer in charge equilibration (QEq),\cite{vondrak2025qeq,vondrak2026,nistor2006sqe,chen2007qtpie,verstraelen2013acks2,han2026} distorted dissociation curves
under local charges and global labels,\cite{miller2026} charges misplaced between separated molecules under a global
charge embedding\cite{pegolo2026petrho} and latent-charge gauge and screening artefacts.\cite{ibrahim2026ples} It has
distinguished fixed-point from variational self-consistent designs\cite{baldwin2026designspace} and shown
that explicit electrostatics localizes charge between two separating fragments.\cite{batatia2026polar} These reports
concern particular models and mostly two fragments; whether the failures are inherited from training data or created
by the architecture, and how they grow with system size, has remained open.

Here we test nine public potentials against the exact dissociation limit of their own fragments. For each design, isolated molecules predict how the error grows with fragment number (Fig.~\ref{fig:rules}). Charge-normalized models create rather than inherit delocalization error ($\omega$B97M-V, the functional of their training data, is nearly piecewise linear): holes spread over many distant molecules and gaps collapse (Fig.~\ref{fig:mech}).
In solvated phenol and electrolyte clusters, agreement with reference IPs at small sizes hides compensating errors and
does not persist with size (Fig.~\ref{fig:real}). A self-consistent defect model returns charge states that do not
minimize its own energy (Fig.~\ref{fig:fermi}). More training data does not remove these errors, whereas integer
fragment states do (Fig.~\ref{fig:design}).

\section*{Results}

\subsection*{Isolated molecules predict architecture-specific error growth}
Fragments too far apart to interact keep their own electron numbers, so the exact energy is the lowest sum of isolated integer-charge fragment energies (Methods):
\begin{equation}
E_\infty(Q,S)=\min_{\{q_k\in\mathbb{Z},\,S_k:\ \sum_kq_k=Q;\ S\in\mathcal C(S_1,\dots,S_N)\}}\ \sum_k E(F_k;q_k,S_k),
\label{eq:rule}
\end{equation}
where $E(F;q,S)$ is the lowest energy of fragment $F$ at allowed $(q,S)$ and $\mathcal C$ the total spins reachable by coupling. The test compares the model's energy at 50~\AA, beyond every short-range cutoff, with \Eq{eq:rule} evaluated by the same model (error, model minus limit; Methods), so it needs no reference but cannot detect wrong fragment energies (Supplementary Note~7); $I_k=E(F_k;+1)-E(F_k;0)$ is the model's vertical IP.

\begin{figure}[!tbp]
\centering
\includegraphics[width=0.94\textwidth]{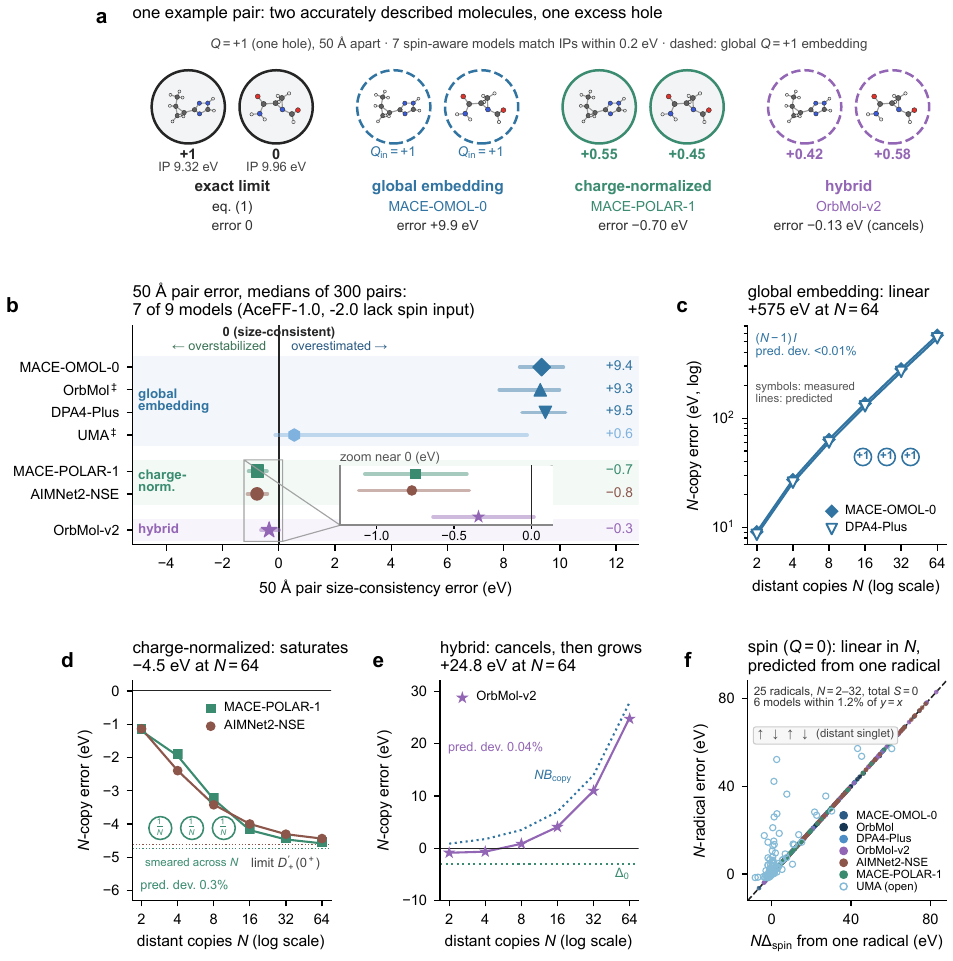}
\caption{\textbf{Isolated molecules predict how each architecture violates the exact limit.} \textbf{a},~Two QM9 molecules 50~\AA\ apart sharing one positive charge ($Q=+1$; $\omega$B97M-V vertical IPs under the first column). The exact integer-charge limit (\Eq{eq:rule}) places the hole on the lower-IP molecule. A global embedding passes $Q=+1$ to both molecules (dashed); charge normalization delocalizes the hole across fragments; hybrid OrbMol-v2 does both, partially cancelling opposing errors. Errors are relative to each model's own integer-charge limit.
\textbf{b},~Signed 50~\AA\ pair errors across \nPairs\ pairs (medians, 10th--90th percentiles), grouped by architecture; inset, expanded scale near zero. $^\ddagger$Whole-system pooling (mean-feature readout in OrbMol; a composition-routed mixture of linear experts in UMA, whose smaller median reflects composition-dependent expert routing and whose errors reach \umaCopiesSixtyFour~eV on 64 identical copies; Supplementary Note~6).
\textbf{c--e},~Median error of $N$ distant copies sharing $Q=+1$ (symbols; copies of the lower-IP molecules of 47 pairs) against single-molecule forward predictions (lines; titles give the median error at $N=64$ of the first model in each legend, with DPA4-Plus \moreDpaReplSixtyFour~eV and AIMNet2-NSE \aimReplSixtyFour~eV; \texttt{pred.\ dev.}, class-wide median relative prediction residual, Supplementary Fig.~20): \textbf{c},~global embedding, $(N-1)I$ (\Eq{eq:broadcast}); \textbf{d},~charge normalization, $N\,D_+(1/N)+E_\mathrm C$ (\Eq{eq:limit}; $D_+$, deviation from piecewise linearity; $E_\mathrm C$, Coulomb energy between copies; dotted, initial slope $D_+'(0^+)$; Fig.~\ref{fig:mech}c); \textbf{e},~hybrid OrbMol-v2, $N\,B_\mathrm{copy}+\Delta_0$ ($B_\mathrm{copy}$, per-copy embedding error; $\Delta_0$, saturated normalization error; dotted).
\textbf{f},~Spin at $Q=0$: error of $N=2$--32 distant copies of each of \spinRadN\ radicals coupled to total spin zero ($M=1$) against $N$ times the singlet-label error $\Delta_\mathrm{spin}$ (singlet- minus doublet-label energy), for the seven spin-aware models (UMA open; dashed, $y=x$; Supplementary Note~10, Fig.~24). The spin-independent AceFF-1.0 and AceFF-2.0, which complete the nine potentials tested, are restricted to closed-shell systems and fail likewise (Supplementary Tables~1, 2, 5); AceFF-1.0 enters \Eq{eq:broadcast} strictly as an architectural check (Supplementary Fig.~20).}
\label{fig:rules}
\end{figure}

Figure~\ref{fig:rules}a applies this test to two QM9 molecules sharing $Q=+1$; all seven spin-aware models match $\omega$B97M-V IPs within 0.2~eV. Yet MACE-OMOL-0 passes $Q=+1$ to every atom, so both molecules respond as
cations; MACE-POLAR-1 normalizes atomic charges over the whole system, spreading
the hole; and hybrid OrbMol-v2 does both, partially cancelling the two errors. The
pair error exceeds the larger monomer IP error in \randAbove/\randTot\ model--pair combinations for \randN\ random pairs
(Supplementary Fig.~34), whereas $\omega$B97M-V obeys \Eq{eq:rule} within \dftMaxAbsStwo~meV across ten pairs. Over all \nPairs\ pairs (Fig.~\ref{fig:rules}b), median signed errors reach \figOneBcMin\ to
\figOneBcMax~eV with global embeddings (MACE-OMOL-0, DPA4-Plus, OrbMol), \compPolar\ and
\compAim~eV under charge normalization and \figOneHy~eV in hybrid OrbMol-v2.

Because these errors stem from single molecules, their growth with the number of fragments is predictable
(Fig.~\ref{fig:rules}c--e). A global embedding copies $Q$ onto every fragment beyond cutoff, so every fragment except $k^\ast$ (charged in the exact limit) responds as a cation (Methods): \begin{equation} \Delta E_\mathrm{emb}=\sum_{k\neq k^\ast} I_k . \label{eq:broadcast} \end{equation} MACE-OMOL-0, DPA4-Plus and AceFF-1.0 obey \Eq{eq:broadcast} within
24~meV up to 64 fragments, giving $(N-1)I$ for $N$ copies (Fig.~\ref{fig:rules}c); OrbMol and UMA follow it for
identical-composition fragments. Charge normalization instead spreads small fractional charges. For $N$ identical copies sharing $Q=+1$, permutation symmetry gives each copy $q_k=1/N$ (Methods). These charges are exact, averaged over which copy holds the hole, but subtracting $N E(0)+I$ leaves
\begin{equation}
\Delta E_N=N\,D_+(1/N)+E_\mathrm{C}+r_N ,
\label{eq:limit}
\end{equation}
where $D_+(q)=E(q)-E(0)-qI$ is the single molecule's deviation from piecewise linearity (charges normalized to
fractional $q$; Methods), $E_\mathrm{C}$ the Coulomb
energy between copies and $r_N\to0$ as the separation grows at fixed $N$. The error saturates (\gridReplSixtyFour\ and \aimReplSixtyFour~eV at $N=64$;
Fig.~\ref{fig:rules}d) at a value the single molecule sets (next section). Hybrid OrbMol-v2 combines both: a global-embedding error $B_\mathrm{copy}$ per copy plus a
saturated normalization error $\Delta_0$, $\Delta E_N\approx N\,B_\mathrm{copy}+\Delta_0+E_\mathrm C$ (\Eq{eq:hybrid}, Methods).
Negative $\Delta_0$ partially offsets the embedding term at small $N$ before linear growth dominates (Fig.~\ref{fig:rules}e). Predictions from isolated molecules match measured errors to \resCopyMeanMeV\ (embedding), \resSpreadMeanMeV\ (normalization) and \resBothMeanMeV~meV (hybrid) on average (Supplementary Fig.~20).

Spin obeys the same logic at $Q=0$: singlet dissociation of ethane or H$_2$O$_2$ yields two doublet radicals, not
singlet fragments, and at 50~\AA\ all seven spin-aware models err by up to \disRadMax~eV, twice each radical's
singlet-label error $\Delta_\mathrm{spin}=E(X;M{=}1)-E(X;M{=}2)$ (Supplementary Table~8). Unlike a charge, zero total spin gives every copy zero spin, which no radical can have, so no copy's error shrinks: for $N=2$--32 radicals coupled to
$S=0$, drawn from \spinRadN\ radicals (Fig.~\ref{fig:rules}f; Supplementary Note~10), \spinLinNword\ of the seven
models err by $N\Delta_\mathrm{spin}$ within \spinLinDevPct\%, reaching \spinErrMax~eV at $N=32$.

\FloatBarrier
\subsection*{Charge-normalized energies favour fractional charges}
\begin{figure}[!tbp]
\centering
\includegraphics[width=0.94\textwidth]{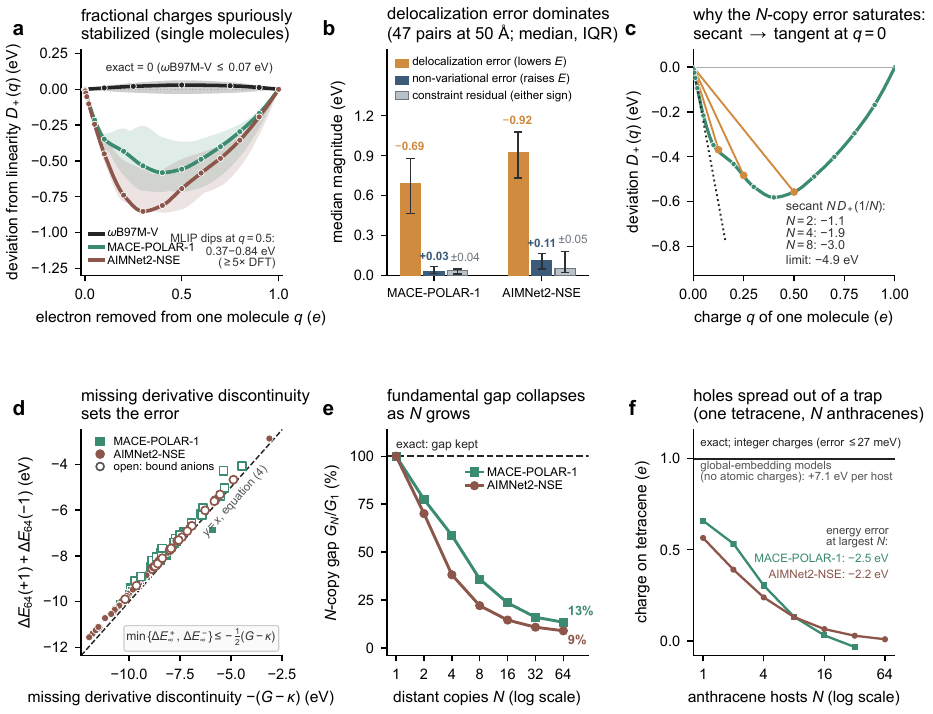}
\caption{\textbf{Charge-normalized energies favour fractional charges.} \textbf{a},~Single-molecule deviation from piecewise linearity $D_+(q)$ in $\omega$B97M-V and constrained-charge scans (Methods): shaded bands span eight tested molecules; smooth monotone cubic curves through measured grid points (dots) show the higher-IP molecule of Fig.~\ref{fig:rules}a (QM9~13755).
\textbf{b},~Decomposition of the native (unmodified model) 50~\AA\ pair error across \nScan\ of the \nPairs\ pairs (bars, median magnitudes, labelled with their signs; error bars, interquartile ranges): delocalization error (orange), non-variational error (slate blue; exceeding twice the constraint residual, our resolution criterion, in \selAboveTwoAim\ (AIMNet2-NSE) and \selAboveTwoPolar\ (MACE-POLAR-1) of \nScan\ pairs; one pair's scan in Supplementary Fig.~35, pairwise plot in Supplementary Fig.~19 and Table~13) and constraint residual (grey; native energy minus the scan energy at the native charges; complementary decomposition, \Eq{eq:decomp}, in Supplementary Figs.~1d, 3d, 4d).
\textbf{c},~Why the $N$-copy error saturates: $D_+(q)$ of the molecule in \textbf{a} (MACE-POLAR-1); the secant to $q=1/N$ has slope $N\,D_+(1/N)$, approaching the tangent $D_+'(0^+)$ (dotted).
\textbf{d},~Sum of 64-copy errors at $Q=\pm1$ against the missing derivative discontinuity $-(G-\kappa)$ (\Eq{eq:sumrule}) and conditional half-gap bound for QM9 molecules (filled) and \accCopyN\ bound-anion acceptors/acenes (open; Supplementary Note~8).
\textbf{e},~Collapse of the $N$-copy fundamental gap $G_N/G_1$ ($E_N(0)$ computed, not assumed additive) across the \accCopyN\ bound-anion molecules, from 100\% at $N=1$ to \gapPolarPct\% (MACE-POLAR-1) and \gapAimPct\% (AIMNet2-NSE) at $N=64$ (medians of per-molecule ratios; exact, dashed black).
\textbf{f},~Charge on one tetracene among $N$ anthracene hosts ($Q=+1$, molecules 50~\AA\ apart) in MACE-POLAR-1 and AIMNet2-NSE; black line, the exact limit (the whole hole on tetracene), which the model's own lowest integer charge assignment (\Eq{eq:rule}) reproduces with energy errors $\leq$\trapPartMaxMeV~meV; numbers, energy errors at the largest $N$; global-embedding models, which predict no atomic charges, err by +\trapBcPerHost~eV per host.}
\label{fig:mech}
\end{figure}

Charge-normalized models conserve total charge, yet every scanned pair in MACE-POLAR-1 and AIMNet2-NSE falls below its
integer-charge limit. For isolated molecules, $\omega$B97M-V stays within 0.07~eV of the exact piecewise-linear energy
(Supplementary Table~11). Both MLIPs, trained on integer charges, match reference IPs within \fracIPdevMax~eV, yet dip \fracHalfCatMin--\fracHalfCatMax~eV below it at $q=0.5$ (Fig.~\ref{fig:mech}a), five or more times the $\omega$B97M-V deviation: the architecture creates this delocalization error. Explicit electrostatics does
not prevent the dip: for linearly responding charges and multipoles, the electrostatic energy bows below its linear
interpolation, and the learned terms fail to cancel it (Supplementary Note~3). Constrained-charge scans, which fix each fragment's charge as constrained DFT does (Methods), separate two errors: the pair's delocalization error, the depth of the scan minimum below the integer-charge limit, and the non-variational error, the energy by which the model's own charges miss that minimum. The first dominates
the pair error (medians \selPricePolar\ and \selPriceAim~eV over \nScan\ pairs in MACE-POLAR-1 and AIMNet2-NSE;
Fig.~\ref{fig:mech}b; Supplementary Table~13); the second adds a median \selChoiceAim~eV in AIMNet2-NSE (up
to \selChoiceAimMax~eV) and, in MACE-POLAR-1, less than pair scans resolve (Supplementary Note~2).

The single-molecule curve also sets the saturation of \Eq{eq:limit}. Each copy's error shrinks as $D_+'(0^+)/N$ while
$N$ copies sum it: $N\,D_+(1/N)$ is the secant slope of $D_+$ at $1/N$ (Fig.~\ref{fig:mech}c), which tends to the
tangent $\Delta E_\infty^+=D_+'(0^+)$ as $N\to\infty$.\cite{morisanchez2008} Exact piecewise linearity requires the
slope at $q=0$ to jump by the fundamental gap $G=I-A$ (electron affinity $A=E(0)-E(-1)$).\cite{perdew1982fractional,perdew1983gap,sham1983gap}
With $D_-(x)=E(-x)-E(0)+xA$ and the model's derivative discontinuity $\kappa\equiv E'(0^+)-E'(0^-)$ in its internal fragment charge,
\begin{equation}
D_+'(0^+)+D_-'(0^+)=-(G-\kappa):
\label{eq:sumrule}
\end{equation}
any missing discontinuity becomes initial-slope error. A smooth network symmetric between spin-up and spin-down charge has $\kappa=0$ (Supplementary Note~3); the small $\kappa$ of both charge-normalized models, \polarKappaPct\% and \aimKappaPct\% of $G$ (medians over \nScanMol\ molecules), is a symmetry-breaking artefact. Their initial-slope errors sum to nearly $G$ (\polarSumTot\ and \aimSumTot~eV vs
$G=\polarSumG$ and \aimSumG~eV; Fig.~\ref{fig:mech}d), including for \accCopyN\ molecules with bound anions ($A>0$; Supplementary Note~8).

Two consequences follow for many non-interacting copies. First, extending a DFT result for distant copies\cite{morisanchez2008,cohen2008prb} to MLIPs, the $N$-copy fundamental gap $G_N=E_N(+1)+E_N(-1)-2E_N(0)$ approaches $\kappa$ rather than $G$: median $G_N$ of the bound-anion molecules
collapses from \gapPolarGone\ to \gapPolarSixtyFour~eV in MACE-POLAR-1 and from \gapAimGone\ to \gapAimSixtyFour~eV in
AIMNet2-NSE at $N=64$ (Fig.~\ref{fig:mech}e; Methods). Second, since $\Delta E_\infty^{+}+\Delta E_\infty^{-}=-(G-\kappa)$ under conditions checked in Methods,
\[
\boxed{\ \min\{\Delta E_\infty^{+},\,\Delta E_\infty^{-}\}\ \leq\ -\tfrac12\,(G-\kappa)}
\]
so whenever $\kappa\ll G$, at least one branch errs by nearly $G/2$.

The same error spreads holes over distinct molecules. A complementary decomposition (Methods) shows why:
\begin{equation}
\Delta E=\underbrace{\sum_k Q_k\,(I_k-I_{\min})}_{\text{IP-mismatch cost }P\,\geq\,0}
+\underbrace{\sum_k D_k(Q_k)}_{\text{fractional-charge error }B}+E_\mathrm{C}+r;
\label{eq:decomp}
\end{equation}
spreading costs $P$ but gains $B<0$, so an integer hole stays only if the IP difference exceeds the energy gained per
unit of charge spread: a median \qmRatioMin--\accRatioMax\ of the fundamental gap (Methods), several eV, far above the pairs' IP differences ($\leq\ipGapMax$~eV). Even above this threshold, a smooth energy curve, lacking the exact derivative discontinuity, has a minimum at the integer-charge limit only if it is flat there; otherwise a small transfer lowers the energy. No tested closed-shell or doublet pair is
flat there from contact to 50~\AA\ (Supplementary Figs.~28--29). The models therefore misassign the oxidation site: across the \nPairs\ pairs,
the higher-IP molecule carries a median \redoxPolarMed\ (MACE-POLAR-1) and \redoxAimMed\ (AIMNet2-NSE) of the hole,
the majority in \redoxPolarWrong\ and \redoxAimWrong\ of the \nPairs, and still \redoxPolarBig\ and \redoxAimBig\ when the IPs
differ by more than 1~eV; the exact share is zero. Spurious transfer grows with the number of distant molecules: one distant water takes
at most \bndIonPairPolarMax~$e$ from an ion in MACE-POLAR-1, negligible in two-fragment tests,\cite{batatia2026polar}
but 63 take up to \bndIonBigPolarMax~$e$ (Supplementary Fig.~27).

In doped organic semiconductors, transport and doping efficiency depend on where the charges
sit.\cite{salzmann2016doping} For one tetracene among $N$ anthracene hosts 50~\AA\ apart, the hole belongs on the lower-IP tetracene. MACE-POLAR-1 and AIMNet2-NSE empty this trap: the charge on tetracene falls from
\trapPolarQone\ and \trapAimQone~$e$ ($N=1$) to \trapPolarQlast\ and \trapAimQlast~$e$ ($N=\trapPolarNlast$ and 64), with
errors approaching \trapPolarErrMax\ and \trapAimErrMax~eV, while global-embedding models err by $\sim$\trapBcPerHost~eV per host
(Fig.~\ref{fig:mech}f). Even at $Q=0$, where exact theory moves no charge, the two models transfer up to \daPolarQmax\ and \daAimQmax~$e$ between distant
neutral donors and acceptors (\daPairs\ pairs; Supplementary Fig.~27a).

\FloatBarrier
\subsection*{Small-cluster agreement does not certify larger clusters}
\begin{figure}[!tbp]
\centering
\includegraphics[width=0.90\textwidth]{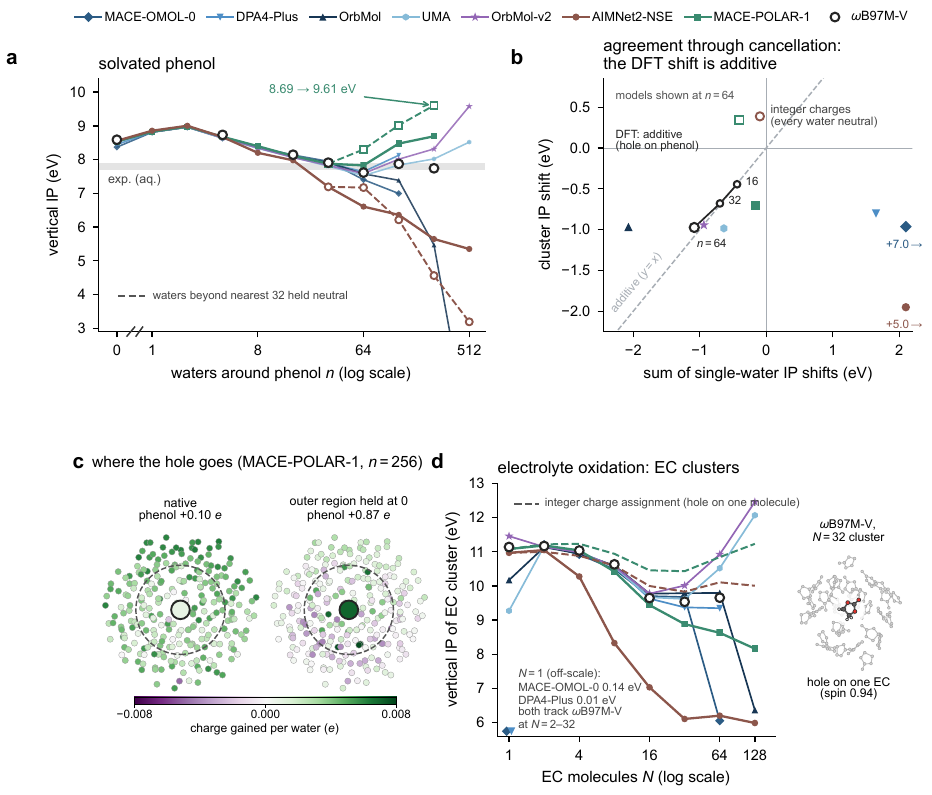}
\caption{\textbf{Small-cluster agreement does not certify larger clusters.} \textbf{a},~Vertical IP of phenol versus water count $n$: MACE-POLAR-1 and AIMNet2-NSE natively (solid) and with waters beyond the nearest 32 held neutral as one region (dashed; a partial constraint, unlike the full integer charge assignment of \textbf{b} and \textbf{d}; arrow, MACE-POLAR-1 at $n=256$, from native to held neutral: the hole returns to phenol as in \textbf{c}, but the IP moves away from $\omega$B97M-V), the other models natively, $\omega$B97M-V to $n=256$ and the experimental aqueous IP (grey band); GPU memory limits MACE-POLAR-1 to $n=256$ and MACE-OMOL-0 and DPA4-Plus to $n=128$; OrbMol drops off-scale to $-0.29$~eV at $n=512$. \textbf{b},~IP shift of the $n$-water cluster from bare phenol against the sum of its $n$ single-water shifts (phenol with one water at its cluster position; models at $n=64$): $\omega$B97M-V (open circles; $n=16$, 32 and 64, joined) follows the additive diagonal; models natively (filled; arrows mark sums beyond the axis) and MACE-POLAR-1 and AIMNet2-NSE with all waters held at zero charge and spin (open; the lowest integer charge assignment). \textbf{c},~Where the hole goes in phenol with 256 waters (MACE-POLAR-1; charge gained per water on ionization, projected onto the phenol ring plane; phenol, large disc shaded from 0 to 1~$e$ and labelled with its charge): natively (left) phenol keeps \clPolarHoleTwoFiftySix~$e$; with the waters outside the nearest 32 (dashed circle) held neutral as one region (right), \clPolarConQMax~$e$; $\omega$B97M-V keeps spin \clDftBigSpin\ on phenol at $n=256$. \textbf{d},~Vertical IP of nested ethylene carbonate (EC) clusters: $\omega$B97M-V (open circles; to $N=64$); MACE-OMOL-0 and DPA4-Plus, computed to $N=64$, give near-zero IPs for the isolated molecule (markers at the lower edge, values in the panel;
Supplementary Table~19); dashed, MACE-POLAR-1 and AIMNet2-NSE with the hole held on one molecule and the others neutral (lowest integer charge assignment; Supplementary Note~11); right, the $N=32$ cluster with the molecule that holds the $\omega$B97M-V hole in colour (others faded, hydrogens omitted). Phenol charges versus $n$, the decomposition of MACE-POLAR-1's IP change and spectator relaxation are in Supplementary Fig.~25; single-water shifts and EC attachment energies in Supplementary Fig.~26.}
\label{fig:real}
\end{figure}

Molecules in solution touch: nested static water clusters around phenol test this regime (Methods). In $\omega$B97M-V the vertical IP
falls from \dftClIPzero\ to \dftClIPmax~eV ($n=0$ to \dftClNmax), and all spin-aware models besides AIMNet2-NSE
agree within \clAgreeMax~eV (Fig.~\ref{fig:real}a), mostly for the wrong reasons. In $\omega$B97M-V the shifts from single
waters at their cluster positions add up to the cluster shift (\mechDftPw\ against \mechDftCl~eV at $n=64$;
Fig.~\ref{fig:real}b): near-additive electrostatics and polarization stabilize a hole that stays on phenol. Only
OrbMol-v2 is additive in the same way. The single-water sums of the other models range from \mechOthPwMin\ to
\mechOthPwMax~eV, yet all but AIMNet2-NSE reach the cluster shift within \mechClAgree~eV, so their agreement comes from
cancelling many-body errors. At $n=64$, MACE-POLAR-1 moves \mechPolarQw~$e$ onto waters whose IP exceeds phenol's by about 4~eV;
at $n=256$ it leaves phenol only \clPolarHoleTwoFiftySix~$e$ of the hole (Fig.~\ref{fig:real}c). Beyond $n=64$, approaching
aqueous droplets,\cite{heitland2026aerosol} the models err by up to \clModelErrTwoFiveSixMax~eV, whereas $\omega$B97M-V moves by at
most \clDftBigShift~eV and keeps the hole on phenol.

Battery electrolyte oxidation limits are often computed on solvent
clusters.\cite{borodin2017electrolyte} In nested ethylene carbonate (EC) clusters cut from a relaxed liquid droplet,
$\omega$B97M-V keeps the hole on one molecule (spin $\geq$\ecDftSpinMin) while the IP falls from \ecDftIPone\ to
\ecDftIPmax~eV ($N=1$ to \ecDftNmax; Fig.~\ref{fig:real}d). Five models (MACE-OMOL-0, DPA4-Plus, OrbMol, UMA, OrbMol-v2) track these IPs within \ecAgreeMax~eV for
$N=2$--\ecDftNmax, although the first four err by more than 1~eV for \preOmolBad, \preDpaBad, \preOrbBad\ and
\preUmaBad\ of ten isolated solvents, including EC for three (Supplementary Table~19). MACE-POLAR-1 does so to $N=\ecPolarSiteUpTo$, but
at $N=\ecDftNmax$ it spreads the hole and falls \ecPolarErrMax~eV low;
AIMNet2-NSE spreads it at every size and falls \ecAimEight~eV low there. At $N=64$ MACE-OMOL-0, UMA and OrbMol-v2 miss $\omega$B97M-V (\ecSixtyDft~eV)
by \ecSixtyMissMin--\ecSixtyMissMax~eV, and at $N=128$ the models span \ecBigMin--\ecBigMax~eV; this spread exceeds typical differences between candidate solvents.

Applied without retraining to MACE-POLAR-1 and AIMNet2-NSE, the lowest integer charge assignment, which holds all but one molecule neutral, puts the hole where $\omega$B97M-V does up to $N=\ecDftNmax$ (elsewhere at 64) but corrects only
AIMNet2-NSE's EC IPs (within \ecPartAimErrAll~eV; Supplementary Note~11): MACE-POLAR-1 overshoots by up to
\ecPartPolarErrAll~eV and climbs with size, and with 64 waters both models raise phenol's IP instead of lowering it
(Fig.~\ref{fig:real}b,d). Integer charges thus stop the spread and expose any stabilization errors it hid.

\FloatBarrier
\subsection*{A self-consistent defect model returns states that do not minimize its own energy}
\begin{figure}[!tbp]
\centering
\includegraphics[width=0.90\textwidth]{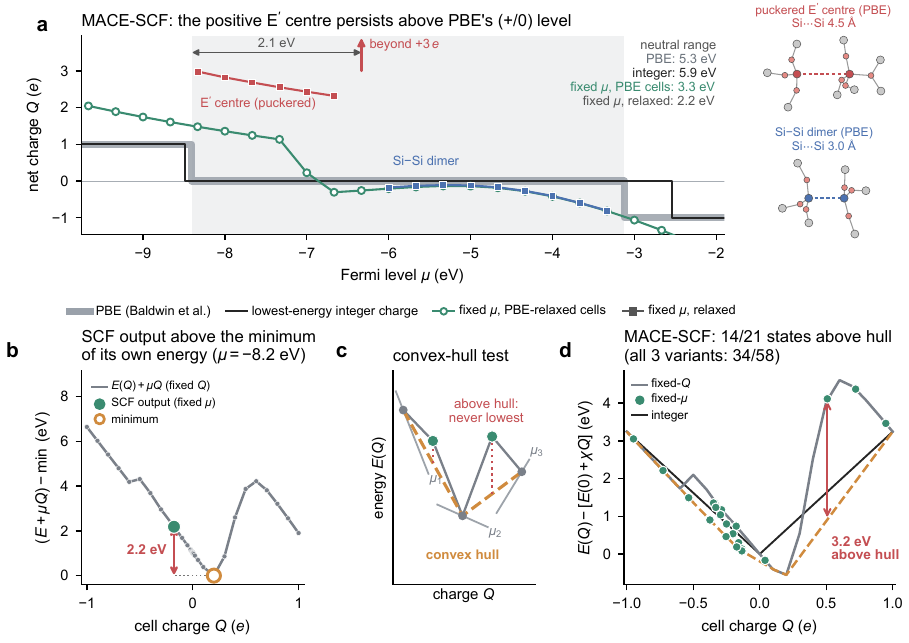}
\caption{\textbf{A self-consistent defect model returns charge states that do not minimize its own energy.} MACE-SCF
fixed-point models of ref.~\citenum{baldwin2026designspace} for oxygen vacancies in $\alpha$-quartz SiO$_2$ (many-body
unless stated); $Q$ is the net charge ($Q>0$ for electron removal) and $\mu$ the electron chemical potential (Fermi
level).
\textbf{a},~Charge state against Fermi level: PBE energies of Baldwin \textit{et al.}'s four relaxed vacancy cells (grey; neutral and
negative vacancy, dimer and puckered positive vacancy), the integer charge of lowest $E(Q)+\mu Q$ on the model's own energies (over the cells and $Q=-1$, 0, $+1$; black), the fixed-$\mu$ SCF output of lowest $E+\mu Q$ on the same
PBE-relaxed cells (green) and the most stable of the four cells relaxed at fixed $\mu$ on the model's own grand potential
(squares; red, puckered E$'$ centre; blue, Si--Si dimer; arrow, stopped beyond $Q=+3$); double arrow, range above PBE's
$(+/0)$ level over which the positive E$'$ centre stays most stable; shading, PBE's neutral range (between its $(+/0)$ and $(0/-)$ levels); right, the puckered
and dimer PBE cells around the vacancy (vacancy Si in the colours above; dashed, Si$\cdots$Si distance); levels carry no
finite-size correction, as in the training data (Supplementary Note~15; one-body models and every relaxation,
Supplementary Figs.~31 and 32).
\textbf{b},~At fixed $\mu=\demoMu$~eV the learned density update returns $Q=\demoQret$ (green), \demoDOm~eV above the
minimum of the model's own grand potential $E(Q)+\mu Q$ at $Q=\demoQpref$ (open orange; grey, $E(Q)+\mu Q$ from
fixed-$Q$ evaluations of the same model).
\textbf{c},~Convex-hull test (schematic): tangents of constant $E+\mu Q$ (grey) touch the lower convex hull (orange
dashed) at its vertices, so states above it never minimize $E(Q)+\mu Q$ for any $\mu$.
\textbf{d},~Tilted energy $E(Q)-[E(0)+\chi Q]$ at fixed $Q$ (grey; $\chi=[E(+1)-E(-1)]/2$), its lower convex hull
(orange), fixed-$\mu$ states with $|Q|\leq1$ (green; points below the grey curve: over $-7.5\lesssim\mu\lesssim-3.8$~eV, fixed-$Q$ evaluation at the same charge converges to a different, higher fixed point; the hull uses all sampled states) and integer states (black); red arrow, maximum height above hull. Heights above the
hull survive an unscreened jellium correction; because periodic vacancy images interact, this tests equilibrium, not
size consistency (Supplementary Note~4). The Fermi level against $-\mathrm dE/\mathrm dQ$ is in Supplementary
Fig.~36.}
\label{fig:fermi}
\end{figure}
Learned self-consistency, the third design, might seem to guarantee lowest-energy charges. Baldwin \textit{et al.}'s MACE-SCF models of oxygen
vacancies in $\alpha$-quartz iterate a learned density update, many-body in one model and one-body in two, to
self-consistency at fixed total charge or Fermi level.\cite{baldwin2026designspace} At fixed total charge, the many-body model localizes a single
charge on one of two vacancies, whereas their global-charge-embedding model, a design also proposed for defect
MLIPs,\cite{wang2026multifidelity} makes both positive at $Q=+1$ (\Eq{eq:broadcast}; Supplementary Fig.~1a), which
puts charged defect pairs and compensation out of reach. Defect charges, however, follow the electron chemical potential (Fermi level) $\mu$,\cite{freysoldt2014rmp} which decides whether vacancies in silicon gate oxides trap holes as positively charged E$'$ centres.\cite{lenahan1984hole} At fixed $\mu$, equilibrium minimizes $\Omega(Q;\mu)=E(Q)+\mu Q$, piecewise linear in $Q$, so a localized defect holds an integer charge between transition levels (where adjacent charges have equal $\Omega$), neutral between $(+/0)$ and $(0/-)$.\cite{freysoldt2014rmp} On Baldwin \textit{et al.}'s PBE-relaxed cells, the many-body model's fixed-$\mu$ output of lowest $\Omega$ is
non-integer at all \sioLevWinN\ Fermi levels inside PBE's neutral range, and the puckered E$'$ centre stays
positive up to \sioLevEpAbove~eV above PBE's $(+/0)$ level (Fig.~\ref{fig:fermi}a), with charges outside its training data ($Q>1$) that
the model's own energy favours (Supplementary Note~15). Relaxation on the model's own
$\Omega$ (Methods) worsens this: the E$'$ centre stays puckered, reaches charges of \sioRlxEpQmin\ to \sioRlxEpQmax~$e$
or beyond, more than the vacancy's two electrons can supply, and remains most stable up to \sioRlxEpAbove~eV above
$(+/0)$. Across models, the neutral range shrinks from \sioLevPbeWin\ to
\sioLevScfWinMin--\sioLevScfWinMax~eV, or \sioRlxWinMin--\sioRlxWinMax~eV after relaxation. Choosing instead the
integer charge of lowest $E(Q)+\mu Q$ on the same energies places the $(+/0)$ level within \sioLevIntPlusMax~eV of
PBE, leaving the \sioLevIntMinusMin--\sioLevIntMinusMax~eV $(0/-)$ error of the model's energies
(Fig.~\ref{fig:fermi}a).

Separately, the returned states are non-variational: unlike Kohn--Sham solutions, a converged neural fixed point $\rho^\ast=\mathcal F_\theta(\rho^\ast)$ need not be
stationary in the model's energy $E_\theta[\rho]$. Because fixed-$Q$ and fixed-$\mu$ evaluations share one energy
function (Fig.~\ref{fig:fermi}b; Methods), the returned charge must minimize $E(Q)+\mu Q$, never rise with $\mu$ and
satisfy $\mu=-\mathrm dE/\mathrm dQ$ wherever $E$ is differentiable. A state strictly above the lower convex hull of
sampled states minimizes $E(Q)+\mu Q$ for no $\mu$ (Fig.~\ref{fig:fermi}c); \sioHullN\ of \sioHullTot\ returned states
with $|Q|\leq1$ lie above it by up to \sioHullMax~eV (Fig.~\ref{fig:fermi}d). The many-body model
violates all three equilibrium conditions and its one-body variants two (Supplementary Figs.~31a, 36).

\FloatBarrier
\subsection*{Integer fragment states, not more data, restore consistency}
\begin{figure}[!tbp]
\centering
\includegraphics[width=0.87\textwidth]{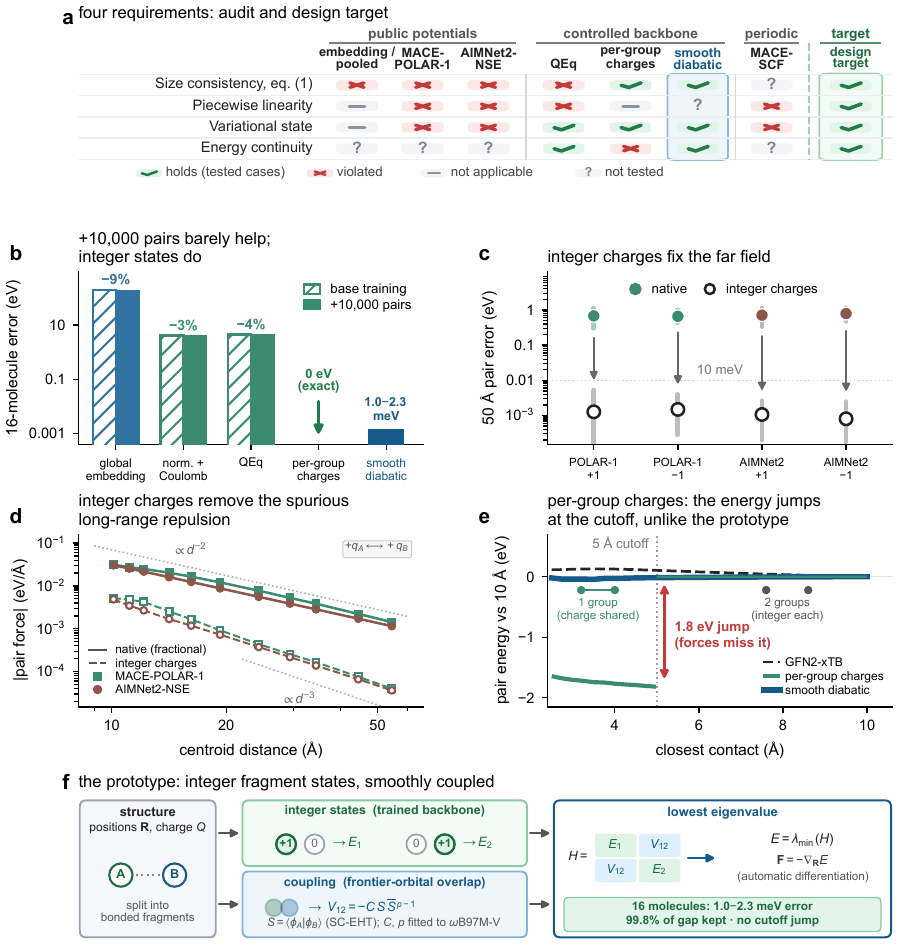}
\caption{\textbf{Integer fragment states, not more data, restore consistency.} \textbf{a},~Audit of the four requirements across six architectures (global embedding/pooled: MACE-OMOL-0, DPA4-Plus, UMA, OrbMol; hybrid OrbMol-v2 fails size consistency and piecewise linearity) and the smooth diabatic prototype. Per-group integer charges pass only between disconnected groups; MACE-POLAR-1 fails the variational test only for ions among 63 distant waters, stopping short of its own energy minimum (Supplementary Fig.~27); periodic MACE-SCF cells cannot test size consistency (vacancy images interact); ---, not applicable (no fractional fragment charges, or no charges to optimize); the prototype's piecewise linearity is untested (its fractional charges arise only near contact). All qualifications: Supplementary Table~14.
\textbf{b},~Controlled backbone (PaiNN, GFN2-xTB; 3-seed means; norm.\ + Coulomb, whole-system charge normalization with learned weights plus Coulomb energy; QEq, charge equilibration): 16-molecule error before (hatched) and after (solid) adding \ctlNaug\ \Eq{eq:rule}-labelled pairs (Supplementary Fig.~12, Table~3); per-group charges give 0~eV and the prototype on the same checkpoints \diabSixteenMin--\diabSixteenMax~meV (per-seed medians).
\textbf{c},~Post-hoc far-field fix without retraining: 50~\AA\ pair error (\nScan\ pairs, $Q=\pm1$; medians and 10th--90th percentiles) natively (filled) vs lowest integer charge assignment (open; meV residual, a finite-separation correction).
\textbf{d},~Pair forces (\forceNpairs\ isolated QM9 pairs, $Q=+1$, medians): native fractional charges (solid) yield spurious $d^{-2}$ repulsion (dotted) far above pairs with integer charges (dashed), which decay as $d^{-3}$.
\textbf{e},~Mean $Q=+1$ pair energy relative to 10~\AA\ (\pathNpairs\ pairs; per-group charges on norm.\ + Coulomb vs GFN2-xTB): the energy jumps by \cutMeanJump~eV at the 5~\AA\ cutoff (\cutPairJumpMin--\cutPairJumpMax~eV per pair), missed by autograd forces (Supplementary Figs.~18, 21); the prototype on the same checkpoints (blue; seed 0) changes by at most \diabJumpMax~eV across the cutoff.
\textbf{f},~The prototype (Methods; Supplementary Notes~13, 16): fragments by a bond-length rule; $H$, Hamiltonian of the two integer-charge states; $S$, overlap of charge-self-consistent extended-H\"uckel (SC-EHT) frontier orbitals; $\bar S$, root-sum-square of its atom-pair terms; $C$ and $p$ fitted to $\omega$B97M-V transfer integrals.}
\label{fig:design}
\end{figure}

To test fixes against the four requirements (Fig.~\ref{fig:design}a) without
backbone confounds, we trained 11 schemes on one PaiNN-type backbone against GFN2-xTB (Methods; Supplementary Note~1).
Adding \ctlNaug\ \Eq{eq:rule}-labelled pairs changed the 16-molecule error (one lower-IP molecule, 15
higher-IP copies) by only $-21$ to $+10$\% across six schemes (three in Fig.~\ref{fig:design}b; Supplementary Table~3):
additive global-embedding models cannot combine accurate IPs with size consistency whatever the training data, because a distant neutral molecule receives its cation's inputs (\Eq{eq:broadcast}), and normalization still splits the hole among all 16.

Between separated fragments, integer charge assignment (\Eq{eq:rule}) removes far-field delocalization by construction, without retraining, cutting MACE-POLAR-1 and AIMNet2-NSE medians by $>$99\% (Fig.~\ref{fig:design}c; Supplementary Table~16) and trap and donor--acceptor errors to
$\leq$\trapPartMaxMeV~meV (Supplementary Note~11). It also restores the $d^{-3}$ decay of forces between distant molecules,
which fractional charges turn into a $d^{-2}$ repulsion (Fig.~\ref{fig:design}d), and cuts cross-fragment force constants
at 50--200~\AA\ from \hesPolarTwoHundred--\hesAimMax\ to $<$10$^{-3}$~eV\,\AA$^{-2}$ (Supplementary Note~12). Assigning integer charges to each cutoff-connected group of atoms creates electronvolt energy jumps at the cutoff that autograd forces miss (Fig.~\ref{fig:design}e).

Integer charges and a continuous potential are nonetheless compatible. In a smooth diabatic
Hamiltonian\cite{wu2007cdftci} (Fig.~\ref{fig:design}f; Methods), each diabatic state puts the excess charge on one covalent fragment and is evaluated by the trained backbone without retraining; states couple through the overlap of extended-H\"uckel frontier orbitals (two parameters fitted to $\omega$B97M-V transfer integrals), which vanishes with distance, keeping distant charges integer; and the energy
is the lowest eigenvalue, so the returned state minimizes its own energy. This removes the cutoff jump (Fig.~\ref{fig:design}e; Supplementary Note~13) while keeping median 16-molecule errors at
\diabSixteenMin--\diabSixteenMax~meV (Fig.~\ref{fig:design}b) and $G_{16}$ at \diabGapPct\% of $G_1$. Evaluated instead with AIMNet2-NSE or MACE-POLAR-1 in EC clusters, it keeps the hole on one molecule, as
$\omega$B97M-V does, and reproduces their integer-charge IPs (Fig.~\ref{fig:real}d), errors included (Supplementary Note~16). The prototype treats one excess charge and no spin,
and its bond-length fragments would merge hydrogen-bonded pairs and split reacting molecules.

\FloatBarrier
\section*{Discussion}
Single-molecule accuracy, charge conservation and self-consistency are distinct from physical consistency.
Charge-normalized potentials create the delocalization error of approximate DFT even when trained on a nearly piecewise-linear functional, whereas global embeddings and non-variational charges cause architectural errors absent from variational quantum mechanics.

Removing global $(Q,M)$ embeddings eliminates the $\Theta(N)$ charge error, and making charges minimize the model's energy eliminates non-variational errors and non-equilibrium fixed points, as variational QEq does on the
controlled backbone (Fig.~\ref{fig:design}a). Size consistency also constrains spin and neutral spectator fragments: fragments coupled
to a singlet must be able to carry their own integer spin states, as broken-symmetry or diabatic spin states do, and
learned charge updates and readouts should take only electrostatic inputs unchanged by a constant shift of the potential,
such as fields or potential differences. MACE-POLAR-1 instead feeds absolute
potentials\cite{han2026,ibrahim2026ples} into its updates, so a neutral TCNQ responds to a distant cation as $1/R$
(Supplementary Fig.~22).

Because the reference solvent shift is near-additive around a localized hole (Fig.~\ref{fig:real}b), architectures
for molecular systems should separate intramolecular polarization from intermolecular charge transfer: integer
(diabatic) fragment charges,\cite{dapp2013redoxsqe} each fragment free to polarize through induced multipoles, and charge-transfer states mixed
only through explicit couplings. Three routes lead there: (i) smooth diabatic coupling (empirical valence bond,
distance-attenuated charge models, or fragment-constrained
QEq\cite{warshel1980evb,chen2007qtpie,verstraelen2013acks2,peeketi2026fqeq,farmer2026ncqeq}), as in our
prototype, whose coupling follows signed orbital overlap, including symmetry nodes that per-atom charges miss (Supplementary Notes~14, 16); (ii) piecewise-linear
fractional-electron training\cite{kirkpatrick2021dm21} with subsystem-level discontinuities, since smoothing the discontinuity over a width
$\varepsilon$ defers failure to $\sim1/\varepsilon$ fragments (\Eq{eq:limit}); or (iii) minimal-basis or neural
tight-binding layers that generate discontinuities from orbital occupations.

Until then, four checks (implemented in \texttt{comptest}; Supplementary Table~14) expose violations of these
requirements before deployment: (1)~isolated-molecule IPs
and electron affinities of every species against a reference; (2)~$N$ decoupled copies at $Q=\pm1$ and singlet-coupled radicals, whose exact energies need no reference
(Figs.~\ref{fig:rules}, \ref{fig:mech}); (3)~in condensed phases, native energies and fragment charges against
fragments held at integer charge, since spurious transfer can mimic accuracy (Fig.~\ref{fig:real}); and (4)~for decoupled
fragments, native energies against the lowest integer charge assignment (Fig.~\ref{fig:design}c).

These tests use mostly fixed-geometry fragments, two molecular clusters and one
periodic defect system with DFT references. Static clusters stand in for liquid ensembles and
vertical IPs for oxidation potentials, which also involve relaxation and electrode
interfaces;\cite{borodin2017electrolyte,peljo2018homolumo} condensed-phase dynamics and constant-potential free energies
remain open.

Before potentials trained on small systems are extrapolated to large charged or open-shell ones, accuracy benchmarks
should be paired with reference-free consistency tests, and learned charges should minimize the model's own energy.

\FloatBarrier
\section*{Methods}

\paragraph{Models.} MACE-OMOL-0 (extra large; global charge and spin embeddings)\cite{levine2025omol25,batatia2022mace}
and MACE-POLAR-1-M (hereafter MACE-POLAR-1; charge and multipole densities with a Fukui-weighted normalization in each
spin channel)\cite{batatia2026polar} were evaluated with mace-torch 0.3.17 in double precision, AIMNet2-NSE (atomic
charges of each spin channel rescaled to the channel totals, plus a Coulomb term; $\omega$B97M model, ensemble member
0)\cite{zubatyuk2021,anstine2025} with aimnet 0.2.6, OrbMol and OrbMol-v2 with orb-models
0.7.0,\cite{rhodes2025orbv3,orbmolv2card} AceFF-1.0 and AceFF-2.0 with torchmd-net 3.1.0,\cite{farr2026aceff} DPA4-Plus
with DeePMD-kit 3.2.0\cite{li2026dpa4,dpa4card} and UMA (uma-s-1p2p1, OMol task) with fairchem-core
2.21.0,\cite{wood2025uma} each with its documented charge and multiplicity inputs (checkpoints, precision checks and
readouts in Supplementary Note~6). UMA embeds the global charge and spin and mixes linear experts routed by element
embeddings averaged over the atoms plus one empty entry, so its routing depends on the number of atoms as well as on the
composition. The AceFF models take no spin input (the AceFF-1.0 checkpoint was trained with the spin input of its TensorNet
architecture switched off), so odd-electron ions lie outside their scope;\cite{farr2026aceff}
their closed-shell tests do not. Calculations ran on NVIDIA V100 GPUs or CPUs.

\paragraph{Fragment tests.} The test set consists of \nPairs\ pairs of QM9 molecules\cite{ramakrishnan2014qm9} drawn at
random (fixed seed) from the held-out molecules of the 4,000-molecule controlled-backbone set (RDKit conformers relaxed
with MMFF94\cite{rdkit,halgren1996mmff}; Supplementary Note~1), in random relative orientations with closest contacts
of 10 or 50~\AA, beyond every model's short-range graph
cutoff; at 50~\AA\ two half charges repel by 0.07~eV, and larger separations change $S_2$ only by this repulsion
(Supplementary Note~2). Neutral molecules are singlets and their $\pm1$ ions doublets, at the fixed MMFF geometries. In
\Eq{eq:rule}, $\mathcal C$ contains the total spins to which the fragment spins couple ($|S_A-S_B|\leq S\leq S_A+S_B$
for two fragments); for unrestricted references, which fix the spin projection, the condition becomes $\sum_km_k=M_S$,
which gives the same limit for the singlet and doublet fragments tested here. Degenerate fragment states can be combined
into states with fractional charge expectations without lowering the energy;\cite{perdew1982fractional} \Eq{eq:rule}
fixes the energy, not the state. The four requirements (Fig.~\ref{fig:design}a) are distinct but not logically
independent: for strictly additive fragments, exact piecewise linearity with variational charges implies size consistency. The neutral test is $S_1=E(A\sqcup B;0)-E(A;0)-E(B;0)$, the charged test is
$S_2=E(A\sqcup B;\pm1)-\min[E(A;q_A)+E(B;q_B)]$ over integer charge assignments with one charged fragment ($S_2-S_1$ isolates the
charging-energy error), and the spin test uses the same pairs at $Q=0$ and $M=3$. Assignments with an extra ion pair cost
$I_X-A_Y$ of the model, at least \dispMargin~eV over the multicharge-test molecules for the charge-normalized models and
OrbMol-v2, so their lowest assignment holds one charge; the global-embedding models give some molecules negative IPs
(MACE-OMOL-0 down to \omolMinIP~eV), so their signed errors are lower bounds. For $N$-fragment systems, a lower-IP
molecule $H$ was combined with $N-1$ copies of its higher-IP partner (spectators) or of itself (copies), at least
50~\AA\ apart on a line ($N\leq8$) or a cubic grid ($N\leq64$), for 47 parent pairs with \nHolders\ distinct hole-holding molecules $H$; for the charge-normalized models, copies were also computed at $Q=-1$. The $\omega$B97M-V pair check used ten
pairs, the eight with the smallest MACE-POLAR-1 IP differences and two controls, and the IP comparison used the
molecules of \randN\ randomly drawn pairs (Supplementary Note~5).

\paragraph{Constrained-charge scans.} In MACE-POLAR-1 and AIMNet2-NSE the whole-system normalization of each spin channel was replaced by normalization within each fragment to prescribed fragment charges (the analogue of constrained DFT\cite{wu2005cdft}); nothing else, including the electrostatics over the
whole system, was changed, and the modified models reproduce the unmodified energies and separately computed integer
fragments (Supplementary Note~2). Single molecules were scanned as one fragment with a fractional target $q$. The scans cover \nScan\ pairs stratified by the IP difference (\nScanMol\ distinct
molecules), with a 0.1-$e$ grid for $-1\leq q\leq1$, dense grids down to $|q|=10^{-3}$, and the pair energy against the charge moved between the molecules. $G=I-A$ comes from integer states, $D'_\pm(0^+)$ and $\kappa$ from quadratic fits of the dense scans for
$|q|\leq0.02$, and curvatures from fits of $D(q)\approx-c\,q(1-q)$. Moving a fraction $t$ of the charge from the
lower-IP fragment $H$ to a partner $S$ whose IP is higher by $\Delta I$ lowers the energy if
$t\,\Delta I+D_H(1-t)+D_S(t)<0$, so spreading is favoured whenever $\Delta I$ lies below the localization threshold
$\Delta I_c=\sup_{0<t\leq1}[-D_H(1-t)-D_S(t)]/t$. Because $D_H<0$ between the integers, $\Delta I_c\geq-D_S'(0^+)$, and
by \Eq{eq:sumrule} the localization thresholds of two copies of a molecule for removing and for adding charge together
exceed $G-\kappa$ when $D_\pm\leq0$ near 1 on both branches. At a separation $R$ the repulsion of the fractional charges,
$k_\mathrm e\,t(1-t)/R$, lowers the threshold by at most $k_\mathrm e/R$, 0.29~eV at 50~\AA.

In \Eq{eq:decomp}, the fragment charges $Q_k\in[0,1]$ sum to one and are those of the native model (0.08--0.92~$e$),
Coulomb energies are those of point charges at the fragment centroids, and $r$ is the remainder (90th percentile of its
magnitude \dmAimResHi\ and \dmPolarResHi~eV for AIMNet2-NSE and MACE-POLAR-1, whose native outputs also move charge between the spin channels); for AIMNet2-NSE the electrostatic contribution is the Coulomb energy of its predicted
charges. The pair path moves a charge $t$ from the lower-IP molecule to its partner at $Q=+1$: its start is the
integer-charge limit $E_\mathrm{ref}$, its minimum the energy-preferred state $E_\mathrm{pref}$, and its value at the
partner's native charge $E_\mathrm{path}(t_\mathrm{nat})$. The native error splits exactly into the pair's delocalization error $E_\mathrm{pref}-E_\mathrm{ref}$, the non-variational error $E_\mathrm{path}(t_\mathrm{nat})-E_\mathrm{pref}\geq0$
and the constraint residual $E_\mathrm{nat}-E_\mathrm{path}(t_\mathrm{nat})$; twice its magnitude serves as an
empirical diagnostic threshold, not a bound (Supplementary Note~2 and Table~13).

\paragraph{Molecules with bound anions.} \accN\ electron acceptors and acenes (quinones, cyano- and nitro-substituted
molecules, TCNE, TCNQ, F$_4$-TCNQ, azulene and anthracene to pentacene; Supplementary Table~9) were built from SMILES
with RDKit, relaxed with MMFF and scanned like the QM9 molecules (integer end points reproduce the unconstrained
energies to $10^{-11}$~eV); the localization threshold of two copies is $\sup_{0<t\leq1}[-D(1-t)-D(t)]/t$ on each
branch.

\paragraph{Predicted error growth.} All predictions use isolated molecules only. Under global embeddings each fragment that should stay neutral adds $E(F_k;Q,M)-E(F_k;0,m_k)$, its IP only when the global labels describe its cation. For global-embedding models the prediction is \Eq{eq:broadcast} with the model's own IPs; OrbMol and UMA are excluded because their global
pooling and routing are not additive for unlike fragments. \Eq{eq:broadcast} needs only that the energy beyond the
cutoff is a sum of fragment energies and that every fragment receives the labels of the whole system; it is relative to the integer-charge limit with one hole and bounds the signed error from below when negative model IPs permit lower charge assignments. For the charge-normalized models the prediction is $N\,D(1/N)$ from the constrained scan of the molecule
plus the point-charge Coulomb energy between copies, whose charges $1/N$ follow from symmetry, which a deterministic
normalization imposes on identical copies. The remainder $r_N$ of \Eq{eq:limit} (the polarization of each copy by the
others and any non-additivity of the model) is not predicted; the finite-$N$ prediction residuals of
Fig.~\ref{fig:rules}c--e quantify it (Supplementary Note~9). The limit does not require equal charges: if $|D''|\leq L$
on $(0,\max_iq_i]$, the error deviates from $D'(0^+)$ by at most $L/2N_\mathrm{eff}$ with
$N_\mathrm{eff}=(\sum_iq_i^2)^{-1}$, so it approaches $D'(0^+)$ whenever the largest fragment charge vanishes
(Supplementary Note~9). The bound in Results combines these limits for both signs of the charge with \Eq{eq:sumrule}:
two numbers that add up to $-(G-\kappa)$ cannot both exceed $-(G-\kappa)/2$. It therefore requires one-sided derivatives
of $E(q)$ at $q=0$ ($D_+'(0^+)=E'(0^+)-I$ and $D_-'(0^+)=A-E'(0^-)$), additive identical fragments, an optimal single-charge assignment over $\{-1,0,+1\}$ ($G>0$; integer convexity over $\mathbb Z$ is checked in Supplementary
Note~7) and fragment charges of the sign of $Q$ with vanishing maximum. OrbMol-v2 normalizes per-atom latent charges
to the total charge while the labels condition every atom. Holding the latent charge of one molecule at $q$ while the
labels stay those of the cation gives its energy $e(Q,q)$ (Supplementary Note~6), and for $N$ copies
\begin{equation}
\Delta E_N=N\,[e(1,1/N)-e(0,0)]-I+E_\mathrm C=N\,B_\mathrm{copy}+\Delta_0+E_\mathrm C+O(1/N),\qquad B_\mathrm{copy}=e(1,0)-e(0,0),
\label{eq:hybrid}
\end{equation}
with $\Delta_0=\partial_qe(1,0)-I$ and $E_\mathrm C$ kept explicitly, because on a grid it decays only as about
$N^{-1/3}$; Fig.~\ref{fig:rules}e uses the full first form (Supplementary Note~6).

\paragraph{Heterogeneous assemblies and spectators.} Sets of $N=4$ to 64 distinct molecules drawn from the \hetMol\
molecules of the scanned pairs (fixed seed) were placed on the 50~\AA\ grid at $Q=+1$; errors are relative to the
model's own lowest integer charge assignment. The forward prediction minimizes $\sum_k[E_k(q_k)-E_k(0)]+E_\mathrm C(\{q_k\})$,
which contains the IP terms through $E_k(q)-E_k(0)=qI_k+D_k(q)$, with $E_k(q)-E_k(0)$ the monotone piecewise-cubic
interpolant of the isolated scan of molecule $k$ and point charges at the centroids, over $0\leq q_k\leq1$ with
$\sum_kq_k=1$ (signed variant $-1\leq q_k\leq1$; Supplementary Note~9); subtracting $I_{\min}$, the lowest IP of the
set, gives the predicted error. For the spectator scans, a
TCNQ or p-benzoquinone cation or anion was placed with a neutral TCNQ, p-benzoquinone or water at closest contacts of
20--400~\AA, the spectator held at zero charge and spin by the per-fragment constraint; $\delta(R)$ is the pair energy
minus the two isolated fragment energies at centroid distance $R$, and $c$ is the median of $\delta R$ over
$R>100$~\AA. To separate charge from spin, the cation or anion charge of TCNQ was also placed in either spin channel,
against an isolated ion with the same channel, with a TCNQ, p-benzoquinone or water spectator (50--400~\AA). For cluster additivity, every water of the 512-water cluster was evaluated alone with phenol at its cluster
position (phenol at charge and spin $(1,1)$ or $(0,0)$, the water at $(0,0)$), and the IP shifts were summed over the
waters of each nested cluster.

\paragraph{Spin.} For the dissociation curves of ethane and H$_2$O$_2$ (singlet and triplet, $Q=0$, up to 50~\AA) the
predicted pair error is twice the singlet-label error $E(X;0,M)-E(X;0,2)$ for X = CH$_3$ or OH, with $M=1$ (a singlet label, which a radical's electron count forbids) for the singlet of every spin-aware model and $M=3$ for the triplet of the global-embedding models. In the spin scans the two spin-channel charges of one radical were set to
$(s/2,-s/2)$, $-1\leq s\leq1$, at total charge 0; $s=1$ and $s=0$ reproduce the unconstrained doublet and singlet
energies. Each of the \spinRadN\ benchmark radicals is a closed-shell parent with one hydrogen removed from the radical
centre, at the parent geometry; $N=2$ to 32 copies on the 50~\AA\ grid were evaluated at $M=1$ (and $N=2$ at $M=3$)
against $N$ doublets, and $N$ closed-shell parents at $Q=0$ and $M=1$ against $N$ isolated molecules (Supplementary
Note~10).

\paragraph{Forces and relaxation.} For \forceNpairs\ scanned pairs spanning IP differences of 0.01--3~eV, fragment $B$
was moved along the centroid axis to closest contacts of 5--50~\AA, and
$F=\tfrac12(\mathbf F_B-\mathbf F_A)\cdot\hat{\mathbf u}$ was evaluated at $Q=+1$, natively and with the charge
constrained on the lower-IP fragment; power laws were fitted over closest contacts of 15--50~\AA. The same pairs at
50~\AA\ and their isolated fragments were relaxed with the FIRE optimizer to residual forces below 0.01~eV/\AA, starting from the model's own relaxed integer-charge limit; $s=\langle\mathbf x-\mathbf x_0,\mathbf x_+-\mathbf x_0\rangle/|\mathbf
x_+-\mathbf x_0|^2$ locates each relaxed fragment on the path from its neutral minimum $\mathbf x_0$ to its cation
minimum $\mathbf x_+$ in the same model (not DFT geometries), and the root-mean-square deviation per atom from that path
is the displacement off it. For the mechanical coupling, the nitrile carbon and nitrogen atoms of a neutral TCNQ
50, 100 or 200~\AA\ (centroid distance) from an F$_4$-TCNQ anion ($Q=-1$) were displaced along their symmetric stretch (unit norm,
$\pm0.005$ and $\pm0.01$~\AA), and the central difference of the forces on the F$_4$-TCNQ atoms, with their mean
removed, gives one column of the cross-fragment Hessian, natively, with integer fragment charges and natively at $Q=0$.

\paragraph{Realistic systems.} One cluster of phenol with 512 waters was built by packing waters around phenol (one water
per 29.9~\AA$^3$, random orientations) and relaxing with MACE-OFF23 (medium)\cite{kovacs2025maceoff} for 400 FIRE steps
at $Q=0$; the cluster with $n$ waters keeps the $n$ waters whose oxygen atoms are closest to phenol, and three further
clusters were built in the same way. The same geometry was used at $Q=0$ and $+1$. The charge left on phenol is the
change of its summed atomic charges on ionization, and the spin on phenol is the cation spin summed over its atoms.
MACE-POLAR-1 and AIMNet2-NSE were also evaluated with phenol and its 32 nearest waters as one region (channel targets
$(0,0)$ at $Q=0$ and $(1,0)$ at $Q=+1$) and the outer waters as a second region at $(0,0)$, and the MACE-POLAR-1 IP was
split into the model's own energy outputs. Closed-shell ions with distant waters, dissociating ion pairs, label
responses and charges $-2$ to $+2$ for the multicharge test are described in Supplementary Note~7.

\paragraph{Single-water references, electrolyte clusters, traps and neutral pairs.} For the decomposition of the
phenol--water IP, phenol was paired with each of \mechNdimer\ waters at its cluster position (the 64 nearest and every
fourth of the next 192) and computed at $Q=0$ and $+1$ in $\omega$B97M-V and natively with every model; the single-water
shift is the change of the IP from that of bare phenol. The ethylene carbonate (EC) droplet (230 molecules at the
liquid density, 110.8~\AA$^3$ per molecule, random orientations) was relaxed with MACE-OFF23 for 400 FIRE steps; nested
clusters keep the $N$ molecules whose centres of mass are closest to a central molecule ($N=1$ to 128), and vertical IPs
and attachment energies use $Q=\pm1$ ($M=2$) at the neutral geometry.
The isolated-molecule check uses the
solvents and aromatic controls of Supplementary Table~19 at RDKit/MMFF geometries. For the trap test, one tetracene and
$N$ anthracene hosts ($N=1$ to 64) were placed on the 50~\AA\ grid at $Q=+1$ ($M=2$); the exact limit puts the hole on
tetracene, whose IP is the lower one in every model. All \daPairs\ pairs of the \accN\ molecules with bound anions were
evaluated at $Q=0$ ($M=1$) 50~\AA\ apart, where no pair has an ion-pair state below the neutral one.

\paragraph{Reference calculations.} All references use $\omega$B97M-V,\cite{mardirossian2016} the functional of the OMol25 dataset,\cite{levine2025omol25} with def2-TZVPD\cite{rappoport2010} for molecules and pairs and def2-SVPD for the
water and EC clusters; def2-SVPD raises the IPs of the twelve isolated molecules of Supplementary Table~19 by
\basisOffMin--\basisOffMax~eV, far below the size-dependent errors. ORCA 6.1\cite{neese2025orca6} (RIJCOSX; Hirshfeld
populations) was used for the ten cationic pairs, the molecules with bound anions and the phenol--water systems to $n=\dftClNmax$, and
GPU4PySCF 1.9.3\cite{li2025gpu4pyscf,wu2025gpu4pyscf} (a GPU extension of PySCF;\cite{sun2020pyscf} density fitting or exact integrals;
Mulliken populations) for fractional occupations, the random pairs, the isolated solvents, the EC clusters and phenol with 128 and 256
waters; for
molecules computed in both codes, IPs and electron affinities agree to within 1~meV, and the phenol--water cluster IPs to within \xcodeClMaxMeV~meV up to $n=\dftClNmax$ (Supplementary Table~20 lists every reference set). GPU4PySCF ions were started from the converged neutral density, because the default atomic guess
converged to excited ionic states for some molecules and small EC clusters; at $N=\ecDftNmax$ the hole was also started on chosen molecules, which lowered the cation energy by \ecSiteBaseAbove~eV, and at $N=64$ it was started on the molecule holding the highest occupied neutral orbital and on the one charged in MACE-POLAR-1's lowest integer charge assignment (Supplementary Note~11). The lowest converged state is reported. The ten pairs (the eight with the smallest MACE-POLAR-1 IP differences and two controls) were started from the default
guess and from merged fragment orbitals with the charge on either fragment and tested by an SCF stability analysis
(Supplementary Note~5). End slopes follow from Janak's theorem,\cite{janak1978} $D'(0^+)=-\epsilon_\mathrm{HOMO}-I$
for the neutral molecule and $D'(1^-)=-\epsilon_\mathrm{LUMO}-I$ for the emptied spin orbital of the cation, and give
the local criterion $g_0=D_H'(1^-)-D_S'(0^+)$, the limit $t\to0$ of the quotient that defines $\Delta I_c$; the pair
check was repeated with $\omega$B97M-D3(BJ)/def2-TZVPP, the level of the AIMNet2 $\omega$B97M training data.\cite{anstine2025}
Fractional-charge curves of eight molecules used fixed fractional occupations (Supplementary Note~5).

\paragraph{Periodic tests.} The models and settings of Baldwin \textit{et al.}\cite{baldwin2026designspace} were used as
published (Supplementary Note~4). The models were trained at $Q=-1$, 0 and $+1$ only; the released code also
converges at a fixed Fermi level (its constant-chemical-potential mode), which all fixed-$\mu$ results use. In the code (mace-scf 0.4.4), the energy of a converged state is, in both modes, the
sum of the local energies of the backbone, the local electron energy and the Coulomb energy of the density (and a
field--dipole term, zero here); the Fermi level enters only as an input feature of the learned density update, which is
linearly mixed until it stops changing. The equilibrium tests therefore compare the returned states with the model's own
energy, not with an external reference. Supercells stack 242-atom vacancy cells along $c$. One vacancy cell was
converged at fixed charges $|Q|\leq1$ and at 31 fixed Fermi levels; $-\mathrm dE/\mathrm dQ$ is the finite-difference
derivative of the energy on the charge grid, the best constant offset is the median deviation over
$0.05\leq|Q|\leq0.95$, and the excess grand potential of a returned state is $E(Q_\mu)+\mu Q_\mu$ minus the minimum of
$E(Q)+\mu Q$ on the interpolated fixed-charge curve or, without interpolation, over all explicitly converged states.

Two model-independent equilibrium criteria follow from minimizing $E(Q)+\mu Q$ at zero electronic temperature. First,
monotonicity: if $Q_1$ and $Q_2$ minimize $E(Q)+\mu Q$ at $\mu_1<\mu_2$, adding $E(Q_1)+\mu_1Q_1\leq E(Q_2)+\mu_1Q_2$
and $E(Q_2)+\mu_2Q_2\leq E(Q_1)+\mu_2Q_1$ gives $(\mu_2-\mu_1)(Q_2-Q_1)\leq0$ for any energy function, convex or not, so
an equilibrium charge never rises with $\mu$. Second, the lower convex hull certificate: if $Q=\lambda Q_1+(1-\lambda)Q_2$
with $0<\lambda<1$ and $E(Q)>\lambda E(Q_1)+(1-\lambda)E(Q_2)$, then $E(Q)+\mu Q>\min_k[E(Q_k)+\mu Q_k]$ for every
$\mu$, so three sampled states prove that the state never minimizes $E+\mu Q$. The hull was built from the raw energies
of all fixed-charge and fixed-$\mu$ states within each model's fixed-charge domain (states $>0.05$~eV above it are
counted). Fig.~\ref{fig:fermi}d shows energies relative to $E(0)+\chi Q$ with $\chi=[E(+1)-E(-1)]/2$; an affine
baseline preserves convexity, whereas subtracting piecewise-linear interpolation between integers would not. Adding
$\pm cQ^2$ to every sampled state, with $c=\sioBgC$~eV/$e^2$ from the unscreened Madelung energy of a point charge in a
cubic cell of the same volume, tests sensitivity to a neutralizing background (Supplementary Note~4).

Charge transition levels (Fig.~\ref{fig:fermi}a; Supplementary Note~15) compare the models with Baldwin \textit{et al.}'s FHI-aims PBE energies of their four relaxed vacancy cells (the neutral and negative vacancy and the dimer and puckered positive
vacancy), all in the training split, as uncorrected supercell levels $(+/0)=E(0)-E(+1)$ and $(0/-)=E(-1)-E(0)$ of the
lowest state of each charge. Each cell, strained by $\leq$0.3\% to a common lattice, was converged at $Q=-1$, 0 and $+1$
and at 34 Fermi levels from $-12$ to $-1$~eV. The integer-charge readout takes the lowest $E(Q)+\mu Q$ over cells and these charges; the fixed-$\mu$ readout takes the converged state of lowest $E+\mu Q$ over cells and places its levels where
its charge crosses $\pm\frac12$.

Relaxations at fixed $\mu$ (Fig.~\ref{fig:fermi}a; Supplementary Note~15) start from each of the four cells at the
\sioLevWinN\ Fermi levels of this grid inside PBE's neutral range and minimize the model's grand potential
$\Omega(\mathbf R)=E+\mu Q$ at its converged density $n^\ast$ (FIRE with steps of at most 0.1~\AA, until every force is
below 0.05~eV\,\AA$^{-1}$ or for at most 400 steps; SCF mixing 0.25, tolerance $10^{-8}$). Because $n^\ast=\mathcal F_\theta(n^\ast,\mathbf R)$ is a fixed point of the learned update $\mathcal F_\theta$, $\Omega$ depends on $\mathbf R$ also through $n^\ast$; the forces
$-\mathrm d\Omega/\mathrm d\mathbf R=-\partial(\Omega+\lambda\cdot\mathcal F_\theta)/\partial\mathbf R$ follow from one differentiable update at
$n^\ast$ and the adjoint $\lambda=\partial_n\Omega+(\partial_n\mathcal F_\theta)^{\top}\lambda$, solved by damped iteration to a
relative residual of $10^{-7}$, and agree with central differences of $\Omega$ to \sioRlxFdMax~meV\,\AA$^{-1}$ on the two
vacancy Si atoms in all three models. The calculator's own fixed-$\mu$ forces are $-\mathrm dE/\mathrm d\mathbf R$,
which omit the reservoir term $\mu\,\mathrm dQ/\mathrm d\mathbf R$. A relaxation stops when $|Q|$ exceeds 3; the most
stable state at each $\mu$ is the relaxed cell of lowest $\Omega$, or a stopped one if its $\Omega$ is lower still.

\paragraph{Controlled backbone.} A PaiNN-type equivariant backbone\cite{schutt2021painn} (128 channels, 3 layers,
5~\AA\ cutoff) was trained on GFN2-xTB\cite{bannwarth2019gfn2,tblite} energies and forces of \ctlNtrain\ structures of
QM9 molecules and dimers at $Q=-1$, 0 and $+1$, split by molecule (\ctlEpochs\ epochs, three seeds per scheme;
Supplementary Note~1). The models with per-group integer charges evaluate each group of atoms connected within the cutoff (a connected component of the cutoff graph) at the integer charges seen in training, with its own label or its own normalization and intra-group Coulomb energy, and take the lowest assignment of the total charge by a min-plus convolution. In the charge-equilibration scheme the charges minimize $\sum\chi q+\tfrac12\sum
Jq^2+E_\mathrm C$, the only charge-dependent part of the energy, so the allocation is variational. Augmented training
sets add \ctlNaug\ pairs of training molecules 10--20~\AA\ apart, labelled with the lowest integer charge assignment of the
GFN2-xTB monomer energies. Fig.~\ref{fig:design}b uses,
for each scheme, the mean over seeds of the median error of one molecule with fifteen distant spectators at total
charge $+1$, against the model's own integer-charge limit, before and after augmentation (MAEs in Supplementary
Table~3 and Fig.~12a).

\paragraph{Smooth diabatic prototype.} On the three checkpoints with per-group integer charges on normalization + Coulomb, without retraining,
fragments are covalently bonded molecules, defined as the connected components of interatomic distances below
1.95~\AA\ (in every tested geometry, the individual molecules). At $Q=\pm1$ each diabatic state puts
the whole excess charge on one fragment, redistributed within it by the trained normalization weights, and is evaluated by the
trained network with a Gaussian Coulomb energy over all atom pairs; states $a$ and $b$ are mixed by $V_{ab}=-t_{ab}$
(holes) or $+t_{ab}$ (electrons), with $t_{ab}=C\,S\,\bar S^{\,p-1}$. Here $S=\langle\phi_a|\phi_b\rangle$ is the exact
overlap of the two fragments' frontier orbitals from a charge-self-consistent extended H\"uckel calculation on each
fragment (Slater orbitals, standard parameters), and $\bar S$ the root-sum-square of its atom-pair terms, so that $t_{ab}$
is linear in $S$ at fixed separation and $p$ corrects the decay of the minimal-basis tails. $C$ and $p$ (one set each for holes and electrons) were fitted to $\omega$B97M-V/def2-TZVP projection-method transfer integrals (Supplementary Note~16) of \tcNtrain\ training-split dimers;
the strength of the charge self-consistency was chosen by matching the frontier orbitals' character to $\omega$B97M-V, and the form
by held-out error, by the decay of def2-TZVPD couplings between separated molecules and by keeping $t_{ab}$ analytic
where $S$ vanishes. Test-split dimers, the stacks
of Supplementary Note~14, the HAB11 benchmark set and EC pairs from the clusters are tests, and a coupling network trained with the
backbone on GFN2-xTB energies is a negative control (Supplementary Note~16). A hand-set, distance-only coupling $V_{ab}=-V_0\exp[-\gamma(d_{ab}-d_0)]$ ($d_{ab}$ a soft minimum of interatomic distances,
$V_0=0.05$~eV, $\gamma=1.5$~\AA$^{-1}$, $d_0=3.5$~\AA) serves as a control. The energy is the
lowest eigenvalue of this Hamiltonian, with forces by automatic differentiation; neutral systems have one state. The
tests use one lower-IP molecule with $N-1$ copies of its partner on a 55~\AA\ grid ($N\leq16$, ten pairs) against the model's own integer-charge limit, the $N$-copy fundamental gap of five molecules, and the energy step and force--work residual across the
5~\AA\ cutoff for six pairs with the protocol of Supplementary Fig.~21.

\paragraph{Statistics.} Unless stated otherwise we report medians with 10th--90th percentiles over pairs or molecules
and Spearman rank correlations; controlled-backbone values are means over three seeds (seed-to-seed spread in
Supplementary Table~3). Class-wide medians of the prediction residuals (Supplementary Fig.~20) carry 95\% intervals from
2,000 bootstrap resamples of whole parent pairs or hole-holding molecules, which keeps the systems built from one molecule
together. Supplementary Table~18 lists every error measure, its reference and where it is used.

\paragraph{AI use.} During the preparation of this work, the authors used large-language-model coding and writing assistants (Anthropic
Claude, OpenAI Codex and Google Gemini) to help draft and edit the manuscript, write analysis and plotting scripts, and
verify internal numerical consistency. All research design, physical interpretation and scientific decisions are the
authors'; every reported number is computed directly from the underlying calculation records, and the authors reviewed,
edited and take full responsibility for the content of the manuscript.

\section*{Data availability}
The structures (QM9 identifiers, SMILES and geometries of all pairs, acceptors and multi-fragment systems; the water
clusters), the model energies, charges and forces of every system, the reference calculations ($\omega$B97M-V
energies, Hirshfeld charges and spins, fractional-occupation curves) and the result files from which every number and
figure is generated are available from the corresponding author on reasonable request and will be deposited with the code (Code availability) in Zenodo, with a DOI, upon publication, together with the training set of the controlled backbone (regenerated
by the code). The periodic SiO$_2$ cells and the MACE-SCF models are those published with
ref.~\citenum{baldwin2026designspace}.

\section*{Code availability}
The code is available from the corresponding author on reasonable request and will be deposited in Zenodo, with a DOI,
upon publication. It comprises the test scripts, the adapters that pass the charge and multiplicity to each of the
nine models, the per-fragment constraint patches for MACE-POLAR-1 and AIMNet2-NSE, the controlled-backbone code and
the scripts that regenerate every number, table and figure from the result files in one step (\texttt{reproduce.sh}).
The model checkpoints are not redistributed; they are available from their developers (Methods). A stand-alone package,
\texttt{comptest} (\texttt{experiments/conditioning/blackbox}), runs the black-box size-consistency tests ($S_1$, $S_2$,
copies, spectators and the spin tests) for any model wrapped as an ASE calculator with charge and multiplicity inputs;
it needs only the model's energies, writes its results in a documented JSON format, and includes adapters for the nine
models, the identifiers and geometries of the test molecules and unit tests on mock models.

\section*{Acknowledgements}
This work is supported by the National Key R\&D Program of China (2023YFA1507601) and the National Natural Science
Foundation of China (22673068). We acknowledge the Open Source Supercomputing Center of S-A-I for computing resources.

\section*{Author contributions}
J.G.\ conceived the study, designed and performed the calculations and theoretical analyses, developed the diagnostic
code (\texttt{comptest}) and drafted the manuscript. X.-M.C.\ supervised the research, contributed to the physical
interpretation and revised the manuscript. Both authors reviewed and approved the final manuscript.

\section*{Competing interests}
The authors declare no competing interests.

\end{document}


\maketitle

\noindent\textbf{Contents.} Supplementary Tables 1--22; Supplementary Notes 1--16; Supplementary Figs.~1--36. Equation
numbers refer to the main text: (1) exact size-consistency relation, (2) global-embedding identity, (3) error growth under
charge normalization, (4) derivative-discontinuity sum rule, (5) IP-mismatch cost and fractional-charge error, (6) error growth
of hybrid OrbMol-v2.

\medskip\noindent\textbf{Evidence map.} The Supplementary Information is indexed below by the main-text sections.

\smallskip\noindent{\small\begin{tabular}{p{6.6cm}p{2.1cm}p{2.4cm}p{3.6cm}}
\toprule
Main-text section & Notes & Tables & Figures\\
\midrule
Isolated molecules predict architecture-specific error growth (Fig.~1) & 5--7, 9, 10 & 1, 2, 5, 8, 12, 16, 17 & 1a, 8, 10, 11, 20, 23, 24, \ref{fig:pairs}\\
Charge-normalized energies favour fractional charges (Fig.~2) & 2, 3, 5, 8 & 4, 9, 11, 13 & 1b--d, 2--7, 9, 19, 26--29, \ref{fig:pairpath}\\
Small-cluster agreement does not certify larger clusters (Fig.~3) & 7, 9, 11 & 5, 6, 7, 10, 15, 19 & 13, 14, 22, 25, 26\\
A self-consistent defect model returns states that do not minimize its own energy (Fig.~4) & 4, 15 & \ref{tab:levels} & 15--17, \ref{fig:levels}, \ref{fig:relax}, \ref{fig:fermislope}\\
Integer fragment states, not more data, restore consistency (Fig.~5) & 1, 4, 11--14, 16 & 3, 14, 16, 22 & 12, 13c, 18, 21, 30, 33\\
\bottomrule
\end{tabular}}

\smallskip\noindent\textbf{Notation glossary.} Every error measure, symbol and reference used across the main text and Supplementary Information is summarized in Supplementary Table~\ref{tab:notation}.

\section*{Size-consistency tests of the public potentials}
Supplementary Tables~\ref{tab:models} and \ref{tab:more} list the size-consistency tests for the nine public potentials of
main-text Fig.~1b.

\input{jctc_table_models}
\input{jctc_table_more}
\clearpage

\snote{Supplementary Note 1. Controlled backbone}
\paragraph{Data and training.} 4000 QM9 molecules with RDKit/MMFF conformers and three perturbed geometries each, and
dimers built from them with closest contacts of 2.4--5~\AA, were labelled with GFN2-xTB at $Q=-1$, 0 and $+1$ (closed
shells and doublets). Backbone: PaiNN-type message passing,\cite{schutt2021painn} 128 channels, 3 layers, 5~\AA\ cutoff,
conservative forces, about 0.58 million base parameters (up to 1.04 million with the MoLE head). Training: AdamW,
learning rate $5\times10^{-4}$ with cosine decay, batch 32, \ctlEpochs\ epochs on \ctlNtrain\ structures, three seeds per
scheme; only the conditioning mechanism changes. Molecules were assigned to the training, validation and test sets as a
whole, and dimers were built from molecules of one set, so no conformer or dimer of a test molecule is seen in training.

\paragraph{Conditioning schemes.} \emph{Global embedding}: an embedding of $Q$ added to the scalar features at the input
(input addition) or at every layer, or a feature-wise linear modulation (FiLM) of every layer. \emph{Global
pooling/routing}: a global token that pools the features of all atoms with the condition and is passed back to every atom at
every layer, or a mixture of linear experts (MoLE) routed by the condition and the mean elemental composition. \emph{Per-atom
charge}: $Q/n_\mathrm{atoms}$ passed to every atom. \emph{Charge normalization}: latent atomic charges normalized to
$Q$ with learned positive softplus weights (which act like condensed Fukui functions), read by the energy head, optionally with an erf-screened Coulomb
energy between them. \emph{Charge equilibration (QEq)}: electronegativities and hardnesses from local features; the
charges minimize $\sum\chi q+\tfrac12\sum Jq^2+E_\mathrm C$ under $\sum q=Q$, so the allocation is variational (native
and energy-optimal transfers \ctlQeqTnat\ and \ctlQeqTvar~$e$). \emph{Per-group integer charges}: a group is a set of
atoms connected within the cutoff (a connected component of the cutoff graph); each group is evaluated at the integer
charges seen in training ($-1$, 0, $+1$), with its own global label or with its own normalization and intra-group
Coulomb energy, and the energy is the lowest sum over integer charge assignments that add up to $Q$ (a min-plus
convolution over groups). In tests, a wider charge set ($\pm2$) let the minimization select too-low states at charges
outside the training data, which is why the set is restricted. For a single group each per-group model reduces to its
continuous counterpart, so the training data, which consist of single connected systems, are seen in the same way; there
is no interaction between groups, and the energy changes discontinuously when two groups become connected.

\paragraph{Forces at the cutoff.} Along paths that bring two test molecules through the cutoff (tested on four continuous
schemes---input addition, per-atom $Q/n_\mathrm{atoms}$, normalization + Coulomb and QEq---and both per-group schemes), the
per-group models jump by \cutJumpMin--\cutJumpMax~eV in energy at $Q=+1$ (\cutNseeds\ seeds), whereas the force
on the moving molecule along the path changes by at most \cutNetJumpMax~eV/\AA: the bonds that enter the cutoff carry a
vanishing envelope, so the force between the molecules hardly registers the switch (Supplementary Fig.~\ref{fig:cutoff}c).
The work of the forces therefore misses the jump. $E(s_2)-E(s_1)+\int_{s_1}^{s_2}\mathbf F\cdot\mathrm d\mathbf R$
vanishes to \cutSideMeV~meV on either side of the switch and equals the jump to within 0.1~meV across it; the four tested
continuous schemes and GFN2-xTB give at most \cutResContMeV~meV. The atomic forces inside the molecule whose charge label
changes jump by \cutFintMin--\cutFintMax~eV/\AA, as large as the largest forces along the path (median \cutFmaxMed~eV/\AA;
Supplementary Fig.~\ref{fig:cutoff}d), so the offset between the two branches depends on the geometry. At $Q=0$ the
per-group models on input addition do not jump and those on normalization + Coulomb jump by at most
\cutFukQzeroJump~eV. A finite difference
across the switch grows as the jump divided by twice the step, so the jump is visible to energy-based but not to
force-based algorithms. The paths translate the second molecule of \pathNpairs\ test pairs along the line of the centroids; near the switch, energies and autograd forces were evaluated in steps of about 4~m\AA\ and at $\pm0.1$~m\AA\ from it, and the work of the forces was integrated with the trapezoid rule.

\paragraph{Tests.} $S_1$ and $S_2$ use test pairs at 10, 20 and 50~\AA. The $N$-fragment test uses the first
\ctlNpairs\ test pairs at 50~\AA: the lower-IP molecule $H$ with $N-1$ copies of its higher-IP partner (spectators), or
$N$ copies of $H$, for $N\leq\ctlNmax$. Errors are given relative to the model's own integer-charge limit and relative to
the GFN2-xTB integer limit of the same fragments. Errors against GFN2-xTB compare charging energies: the model's energy of the system at charge $Q$ minus the sum of its isolated neutral fragments, against the lowest GFN2-xTB charging energy of a fragment, so absolute errors of the neutral fragments do not accumulate with $N$. Localization thresholds of the trained charge-normalized models come
from constrained-charge scans as for the public models; their $N$-fragment errors follow from the isolated-fragment
curves to within \ctlPredMAE~meV. Augmented training sets add \ctlNaug\ pairs of two different training molecules (random
conformers) with closest contacts drawn uniformly between 10 and 20~\AA\ and $Q$ drawn from $\{-1,0,+1\}$, labelled with
the lowest integer charge assignment of the GFN2-xTB monomer energies at the same geometries and the forces of that assignment. These labels omit the interaction between the fragments, mainly charge--dipole: $k_\mathrm e\mu/d^2\approx0.09$~eV for a 3-Debye dipole at 10~\AA, against size-consistency errors of several to hundreds of electronvolts.
Results are collected in Supplementary Table~\ref{tab:routes}; $|S_2|$ in that table averages cations and anions, which
is why it is smaller than the $N=2$ cation error of the global-embedding schemes. Schemes with comparable IP errors (MAE
\ctlIPmaeMin--\ctlIPmaeMax~eV) err by \ctlCompCopyMin--\ctlCompCopyMax~eV under global embedding or pooling,
\ctlSmoothSixteenMin--\ctlSmoothSixteenMax~eV under charge normalization (\ctlPerAtomSixteen~eV for per-atom
$Q/n_\mathrm{atoms}$) and zero with per-group integer charges at $N=16$. Pair augmentation raised the 16-molecule error by
10\% with normalization (no Coulomb) and degraded the charged MAE of input addition from \ctlAccAddin\ to
56.6~meV/atom; it used one
augmentation size, \ctlAugStepsPct\% more optimizer steps and no fractional-charge supervision, so other augmentation
might succeed for continuous-charge architectures. Across the 5~\AA\ cutoff, per-group integer charges introduce
energy jumps of 1.8 and 13.4~eV (medians) while the translational force changes by at most
\cutNetJumpMax~eV\,\AA$^{-1}$, so autograd forces miss them; all four continuous schemes keep forces consistent with the energy across the cutoff (force--work residual $\leq\cutResContMeV$~meV; Supplementary Fig.~\ref{fig:work}). A minimum envelope
$\min\{E_1,E_2\}$ stays continuous but is not differentiable at crossings, blending over a width $l$ adds switching
forces $\sim\Delta E/l$, and because $D_\pm(q)$ is not quadratic ($|D_\pm'(0^+)|\approx2c$ rather than $c$, where
$c=4|D_\pm(1/2)|$ for a parabola; Supplementary Table~\ref{tab:mechanism}), one quadratic penalty cannot fix both the
midpoint and the dilute limit.

\input{nc_table_routes}

\snote{Supplementary Note 2. Constrained-charge scans}
In MACE-POLAR-1-M (hereafter MACE-POLAR-1; \texttt{PolarMACE.forward}, mace-torch 0.3.17) the charge of each spin channel
is normalized with learned positive (Fukui) weights in four sums over the whole system (the initial step and each
polarization update), with channel targets set from $(Q,M)$. These sums were redirected to a fragment index and the
targets set per fragment; nothing else was changed. The same modification with integer targets per region underlies NcQEq, which builds diabatic states for charge transport.\cite{farmer2026ncqeq} Checks: one fragment spanning the system reproduces the unmodified
energy (\scanCheck~eV); single-molecule scans reproduce the integer-charge energies; integer charge assignments of a pair
reproduce the sum of separately computed fragments (\intResFifty~meV at 50~\AA). The analogous change for AIMNet2-NSE
replaces the function \texttt{nse} in \texttt{aimnet.ops} (aimnet 0.2.6), which rescales the charges of each spin channel
to the channel targets; the same checks give \aimScanCheck~eV and \aimIntResFifty~meV. With the targets set to the native
fragment charges in both channels, the constrained models reproduce the native pair energies to a median of
\closurePolarMed\ (MACE-POLAR-1) and \closureAimMed~meV (AIMNet2-NSE), largest \closurePolarMax\ and \closureAimMax~eV
(two-channel constraint residual): the native fragment charges differ between the normalization steps, which one target
per fragment cannot reproduce. The constrained path is therefore a diagnostic continuation of each model that contains its
integer states exactly and its native state to tens of meV, not a reconstruction of a variational electronic structure;
its lowest point is the reference for the non-variational error.

\paragraph{Error decomposition along the constrained pair path.} Along the one-parameter path that moves charge from the
lower-IP molecule to its partner, the native error splits exactly into the pair's delocalization error, the energy of the
lowest point of the path relative to the integer-charge limit; the non-variational error, the energy of the native charges on the path above that point; and the constraint residual, the native energy minus the path energy at the native charges
(Methods; Supplementary Table~\ref{tab:fourenergy}). The constraint residual, median magnitude \cloPathPolarMeV\ and
\cloPathAimMeV~meV, differs from the two-channel constraint residual above because the native charges need not lie on a
one-parameter path. The non-variational error compares two states on the same path; the constraint residual measures how
far the constrained scan is from the native model, and twice its magnitude serves as an empirical diagnostic threshold,
not a strict bound (main-text Fig.~2b). In MACE-POLAR-1 the non-variational error is \selChoicePolar~eV (median; at most
\selChoicePolarMax~eV); although it exceeds twice the 1D constraint residual in \selAboveTwoPolar\ of \nScan\ pairs, its
median stays below both the 1D (\cloPathPolarMeV~meV) and two-channel (\closurePolarMed~meV) constraint residuals, and
$E_\mathrm{nat}-E_\mathrm{pref}=+0.02\;[-0.02,+0.07]$~eV (so native energy sits below the 1D minimum in 12 of \nScan\
pairs); the error is thus overwhelmingly dominated by the delocalization error (\selPricePolar~eV). In AIMNet2-NSE the
non-variational error is \selChoiceAim~eV (median; at most \selChoiceAimMax~eV, exceeding twice the residual in
\selAboveTwoAim\ of \nScan\ pairs, with $E_\mathrm{nat}-E_\mathrm{pref}=+0.21\;[+0.01,+0.39]$~eV): its charge head
consistently returns a state disfavoured by its own energy along the constrained path.

\paragraph{Distance.} For the \nScan\ scanned pairs moved to closest contacts of 100 and 200~\AA\ (fragment $B$
translated along the centroid axis), $S_2$ changes from 50 to 200~\AA\ by a median of \farPolarShift\ and \farAimShift~eV,
the Coulomb repulsion of the fractional charges, and the residual of the integer charge assignment falls from at most 10.2 and
4.8~meV at 50~\AA\ to 2.0 and 0.35~meV at 200~\AA\ (Supplementary Table~\ref{tab:far}): the meV residuals of the integer
charge assignment are finite-separation corrections, whereas the size-consistency errors are not. Over all pairs, the lowest
integer charge assignment lowers the MACE-POLAR-1 and AIMNet2-NSE medians by more than 99\%, to 0.8--1.5~meV (at most 10.2
and 5.3~meV; main-text Fig.~5c).

\paragraph{Localization thresholds on the grid.} The supremum that defines $\Delta I_c$ was evaluated on the scan grids with local cubics; for every pair it is reached at the smallest transfer, so the grid values are close to the limit $t\to0$, and the bound $\Delta I_c\geq-D_S'(0^+)$ does not depend on this estimate.

\paragraph{When spurious charge transfer goes unnoticed.} The same threshold tests integer charges on decoupled fragments, through the constrained energy rather than the charges each model returns. The integer state is a minimum of the constrained energy only if the integer cost of the transfer
(the IP difference for a shared hole; $I_X-A_Y$ for an electron moving from $X$ to $Y$, such as from a neutral donor to an
acceptor or from water to a cation) reaches the threshold $\Delta I_c$ of the two curves involved, that is, for
$\eta=\mathrm{cost}/\Delta I_c\geq1$. In every system below the supremum is the value at the smallest transfer, so
$\Delta I_c$ equals the integer cost minus the model's marginal cost, the energy change per unit of the first fraction of
charge moved; $\eta\geq1$ is therefore the slope condition of the main text, a non-negative marginal cost, whereas exactly
the marginal cost equals the integer cost. Closed-shell systems ($M=1$) must keep $M_S=0$, so their thresholds use
spin-symmetric curves (half the charge in each channel, $D$ relative to the integer line); pairing the doublet branches
(hole in channel~0, extra electron in channel~1) would change $M_S$. These curves are smooth through the integer, as each channel is
(Supplementary Note~3): the derivative discontinuity, extrapolated to zero step, is below \bndKinkMax\% of the fundamental gap,
its exact value.
Reversing a transfer therefore reverses its marginal cost, so for two closed-shell fragments one direction is downhill
unless their slopes coincide. Taking the smaller $\eta$ of the two directions, $\eta\leq\bndDaEtaMax$ for the \daPairs\ neutral donor--acceptor pairs in MACE-POLAR-1 and AIMNet2-NSE (above 1 for \bndDaAbove\ MACE-POLAR-1 pairs, by a marginal cost of \bndDaMargMax~eV/$e$, zero within resolution), and $\eta=\bndIonEtaMin$--$\bndIonEtaMax$ for Na$^+$,
NH$_4^+$, CH$_3$NH$_3^+$, Cl$^-$ and CH$_3$COO$^-$ with water (Supplementary Note~7; costs of
\bndIonCostMin--\bndIonCostMax~eV against thresholds of \bndIonDIcMin--\bndIonDIcMax~eV): integer states of distinct, decoupled closed-shell fragments are never minima of these models. Doublets, whose hole stays in one channel, could be stable at
$\eta\geq1$ only if their curves had a derivative discontinuity at $+1$; none tested reaches $\eta=1$ ($\eta\leq\bndQmEtaMax$ for the scanned QM9 pairs at $Q=+1$ and \bndTrapEta\ for tetracene
and anthracene; Supplementary Fig.~\ref{fig:boundary}a), and the positive control at the end of this note finds no such discontinuity. Below $\eta=1$, how far the charge spreads depends also on the
curvature of the curves and on the charges each model returns, so $\eta$ decides whether the energy favours spurious charge transfer but not its size, which differs between classes of system at equal $\eta$ (Supplementary Fig.~\ref{fig:boundary}a). With one
partner the misplaced charge falls from medians of \bndQmPolarMed\ and \bndQmAimMed~$e$ for the QM9 pairs (MACE-POLAR-1
and AIMNet2-NSE) and \bndDaLowPolar\ and \bndDaLowAim~$e$ for donor--acceptor pairs with $\eta<0.6$ to \bndDaHighPolar\
and \bndDaHighAim~$e$ for those with $\eta\geq0.9$; in MACE-POLAR-1 an ion loses only
\bndIonPairPolarMin--\bndIonPairPolarMax~$e$ to one water, so a test of a hydrated ion with one or a few waters finds the
charge almost entirely on the ion. MACE-POLAR-1's own localization tests, a charged water cluster split into two fragments
and Cl$_2$ solvated beside two Cl$^-$ clusters,\cite{batatia2026polar} are of this kind: their analogues here (systems
1--3 of Supplementary Fig.~\ref{fig:critical}a) keep near-integer charges at $\eta<1$, and the 0.048~$e$ left on the
Cl$_2$ cluster in that test\cite{batatia2026polar} is a small spurious charge transfer of the same kind, which persists from contact to
50~\AA\ and grows with the number of acceptors (Supplementary Fig.~\ref{fig:distance} and the end of this note). Because the integer state is not a
minimum, the energy-preferred transfer grows with the number of acceptors: with one water the constrained minimum lies
at \bndTminPairPolarMin--\bndTminPairPolarMax~$e$ (MACE-POLAR-1) and \bndTminPairAimMin--\bndTminPairAimMax~$e$
(AIMNet2-NSE), with 63 waters at \bndTminPolarMin--\bndTminPolarMax\ and \bndTminAimMin--\bndTminAimMax~$e$ (next
paragraph). The native charges, set by each model's charge head rather than by this energy, also grow
(Supplementary Fig.~\ref{fig:boundary}b): with 63 waters the ions lose \bndIonBigPolarMin--\bndIonBigPolarMax~$e$ in
MACE-POLAR-1 (Na$^+$: \bndNaPair~$e$ to one water) and \bndIonBigAimMin--\bndIonBigAimMax~$e$ in AIMNet2-NSE
(\bndIonPairAimMin--\bndIonPairAimMax~$e$ to one), and the tetracene trap empties (main-text Fig.~2f); whether this growth
comes from the normalization step, which spreads any residual charge over all atoms, or from the charge updates was not
separated.

\paragraph{Direct check on 64 fragments.} Constrained-charge scans of the whole ion--water systems with 1, 7 and 63
waters, along the spin-symmetric path that moves charge from the ion to evenly charged waters (and, for comparison, a
one-channel path that changes $M_S$), reproduce the sum of the isolated molecules plus the Coulomb energy of the fragment
charges to within \bndAddResPolar\ (MACE-POLAR-1) and \bndAddResAim~meV (AIMNet2-NSE) for transfers up to 0.3~$e$, and
the isolated molecules predict the minima of these scans to within \bndTminDev~$e$. With 63 waters the constrained energy
falls \bndEminPolarMin--\bndEminPolarMax~eV (MACE-POLAR-1) and \bndEminAimMin--\bndEminAimMax~eV (AIMNet2-NSE) below the
integer state as \bndTminPolarMin--\bndTminPolarMax\ and \bndTminAimMin--\bndTminAimMax~$e$ move to the waters; the
spin-symmetric path is the lower one (Supplementary Fig.~\ref{fig:boundary}c). The native charges, which neither model
chooses by minimizing this energy, stay below these minima at every size, and with 63 waters the native energies also lie
off the constrained scans (two-channel constraint residual up to \bndResPolarBig\ and \bndResAimBig~eV). In MACE-POLAR-1
this shortfall hides most of the energetic error: the native energies stay within \bndNatPolarFourMax~eV of the integer
limit for four of the five ions (Na$^+$: \bndNatNa~eV) because a delocalization error of $-$\bndEminPolarMin\ to
$-$\bndEminPolarMax~eV is offset by a non-variational error of \bndSelPolarMin--\bndSelPolarMax~eV (constrained energy
at the native charges above the spin-symmetric minimum, a lower bound; above twice the constraint residual for
\bndSelAboveTwoPolar\ of the five ions), against \bndSelAimMin--\bndSelAimMax~eV in AIMNet2-NSE. The apparent
localization of ions in MACE-POLAR-1 thus combines a small charge transfer to each partner with a cancellation between delocalization
and non-variational errors (main-text Fig.~2b; Supplementary Fig.~\ref{fig:pairpath}); minimizing the same energies over the charges would expose the full
delocalization error. In these closed-shell systems the native charges also differ between the spin channels, putting
opposite spin on the ion and on the waters (up to \bndSpinPolarMax\ for Na$^+$ with 63 waters in MACE-POLAR-1), where the
exact state has none. A small charge transfer to one or a few partners is therefore no evidence of localization: the
energy-preferred transfer grows with the number of acceptors below $\eta=1$, and in the reverse direction above it (end of
this note), which isolated-molecule scans (the signs of the marginal costs) or tests with increasing numbers of acceptors reveal, and native charges or energies near the integer limit can
reflect a non-variational choice of charges rather than a stable integer state.

\begin{figure}[!htbp]
\centering
\includegraphics[width=\textwidth]{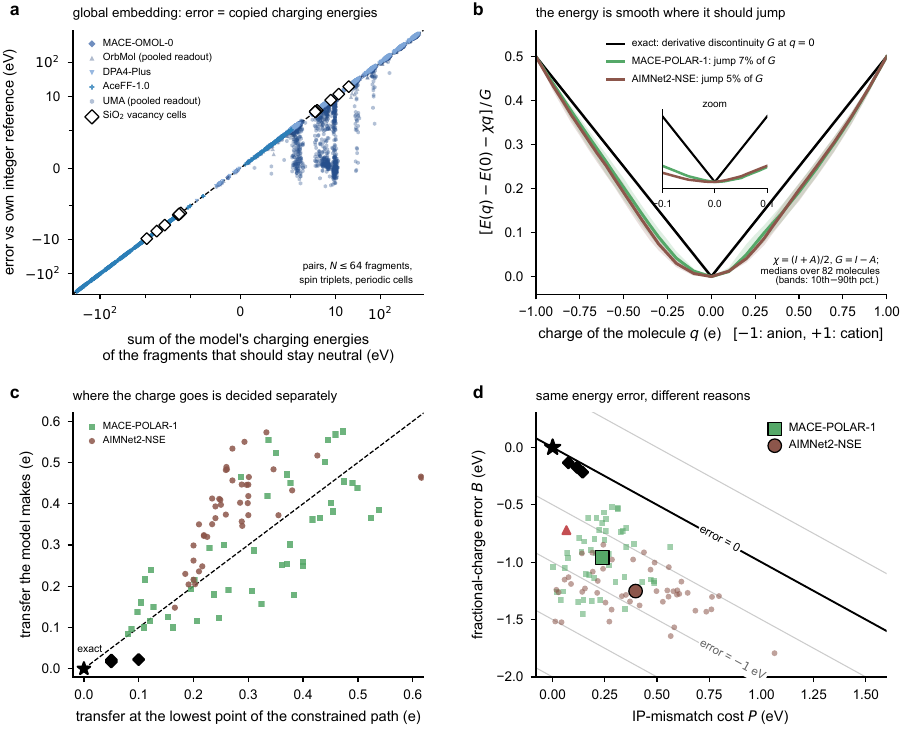}
\caption{\textbf{Size-consistency tests in detail.} \textbf{a},~Global-embedding models: error against the sum of the model's own charging
energies of all fragments that should stay neutral, equation~(2), for pairs ($Q=\pm1$), up to 64 fragments, spin
triplets ($Q=0$, $M=3$; singlet--triplet gaps) and SiO$_2$ vacancy cells (global charge embedding of
ref.~\citenum{baldwin2026designspace}); dashed, $y=x$; symmetric logarithmic axes. OrbMol and UMA (faint) apply global pooling/routing (OrbMol averages node features; UMA weights experts by elemental composition) and deviate for unlike fragments. \textbf{b},~Energy of single molecules against
their charge, tilted by $\chi=(I+A)/2$ and divided by the fundamental gap $G=I-A$, so that the exact piecewise-linear curve is the same
V for every molecule (black); medians and 10th--90th percentiles over \nScanMol\ molecules; inset, $|q|\leq0.1$.
\textbf{c},~Charge transferred to the higher-IP fragment by the native models against the transfer at
the lowest point of the constrained pair path (cations; median offsets \allocPolarOff\ and \allocAimOff~$e$ for
MACE-POLAR-1 and AIMNet2-NSE); dashed, allocation at that point; star, exact; diamonds, MACE-POLAR-1 for three ions
next to a neutral cluster, H$_3$O$^+$(H$_2$O)$_2$ and OH$^-$(H$_2$O)$_2$ next to (H$_2$O)$_3$ and Cl$^-$ next to
Cl$_2$ (the two anions are the only anion systems of this panel), where both transfers are small.
\textbf{d},~Fractional-charge error $B$ against IP-mismatch cost $P$, equation~(5), for the \nScan\ cation pairs (large
symbols, means); diagonals, equal error in steps of 0.5~eV, the bold one zero (Coulomb and remainder terms omitted);
star, exact theory, the DFT reference and per-group integer charges; diamonds, the three ion + cluster systems of \textbf{c};
triangle, a water radical cation next to a water dimer, where the fragments compete.
Global-embedding models lie off the panel (assigning $Q=+1$ to both fragments, outside the $\sum_k Q_k=1$ domain of equation~(5), adding $+I_\mathrm{spectator}\approx9$~eV with zero fractional-charge error).}
\label{fig:composition}
\end{figure}

Supplementary Table~\ref{tab:mechanism} summarizes the scans (medians; the decomposition terms are medians of each term
and therefore do not add exactly, unlike the means over the \nScan\ cation pairs: in main-text equation~(5),
$P=\dmPolarPen$ and $B=\dmPolarBias$~eV in MACE-POLAR-1 against \dmAimPen\ and \dmAimBias~eV in AIMNet2-NSE;
Supplementary Fig.~\ref{fig:composition}d).

\input{jctc_table_mechanism}

\paragraph{Distance and number of partners.} Systems 1--4 of Supplementary Fig.~\ref{fig:critical}a were rebuilt with
the partner translated to closest interfragment contacts $d$ of \dstDmin--\dstDmax~\AA, and the analogues of
MACE-POLAR-1's two tests were extended to more acceptors at the same contact: H$_3$O$^+$(H$_2$O)$_2$ with up to twelve
water trimers spread over a sphere around it, and two Cl$^-$(H$_2$O)$_4$ clusters with up to eight Cl$_2$(H$_2$O)$_4$
clusters on cubic-lattice sites around them (the Cl$^-$ and Cl$_2$ clusters relaxed with MACE-POLAR-1). Each system was
scanned from its integer state along the spin-symmetric path, with integer costs from the native doublets: the
one-channel path ends on doublets whose unpaired electron sits in the other channel, which these models do not make
degenerate with the native ones (by up to \dstFlipMax~eV here; Supplementary Notes~3 and~7). In both models the marginal cost
is negative at every distance and for every number of acceptors (\dstMPolarLo\ to \dstMPolarHi~eV/$e$ for systems 1--3
in MACE-POLAR-1 and \dstMAimLo\ to \dstMAimHi~eV/$e$ in AIMNet2-NSE), and the one-sided slopes agree to within
\dstKinkMax~eV/$e$, so the integer state is never a minimum, and $\eta$ stays at \dstEtaPolarMin--\dstEtaPolarMax\ (MACE-POLAR-1) and
\dstEtaAimMin--\dstEtaAimMax\ (AIMNet2-NSE). Approach raises the marginal cost by about $k_\mathrm e/R_\mathrm c$ for fragment
centroids $R_\mathrm c$ apart, as the isolated molecules plus the Coulomb energy of the fragment charges predict (to
within \dstMPredDev~eV/$e$ beyond the 6-\AA\ cutoff of MACE-POLAR-1), but never to zero (Supplementary
Fig.~\ref{fig:distance}b); the prediction fails only in contact, where Cl$^-$ and Cl$_2$ begin to form Cl$_3^-$
(\dstClContactPolar\ and \dstClContactAim~$e$ on Cl$_2$ at \dstDmin~\AA). Beyond the cutoff the native charges hardly
depend on distance: MACE-POLAR-1 leaves \dstLeakPolarMin--\dstLeakPolarMax~$e$ on the partner in systems 1--3 and
AIMNet2-NSE \dstLeakAimMin--\dstLeakAimMax~$e$ (Supplementary Fig.~\ref{fig:distance}a). The analogues thus reproduce MACE-POLAR-1's localization at every distance, with \dstHyLeakPolarMin--\dstHyLeakPolarMax~$e$ on the neutral trimer of the split
water cluster and \dstClOnePolarMin--\dstClOnePolarMax~$e$ on the Cl$_2$ cluster (0.048~$e$
reported\cite{batatia2026polar}); both use a single acceptor, at $\eta<1$ (systems 1 and 3), where the charge moved to each acceptor is small. Adding
acceptors at the same distance raises both the native charge transfer and the energy gained by moving charge (Supplementary
Fig.~\ref{fig:distance}c): at 50~\AA\ the native charge on the trimers grows from \dstPartPolarOne~$e$ with one to
\dstPartPolarMax~$e$ with twelve in MACE-POLAR-1 (AIMNet2-NSE, \dstPartAimOne\ to \dstPartAimMax~$e$) while the constrained minimum deepens from \dstPartPolarEOne\ to \dstPartPolarEMax~eV below the integer state
(\dstPartAimEOne\ to \dstPartAimEMax~eV), and the charge on the Cl$_2$ clusters grows to
\dstClBigPolarMin--\dstClBigPolarMax~$e$ with eight (AIMNet2-NSE, \dstClOneAimFar\ to \dstClBigAimFar~$e$ beyond
5~\AA). In the shared-hole system 4, in which exact theory puts the whole hole on the lower-IP fragment once the fragments separate,
MACE-POLAR-1 leaves \dstWcPolarContact~$e$ on the higher-IP fragment in contact and \dstWcPolarFar~$e$ at 50~\AA, and
AIMNet2-NSE \dstWcAimMin--\dstWcAimMax~$e$ at every distance.

\paragraph{Dissociating NaCl.} The same scans explain the NaCl entry of Supplementary Table~\ref{tab:real}
(MACE-POLAR-1, \dstNaNat~eV at 50~\AA; Supplementary Fig.~\ref{fig:distance}d). In this model's own energies the
neutral atoms lie below Na$^+$ and Cl$^-$ with their Coulomb attraction beyond about \dstNaCross~\AA, yet the native
singlet keeps the ions at every separation ($q_\mathrm{Na}\geq\dstNaQMin$; \dstNaQFar\ at 50~\AA). Along the
spin-symmetric path from the ions to the neutral atoms, the constrained energy at 50~\AA\ has its minimum near
$q_\mathrm{Na}=\dstNaQPref$, only \dstNaFrac~eV above the atoms (delocalization error); the constrained energy at the
native charges lies \dstNaSel~eV above this minimum (non-variational error, a lower bound) and the native energy
\dstNaRes~eV above that (constraint residual). The error is therefore almost entirely the non-variational error, which grows
from \dstNaSelFive~eV at 5~\AA\ as the Coulomb attraction that favours the ions weakens. The triplet is nearly neutral
($q_\mathrm{Na}=\dstNaTripQ$) but lies \dstNaTripE~eV below the atoms.

\paragraph{Positive control: shared holes far apart in IP.} A doublet keeps its hole in one spin channel, so its integer
state could be a minimum at $\eta\geq1$ if its curves had a derivative discontinuity at $+1$. Four donors (pentacene, tetracene, TTF,
TMPD) and nine closed-shell acceptors (NH$_3$, H$_2$O, CH$_3$CN, CH$_4$, CO$_2$, CF$_4$, N$_2$, CO, HF) give
\pcNPairs\ shared-hole pairs with IP differences of \pcDIMin--\pcDIMax~eV in the models' own energies. From the doublet
integer state, charge can move in four ways that conserve $M_S$: the hole onto the acceptor (forward), or further positive
charge onto the donor with an electron onto the acceptor (reverse), in either channel; the integer state is a minimum only
if all four marginal costs are non-negative. Neither model has such a discontinuity: in each channel the one-sided slopes of the
donor cations agree to within \pcKinkCatMax~eV/$e$, so the forward and reverse costs of a channel sum to at most
\pcSumMax~eV/$e$ in magnitude and, as for closed-shell pairs, one direction is downhill unless both vanish. Decoupled,
the forward cost in the hole's channel stays negative, at $\eta=\pcEtaPolarMin$--$\pcEtaPolarMax$ (MACE-POLAR-1) and
\pcEtaAimMin--\pcEtaAimMax\ (AIMNet2-NSE), because the threshold (\pcDIcMin--\pcDIcMax~eV) rises with the IP
difference and stays above it; no acceptor brings $\eta$ to 1 (Supplementary Fig.~\ref{fig:posctl}a). Approach does: the
Coulomb repulsion between the charge left on the donor and the charge moved to the acceptor raises the forward cost (in
MACE-POLAR-1 by more than the point-charge estimate), so that with the acceptor on the plane normal of pentacene $\eta>1$ within closest contacts of
about \pcCrossPolarCF\ and \pcCrossAimCF~\AA\ for CF$_4$ (MACE-POLAR-1, AIMNet2-NSE) and \pcCrossPolarHF\ and
\pcCrossAimHF~\AA\ for HF. There, however, the reverse cost, lowered by the attraction between the donor and the negative charge on the acceptor,
is negative by the same amount, to within
\pcMirrorMax~eV/$e$ (Supplementary Fig.~\ref{fig:posctl}b): $\eta>1$ reverses the instability instead of removing it.
With one partner every energy-preferred transfer in the hole's channel stays below \pcOneTMax~$e$, with an energy gain
below \pcOneEMax~eV, whichever direction is downhill, so a single-partner test cannot tell the two regimes apart; with more partners both
grow. With 64 acceptors 50~\AA\ apart, the energy-preferred forward transfer reaches \pcPrefPolarMin--\pcPrefPolarMax~$e$
(MACE-POLAR-1) and \pcPrefAimMin--\pcPrefAimMax~$e$ (AIMNet2-NSE), from the isolated molecules plus the Coulomb energy of
the fragment charges, which reproduce direct scans with 1 and 64 acceptors to within \pcAddResPolar\ and
\pcAddResAim~meV; this includes the pairs nearest the threshold, from \pcNearPolarOne\ to \pcNearPolarBig~$e$ for
pentacene with CF$_4$ in MACE-POLAR-1 and from \pcNearAimOne\ to \pcNearAimBig~$e$ for pentacene with HF in AIMNet2-NSE
(Supplementary Fig.~\ref{fig:posctl}c). With 1 to 32 CF$_4$ around pentacene at a closest contact of 6~\AA, where the
forward cost is \pcShellMfPolarMin--\pcShellMfPolarMax\ (MACE-POLAR-1) and \pcShellMfAimMin--\pcShellMfAimMax~eV/$e$
(AIMNet2-NSE), direct constrained scans put the energy-preferred reverse transfer at \pcShellTPolarOne\ rising to
\pcShellTPolarBig~$e$ (energy gain \pcShellGPolarOne\ to \pcShellGPolarBig~eV) and at \pcShellTAimOne\ rising to
\pcShellTAimBig~$e$ (\pcShellGAimOne\ to \pcShellGAimBig~eV; Supplementary Fig.~\ref{fig:posctl}d). The native
charges do not follow this reversal. AIMNet2-NSE moves electrons onto the CF$_4$ at 6~\AA\ as at 50~\AA\
(\pcShellQAimOne\ to \pcShellQAimBig~$e$ from one to 32 acceptors, within \pcShellQAimDev~$e$ of the decoupled values),
beyond the energy-preferred transfer, with native energies \pcShellEAimOne\ to \pcShellEAimBig~eV above the integer
state; decoupled, it moves electrons onto CO$_2$, N$_2$, CF$_4$ and HF against its own energy (constrained energy at the
native charges up to \pcSelAimMax~eV above the integer state with one acceptor). MACE-POLAR-1 keeps the net charges
within \pcShellQPolarMax~$e$ of the integer at 6~\AA\ but exchanges spin: with 32 CF$_4$, \pcShellCzPolar~$e$ of
channel-0 electrons move onto the acceptors and \pcShellCoPolar~$e$ of channel-1 electrons back, and the native energy
falls from \pcShellEPolarOne\ to \pcShellEPolarBig~eV below the integer state as acceptors are added, an error that
grows with their number although almost no net charge moves. Moving the hole in the other channel, which in exact theory
costs the donor's singlet--triplet gap more than in its own channel, is downhill for every decoupled pair (\pcMfOneMin\
to \pcMfOneMax~eV/$e$) and at every contact beyond 6~\AA, a consequence of the models' inequivalent spin channels
(Supplementary Note~3). No IP difference, distance or number of acceptors tested makes the integer state of a shared-hole
pair a minimum of either model.

\snote{Supplementary Note 3. Two spin channels and the derivative discontinuity}
\paragraph{Spin-channel derivatives and $\kappa$.} Two-dimensional scans prescribe the charge added to each spin channel
separately, $(c_0,c_1)$ with $c_0+c_1=q$, on a 0.1-$e$ grid over $0\leq |q|\leq1$ for the cation ($q\geq0$) and the anion ($q\leq0$) of each
molecule; the native doublet cation has its hole in channel 0 and the native doublet anion its extra electron in channel
1, and the one-dimensional scans follow these two edges. Directional derivatives at the neutral point, from steps of
$10^{-3}$ and $10^{-2}$~$e$ in each channel extrapolated to zero, show that both energies are differentiable there: in
each channel the left and right slopes $\partial E/\partial c_i$ agree (outward directional derivatives for $+h$ and $-h$
sum to zero) to within \chanKinkHiAim~eV/$e$ (90th percentile).

\begin{figure}[!htbp]
\centering
\includegraphics[width=\textwidth]{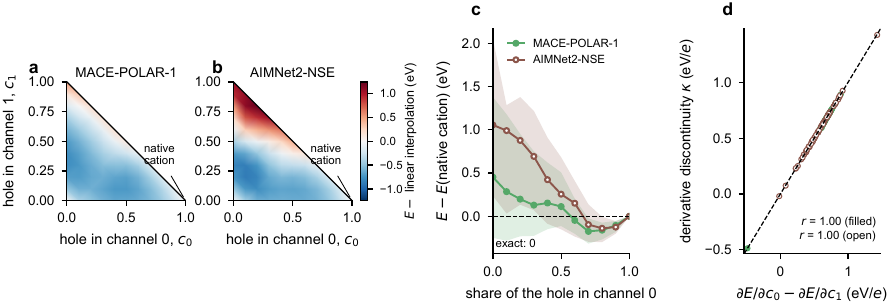}
\caption{\textbf{Two spin channels.} \textbf{a},\textbf{b},~Cation of one molecule (QM9~133558): energy minus the
plane that is linear in the charge through the neutral molecule and the native cation, against the holes $c_0$ and $c_1$
in the two spin channels; exact, zero everywhere. \textbf{c},~Edge $c_0+c_1=1$, on which the hole is shared between the
channels, relative to the native cation (medians and 10th--90th percentiles over the scanned molecules); exact, zero.
\textbf{d},~Derivative discontinuity $\kappa$ at the neutral integer against the difference of the two channel slopes at the
neutral point; dashed, $y=x$.}
\label{fig:chargespin}
\end{figure}

The two channels have different slopes, $\partial E/\partial c_0-\partial E/\partial c_1=\chanAsymPolar$ (MACE-POLAR-1)
and \chanAsymAim~eV/$e$ (AIMNet2-NSE), and this difference equals the derivative discontinuity $\kappa=E'(0^+)-E'(0^-)$ of the
one-dimensional path through the integer, which leaves channel 0 on the cation side and channel 1 on the anion side
(median deviation \chanKappaDiffPolar\ and \chanKappaDiffAim~meV; Supplementary Fig.~\ref{fig:chargespin}d). If the
energy were symmetric under exchange of the channels and differentiable at the neutral point, the two slopes would be
equal and $\kappa\equiv0$. By contrast, even semilocal Kohn--Sham DFT (whose exchange--correlation derivative
discontinuity $\Delta_\mathrm{xc}$ vanishes) still retains a nonzero derivative discontinuity of the total energy, equal to its Kohn--Sham orbital gap
$\kappa=\Delta_\mathrm{KS}=\epsilon_\mathrm{LUMO}-\epsilon_\mathrm{HOMO}>0$, because the added electron switches from
the HOMO to the LUMO; a smooth spin-exchange-symmetric orbital-free MLIP has no orbital-occupation jump and therefore
$\kappa\equiv0$. The two doublets with the hole, or the extra electron, in one channel or the other, degenerate in exact
theory, differ by a median of \polarFlipAbs\ and \aimFlipAbs~eV; along the fractional-spin edge between them the energy
bows below the chord for \polarEdgeBelow\% and \aimEdgeBelow\% of the molecules, whereas the flat-plane condition
requires a constant energy.\cite{morisanchez2009flatplane} The native labels never select the swapped channel, so these
are properties of the models' internal constrained scans.

\begin{figure}[!htbp]
\centering
\includegraphics[width=\textwidth]{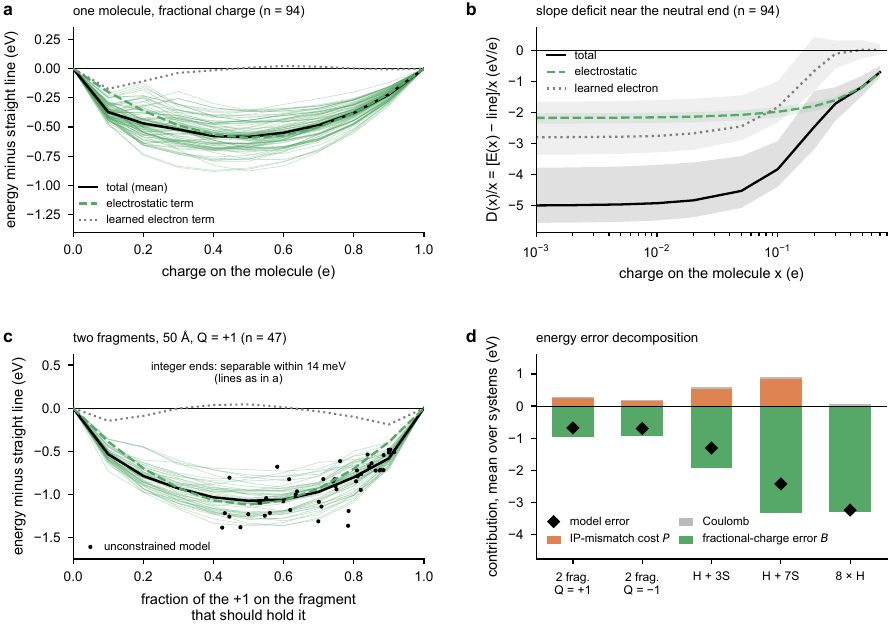}
\caption{\textbf{MACE-POLAR-1 in detail.} \textbf{a},~Single molecules at fractional charge minus the straight line
between the integer states (cations; thin lines, molecules; thick lines, mean total, electrostatic and learned terms).
\textbf{b},~$D(q)/q$ near the neutral end. \textbf{c},~Two fragments 50~\AA\ apart: pair energy against the constrained
split; dots, the unconstrained model at its own split. \textbf{d},~Decomposition by equation~(5), means over systems:
two fragments at $Q=\pm1$, one molecule $H$ with three or seven spectators $S$ ($H+3S$, $H+7S$) and eight copies of
$H$ ($8\times H$); $H$, the lower-IP molecule of a pair.}
\label{fig:polarmech}
\end{figure}

\begin{figure}[!htbp]
\centering
\includegraphics[width=\textwidth]{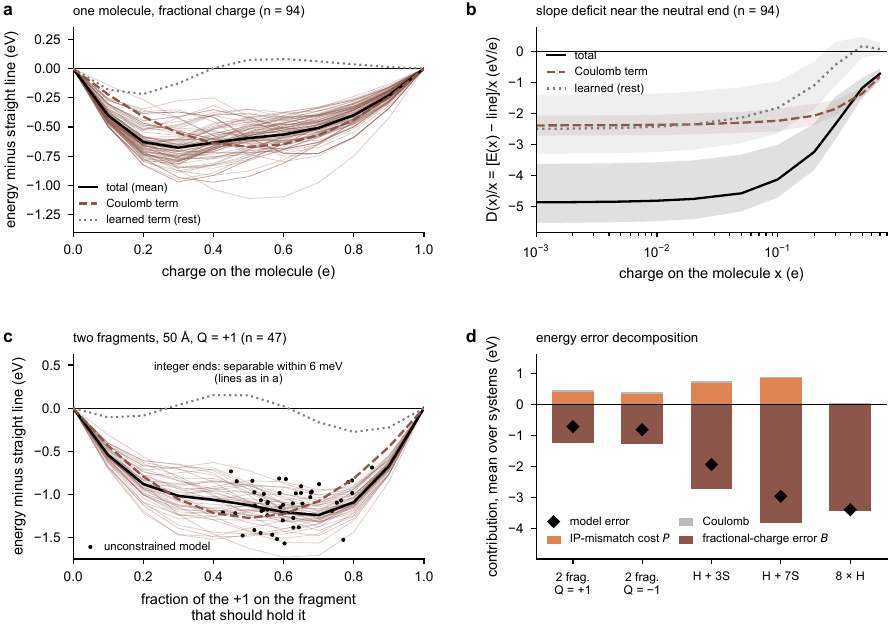}
\caption{\textbf{AIMNet2-NSE in detail.} As Supplementary Fig.~\ref{fig:polarmech}: \textbf{a},~single molecules at
fractional charge (Coulomb term of the predicted charges and the rest of the energy); \textbf{b},~$D(q)/q$ near the
neutral end; \textbf{c},~two fragments 50~\AA\ apart against the constrained split; \textbf{d},~decomposition by
equation~(5).}
\label{fig:aimnet}
\end{figure}

\paragraph{Electrostatic bowing.} An electrostatic energy $E_\mathrm{es}(q)=\tfrac12\mathbf p(q)^{\mathsf T}\mathbf K\mathbf p(q)$ in charges
and multipoles that vary linearly with the charge, $\mathbf p(q)=\mathbf p_0+q\,\Delta\mathbf p$, deviates from its
linear interpolation between $q=0$ and 1 by
\[
D_\mathrm{es}(q)=E_\mathrm{es}(q)-(1-q)E_\mathrm{es}(0)-qE_\mathrm{es}(1)=-\tfrac12\,q(1-q)\,\Delta\mathbf p^{\mathsf T}\mathbf K\,\Delta\mathbf p\leq 0
\]
whenever $\mathbf K$ is positive semidefinite (as for the Coulomb energy of smeared charge densities). In exact theory
the rest of the energy cancels this bowing, and training data at integer charges need not constrain it. Learned terms
contribute as much as the electrostatics: of the initial-slope error of \slopeCat~eV/$e$ at the neutral end of the cation
branch of MACE-POLAR-1, \slopeEsCat~eV/$e$ come from the electrostatics and \slopeElCat~eV/$e$ from the learned electron
term (medians; Supplementary Table~\ref{tab:mechanism} and Supplementary Figs.~\ref{fig:polarmech} and~\ref{fig:aimnet}).
Correcting the electrostatics alone would therefore not restore the derivative discontinuity.

\snote{Supplementary Note 4. Periodic tests}
Models and settings of Baldwin \textit{et al.} (Zenodo 10.5281/zenodo.21610371):\cite{baldwin2026designspace} global
charge embedding (MACE, mace-torch 0.3.17) and the fixed-point models (mace-scf 0.4.4; periodic electrostatics, 80 SCF
steps, tolerance $10^{-8}$, mixing 0.25, constant-charge mode, initial Fermi level $-8$~eV), evaluated without forces.
The 242-atom cell is the authors' PBE-relaxed neutral vacancy; supercells stack $N$ copies along $c$, up to $N=8$ for
the fixed-point models ($N=6$ and 8 at $Q=+1$ only) and $N=6$ for the global embedding. Fractional total charges use the constant-charge mode;
Fermi-level scans use the same models with the charge constraint off and read the charge from the density
coefficients. Cells with vacancies of different geometries (the authors' four 242-atom oxygen-vacancy configurations---neutral VO,
negatively charged Vm, positive dimer Edi and puckered Epuc---in the same atom order) were strained to their mean
lattice ($\leq$0.3\%) and stacked exactly; for them the global embedding obeys equation~(2) to within
\sioHetDev~eV. In the charging-energy scan, the second cell of a pair is $\mathbf R(\lambda)=(1-
\lambda)\mathbf R_\mathrm{VO}+\lambda\mathbf R_\mathrm{Edi}$, $0\leq\lambda\leq1$.

A defect-free cell is outside the training data of these models (the fixed-point solution does not converge for it), so spectator tests with defect-free cells were not used.

\paragraph{Charges of cells.} The hole on a cell is the change of the charges summed over all atoms of that cell (pair
at $Q=+1$ minus pair at $Q=0$), which partitions the added charge exactly. Charges within a radius of the vacancy are
not used: a single cell holds only \sioQvacMin--\sioQvacMax~$e$ of its $+1$ charge within 3.5~\AA, and this fraction
changes with the geometry. For the double-vacancy structures relaxed by the authors, each 242-atom half (with $c/2$)
serves as the single-cell reference for the charging energies; their neutral pair energies differ from the sums of
their halves by \sioNonAddMb, \sioNonAddLin\ and \sioNonAddNl~eV (many-body, one-body linear, one-body nonlinear).

\paragraph{Stacks.} For $N$ identical cells and a solution that keeps their equivalence, the stack is the single cell at
charge $1/N$ repeated, so its energy is $N\,E(1/N)$ of one cell and its error is $N\,D(1/N)$ exactly
(Supplementary Fig.~\ref{fig:sio2}a); identical stacks test the single-cell curve and whether the solution stays symmetric. Neighbouring cells of a stack interact, so stacks are not the non-interacting fragments of equation~(1), and main-text Fig.~5a lists the size consistency of these models as not tested. The many-body model gives \sioBigMbSix\ and
\sioBigMbEight~eV for six and eight cells (vacancy regions equal to within $10^{-3}$~$e$), approaching
$D'(0^+)=\sioSlopeMb$~eV; the one-body linear model gives \sioBigLinSix\ and \sioBigLinEight~eV ($D'(0^+)=\sioSlopeLin$~eV);
the one-body nonlinear model breaks the symmetry for eight cells (vacancy regions differing by up to
\sioBigNlEightSpread~$e$) and gives \sioBigNlSix\ and \sioBigNlEight~eV. For two cells of different geometry the
periodicity argument fails, and the stack is not the sum of its cells. Along the charging-energy scan ($\mathbf R(\lambda)=(1-\lambda)\mathbf R_\mathrm{VO}+\lambda\mathbf R_\mathrm{Edi}$, $0\leq\lambda\leq1$), the charging-energy error of
the stack and that of the two single cells at the same whole-cell split agree at $\lambda=0$, by periodicity, and part as
the second cell approaches the positive geometry, by \sioStackNonAddMax\ to \sioStackNonAddMin~eV at $\lambda=1$
(Supplementary Fig.~\ref{fig:sio2split}b). Single-cell charging-energy differences therefore do not determine where the hole should sit in such
a stack, and the division of the hole (Supplementary Fig.~\ref{fig:sio2split}a) is reported without a reference; PBE
was not computed for these structures. Along the scan the many-body model first moves the hole away from the cell with
the lower charging energy before moving a few per cent toward it.

\paragraph{Fermi level and neutralizing background.} For one vacancy cell, energies $E(Q)$ and Fermi levels $\mu(Q)$ at
fixed charge ($|Q|\leq1$, grid 0.02--0.1~$e$; $[-0.7,1]$ for the one-body nonlinear model, where $Q=-1$ is unavailable) were compared with $-\mathrm dE/\mathrm dQ$, the finite-difference
derivative on the charge grid. The deviation $\delta_\mu(Q)=\mu(Q)+\mathrm dE/\mathrm dQ$ vanishes for a variational model, such as constant-potential and charge-equilibration potentials whose Fermi level is $-\mathrm dE/\mathrm dQ$ by construction;\cite{song2026tccp,li2026hidden} its
median magnitude over $0.05\leq|Q|\leq0.95$ is \muDevLin--\muDevMb~eV. Subtracting its median, the best constant, which
absorbs any charge-independent offset between the Fermi level and the energy (an energy term linear in $Q$), leaves
\muGaugeMin--\muGaugeMax~eV (\muGaugeAltMin--\muGaugeAltMax~eV with one-sided differences or local cubic fits instead of central differences), whereas over $0.02\leq Q\leq0.98$ the Fermi level itself shifts by only
\muRangeMin--\muRangeMax~eV across models (0.9~eV many-body). A same-system energy-functional checkpoint, the
natural external positive control, is not part of the public release. We estimate a neutralizing-background term quadratic in $Q$ by the Madelung energy of a
point charge in a cubic cell of the same volume without screening, $-\alpha k_\mathrm eQ^2/2L=-cQ^2$ ($\alpha=2.837$, $L=V^{1/3}$) with
$c=\sioBgC$~eV$/e^2$; a distributed or screened charge or the actual cell shape changes this estimate, which is not a
bound. Omitted from one of the two, such a term would add to $\delta_\mu$ a part $2cQ$ linear in $Q$, an order of magnitude
below the swing of $-\mathrm dE/\mathrm dQ$ across one charging, from \muSlopeHi\ to \muSlopeLo~eV. In this estimate the
same term is the only deviation from linearity of a jellium-background reference: its deviation, $+c|Q|(1-|Q|)$
between adjacent integers, lies above the chord on both branches, by \sioBgHalf~eV at half charge (Supplementary
Fig.~\ref{fig:periodic}), whereas the models have $D'(0^+)$ of \sioSlopeLin\ to \sioSlopeMb~eV.

\paragraph{Fixed-$\mu$ scans, continuation and mode non-uniqueness.} The fixed-Fermi-level scans (31 values) converged to
residuals below $10^{\muConvExp}$ at every point. Repeating them with each point started from the previous point's
converged density, sweeping the Fermi level upward and downward, reproduces the charges to \muHystMaxMilli~m$e$ in the
many-body and one-body linear models, with the same six rising steps in the many-body model: no hysteresis or other
branch appears under these initialization and continuation protocols. Within the many-body model's own neutral range (the
Fermi levels between its $(+/0)$ and $(0/-)$ levels, where its integer energies make the neutral cell most stable), its
returned charge sweeps from \muWinMbHi\ to \muWinMbLo~$e$,
whereas the charge that minimizes its own $E(Q)+\mu Q$ stays within \muOwnMbMax~$e$ of neutral (Supplementary Fig.~\ref{fig:levels}a).

The two modes of the code do not always reach the same state, however. At the charge returned at fixed $\mu$, the
fixed-charge mode of the one-body models reproduces the energy to within \sioModeOneMax~eV and the Fermi level to within
0.02~eV, but in the many-body model it reaches a different state for $-7.5\lesssim\mu\lesssim-3.8$~eV, higher by up to
\sioModeDEmax~eV and with a Fermi level up to \sioModeDmuMax~eV lower: a converged fixed point is not unique. Whichever
states are compared, those returned at fixed $\mu$ are not equilibrium states of the model's own energy. At the $\mu$ at
which they are returned, $E+\mu Q$ exceeds the minimum over the interpolated fixed-charge curve by a median of
\sioOmegaMedMin--\sioOmegaMedMax~eV (largest \sioOmegaMax~eV), and directly over the discrete set of explicitly
converged fixed-charge and fixed-$\mu$ states $\mathcal S$ (without interpolation) by medians of 1.15--1.30~eV (exceeding
0.05~eV in 56 of \sioHullTot\ cases, up to 3.74~eV). Independently of any offset of $\mu$, \sioHullN\ of
the \sioHullTot\ states of the three models (those returned within each model's fixed-charge domain, inside $|Q|\leq1$) lie above the lower convex hull of all states found, by up to
\sioHullMax~eV (main-text Fig.~4d); such a state never minimizes $E+\mu Q$ for any $\mu$, whereas a state on the hull is not
thereby shown to be an equilibrium state. Adding or subtracting the full unscreened cubic jellium estimate ($\pm\sioBgC\,Q^2$~eV) uniformly across all evaluated states still leaves 32 of \sioHullTot\ states above the lower convex hull by up to 2.99~eV ($+\sioBgC\,Q^2$) and 49 of \sioHullTot\ states above the hull by up to 3.42~eV ($-\sioBgC\,Q^2$). The charge that minimizes $E(Q)+\mu Q$ was obtained on a local cubic
interpolation of $E(Q)$ (4001 points) within each model's fixed-charge domain, the common domain of the two scans; for the one-body nonlinear model the $Q=-1$ state, and therefore the neutral
range, is not available.

\snote{Supplementary Note 5. Reference calculations}
Supplementary Table~\ref{tab:refsets} lists every reference set with its code, basis, integral approximation, population analysis and treatment of the ions. Recomputing the nested phenol--water reference clusters ($n=0$ to \dftClNmax) in GPU4PySCF with exact integrals, the cation started from the neutral density and Mulliken populations reproduces the ORCA IPs (RIJCOSX, default guess) to within \xcodeClMaxMeV~meV and the Hirshfeld spin on phenol to within \xcodeSpinDevMax. For these systems, code, integral approximation and starting guess change neither the state nor its energy, and the two population schemes agree on where the hole sits; apart from the dispersion check, the basis set (def2-SVPD for clusters, def2-TZVPD otherwise) is the only difference in level of theory between reference sets.
Ten cationic pairs 50~\AA\ apart were computed with $\omega$B97M-V/def2-TZVPD (ORCA 6.1, RIJCOSX): the eight with the
smallest MACE-POLAR-1 IP differences (\dftGapMin--\dftGapMaxComp~eV at the reference level) and two controls
(\dftGapControlLo\ and \dftGapControlHi~eV). Each pair was started from the default guess and from merged fragment
orbitals with the charge on either fragment. The lowest of the three solutions obeys equation~(1) to within
\dftMaxAbsStwo~meV and carries the full charge on one fragment (Mulliken charge \dftQholderMin~$e$); every solution lies
within \dftSolDev~meV of one of the two integer-charge states. An SCF stability analysis (three roots; restart along
unstable directions) confirms the lowest solution for \stabVNStable\ of the \stabVN\ pairs. For the pair with the
smallest IP difference, \stabVGap~eV, which lies below the functional's own end-slope criterion ($g_0=\stabVDIc$~eV,
dimensionless ratio $\eta\equiv\Delta I/g_0=\stabVEta$), the analysis finds a lower solution in which
\stabVMoved~$e$ has moved (parabolic estimate $(1-\eta)/2=\stabVMovedPred$), \stabVLower~meV below the integer state. $\omega$B97M-D3(BJ)/def2-TZVPP gives \stabDNStable\ of
\stabDN\ stable pairs; for the smallest-$\Delta I$ pair ($\eta=\stabDEta$) \stabDMoved~$e$ moves (parabolic estimate $(1-\eta)/2=\stabDMovedPred$) and
the energy drops by \stabDLower~meV. End slopes from Janak's theorem over the \dftJanakNmol\ molecules give
$D'(0^+)=\dftJanakDpZero$ and $D'(1^-)=\dftJanakDpOne$~eV (medians, $\omega$B97M-V) and $g_0=\dftJanakDIc$
($\omega$B97M-V) and \stabDJanakDIc~eV ($\omega$B97M-D3(BJ)) for the median pair. For \dftHolderDiffer\ of the ten pairs
the functional and MACE-POLAR-1 disagree on which fragment should hold the charge, as expected for IP differences this small.
GFN2-xTB, the reference of the controlled backbone, is a self-consistent tight-binding method, a class in which
SCC-DFTB shows delocalization error;\cite{lundberg2012dftb,lutsker2015lcdftb} its end slopes were not computed, but a model trained only
on integer charge states receives no information about fractional charges from it.

\paragraph{Random pairs.} To test whether the accuracy test depends on how its molecules were chosen, \randDrawn\ of the \nPairs\ pairs were drawn at random (fixed seed; references computed before were reused), and the IPs of their molecules were computed with $\omega$B97M-V/def2-TZVPD (UKS, density fitting, GPU4PySCF; Supplementary Table~\ref{tab:random}). Every cation was also restarted from the converged neutral density and the lower converged state kept; the default atomic guess had converged to excited cation states for \randExcitedN\ molecules (by up to \randExcitedMax~eV) and had failed for one, so all \randN\ pairs with \randMolN\ distinct molecules are included. The seven
spin-aware models reproduce them with median absolute deviations of \randIPMedMin--\randIPMedMax~eV (at most
\randOutMax\ molecules per model above 1~eV), and the size-consistency error of a pair exceeds the larger IP error of its
two molecules in \randAbove\ of \randTot\ model--pair combinations (Supplementary Fig.~\ref{fig:pairs}, open symbols); the exceptions
are pairs with a molecule whose IP is itself in error by up to several electronvolts, and pairs for which UMA or
OrbMol-v2 err little.

\paragraph{Fractional occupations.} Six molecules of the scanned pairs (IPs \dftFracIPmin--\dftFracIPmax~eV
at this level), p-benzoquinone and TCNE were computed with GPU4PySCF~1.9.3\cite{li2025gpu4pyscf,wu2025gpu4pyscf} (PySCF~2.15.1\cite{sun2020pyscf})
at $\omega$B97M-V/def2-TZVPD with density fitting, unrestricted, at the geometries of the model scans. A fraction
$x\in\{0.1,0.25,0.5,0.75,0.9,1\}$ of an electron was removed from the highest occupied $\beta$ orbital (cation branch)
or added to the lowest unoccupied $\alpha$ orbital (anion branch). Occupations were reassigned in aufbau order at every
SCF step, each point started from the density of the previous one, and all points converged ($10^{-9}$~$E_\mathrm h$).
The slopes over the first tenth of an electron agree with Janak's theorem, $D'(0^+)=-\epsilon_\mathrm{HOMO}-I$, to within
\dftFracJanakDev~eV/$e$. On both branches the deviation from linearity stays within 0.07~eV (largest 0.063~eV). The localization thresholds of two copies, $\max_t[-D(1-t)-D(t)]/t$ on this grid, are at most \dftFracDIcCatMax~eV for removing and
\dftFracDIcAnMax~eV for adding charge; the three values above 0.1~eV on the anion branch belong to molecules whose
anion is unbound at this level (negative EA). For the same molecules both models reproduce the reference IPs to within
\fracIPdevMax~eV and the electron affinities of the three bound anions to within \fracEAboundDevMax~eV, but lie
\fracHalfMin--\fracHalfMax~eV below the straight line at half an electron and have localization thresholds of
\fracDIcMin--\fracDIcMax~eV (Supplementary Table~\ref{tab:frac} and Supplementary Fig.~\ref{fig:critical_pairs}b). The single-molecule IPs of Supplementary Table~\ref{tab:ipacc} (\ipAccN\ distinct QM9 molecules) come from these calculations and from the ten pairs; Supplementary Fig.~\ref{fig:pairs} uses those of the ten selected pairs.

\paragraph{Pair statistics.} The pair error exceeds the larger monomer IP error in \pairAbove/\pairTot\ selected and
\randAbove/\randTot\ random model--pair combinations (Supplementary Fig.~\ref{fig:pairs}). Against $\omega$B97M-V, the pair IP
$E_{AB}(+1)-E_{AB}(0)$ deviates from the lower monomer IP by medians of \aipMedBcMin--\aipMedBcMax~eV in
global-embedding models and \aipMedOrbtwo--\aipMedUma~eV in the others, exceeding the larger monomer IP error in \aipAbove/\aipTot\
combinations. Neutral pairs stay nearly additive ($|S_1|$ medians $\leq\sOneMedMaxMeV$~meV, at most \sOneMaxMeV~meV),
so $S_2$ equals the error of the pair IP, $S_2-S_1$, within that margin. In AIMNet2-NSE the higher-IP molecule
holds most of the hole for IP differences up to \redoxAimWrongDI~eV. QM9 molecules may overlap the training sets of the
public models, which affects the comparison of monomer accuracy but not the reference-free test.

\snote{Supplementary Note 6. Model settings, OrbMol readout and OrbMol-v2 decomposition}
\paragraph{Settings.} OrbMol and OrbMol-v2 used the checkpoints orb-v3-conservative-omol-20250820 and orbmol-v2-teqabfhg-20260523 in float32 with highest-precision matrix products, the AceFF models float32, and DPA4-Plus the checkpoint DPA4-Plus-OMol25-100M-v20260820 (charge and spin multiplicity as input, default $[0,1]$; Supplementary Note~7). MACE-POLAR-1 applies its Fukui-weighted normalization at the initial step and at each polarization update (Supplementary Note~2). AIMNet2-NSE was evaluated in single precision: for 64 copies of four bound-anion molecules at $Q=-1$, 0 and $+1$, double precision changes the errors by at most \aimFsixtyfourMeV~meV, and listing the fragments in the opposite order changes energies by at most \aimNoiseMax~meV. Large systems were evaluated without forces, which gives identical energies (verified for $N\leq8$); DPA4-Plus and MACE-OMOL-0 at $N=128$ EC molecules exceed the memory of a 16-GB V100.

\paragraph{OrbMol.} The energy head of OrbMol (orb-models 0.7.0, \texttt{EnergyHead} with mean node aggregation and
per-atom-average prediction) returns the number of atoms times a multilayer perceptron (MLP) of the node features averaged over the whole
system. For $N$ identical copies the average equals that of one copy, and the energy is additive; the error of 64 copies
follows equation~(2) with a median deviation of \moreOrbOneReplSixtyFourDev~eV (largest \orbOneCopiesMax~eV, single
precision). For unlike fragments the average mixes their features before the nonlinearity: the deviation from
equation~(2) has a median of \orbOnePairMedMeV~meV for pairs at 50~\AA\ (largest \orbOnePairMax~eV),
\orbOneSpectMed~eV for one molecule with up to 63 spectators (largest \orbOneSpectMax~eV) and \orbOneSpinMed~eV for the
spin test (largest \orbOneSpinMax~eV). The triplet errors of OrbMol-v2 follow the singlet--triplet gaps with a median
deviation of \orbTwoSpinMedMeV~meV; \orbTwoSpinBig\% of the pairs deviate by more than 50~meV (largest
\orbTwoSpinMax~eV).

\paragraph{UMA.} UMA (uma-s-1p2p1, OMol task) embeds the global charge and spin on every atom and mixes linear
experts with coefficients computed from the elemental composition, charge and spin of the whole system. For fragments of the
same elemental composition the coefficients nearly equal those of each fragment alone (Supplementary Note~10), the
energy is nearly additive and the error is that of a global embedding: \umaCopiesSixtyFour~eV for 64 identical copies sharing one charge. For unlike fragments the coefficients
change with what else is in the system: the median error is \figOneUma~eV for the 300 pairs at 50~\AA, larger for pairs
of similar elemental composition, \umaSpectTwo~eV for one molecule with one spectator and \umaSpectSixteen~eV with fifteen, as for
the global-token and mixture-of-experts routes of the controlled backbone (Supplementary Table~\ref{tab:routes}). The
singlet dissociation errors again equal twice the single-radical singlet-label error (Supplementary
Table~\ref{tab:singlet}).

\paragraph{OrbMol-v2.} \texttt{LatentChargeHead.forward} centres the per-atom outputs $m_i$ of its MLP and adds
$Q/n$ to every atom of a system of $n$ atoms. The patch replaces $Q$ in this shift by a prescribed fragment charge $q$
and leaves the charge--spin conditioner, which embeds the global $(Q,M)$ on every atom, unchanged; with $q=Q$ it
reproduces the native energy to 0.001~meV. For each of the 47 parent pairs, $e(1,q)$ was evaluated at the cation labels
for $q$ between 0 and 1 (including $1/N$ for $N=2,\dots,64$), together with $e(0,0)$, $e(1,1)$ and the raw sums
$\sum_{i\in X}m_i$ at the cation labels, from which the uniform shift assigns the fragment charges of a system with
spectators, $q_X=\sum_{i\in X}m_i-n_X\langle m\rangle+n_X/n$. Coulomb energies between fragments use point charges at the
fragment centres. The single-molecule $B_\mathrm{copy}$, median \orbBsingle~eV, equals the slope of a two-term fit $\Delta E_N=B_\mathrm{copy}(N-1)+C'(1-1/N)$ of the measured series (\orbBfit~eV; mean absolute difference \orbBmae~meV). The two-term expansion $N\,B_\mathrm{copy}+\Delta_0+E_\mathrm C$ of equation~(6) (where $\Delta_0\approx C'-B_\mathrm{copy}$, exact for quadratic $e(1,q)$) deviates from the measured errors of copies (Supplementary Fig.~\ref{fig:orbmol}) by medians of \orbAsymTwo~eV at $N=2$ and \orbAsymSixtyFour~eV at $N=64$, as its $O(1/N)$ remainder implies; main-text Fig.~1e uses the full form $N[e(1,1/N)-e(0,0)]-I+E_\mathrm C$, whose median deviation is below \orbFullMedMeV~meV at every $N$; with
spectators the charge on $H$ falls from \orbQhTwo~$e$ at $N=2$ to \orbQhSixtyFour~$e$ at $N=64$. For
identical-composition fragments OrbMol and UMA follow main-text equation~(2) within \replOrbDevMaxPct\% and
\replUmaDevMaxPct\% (UMA's routing also depends weakly on system size); on similar-composition pairs UMA errs by up
to $+8.8$~eV (90th percentile; maximum $+10.1$~eV).

\snote{Supplementary Note 7. Realistic systems and wider charge sets}
Supplementary Table~\ref{tab:real} lists the realistic tests for every model (Methods). For the closed-shell ions with
63 distant waters, the global-embedding models give the same error for every ion of a given sign: each water receives the
ion's labels, those of a singlet ion that no water molecule can be, and contributes its energy change under them
(equation~(2) in its general form; Supplementary Fig.~\ref{fig:realistic}a); OrbMol, whose readout averages node features over the system, departs from it. The
contribution per water is small because MACE-OMOL-0 and DPA4-Plus hardly respond to any label on water: an isolated
water molecule has an IP of \waterIPOmol\ and \waterIPDpa~eV in these models, against \waterIPPolar~eV in MACE-POLAR-1
and \waterIPAim~eV in AIMNet2-NSE, and a label that the electron count forbids is answered almost as a neutral molecule
(Supplementary Table~\ref{tab:labels}). The reference-free test of equation~(1) is blind to such fragment errors,
which here make the global-embedding error per water small.

\paragraph{Protocols.} The closed-shell ions (methylammonium, ammonium, Na$^+$, acetate, Cl$^-$) were combined with $N-1$ water molecules on a cubic grid 55~\AA\ apart, against the ion at its charge with neutral singlet waters; NaCl and an ion pair (CH$_3$NH$_3^+$/CH$_3$COO$^-$) were dissociated at $Q=0$ up to 50~\AA, against the lower of the neutral radicals and the ions with their Coulomb attraction (AIMNet2-NSE does not support Na). Label responses were evaluated for H$_2$O, NH$_3$, CH$_4$, CH$_3$ and OH at charges $-1$ to $+1$ and multiplicities 1 to 3, and labels allowed by the electron count again for four water geometries (G2, O--H bonds $\pm5\%$, MMFF), the water dimer and ten G2 molecules, with the charge and multiplicity read back from the network input of the MACE models and of DPA4-Plus. For the multicharge-stability test, the molecules of the 300 pairs at 50~\AA\ were evaluated at charges $-2$ to $+2$ (lowest of the multiplicities evaluated), and the lowest integer charge assignment with fragment charges in $\{-1,0,1\}$ was compared with that in $\{-2,\dots,2\}$. In the two-region cluster constraint, one region spanning the system reproduces the native energy to \clCheck~meV; the spin of AIMNet2-NSE is the difference of its two spin-channel charges.

\paragraph{Phenol--water clusters.} The clusters are nested (each keeps the $n$ waters closest to phenol in one relaxed
cluster of 512), so a change with $n$ comes from added outer waters, not from a new configuration. The $\omega$B97M-V
reference keeps the unpaired spin on phenol (at least \dftClSpinMin) up to $n=\dftClNmax$; the change of its Hirshfeld charge on phenol on ionization falls to \dftClHoleMax~$e$, consistent with polarization of the first shells by the cation; Hirshfeld charges are defined differently from the models' internal charges, so the two are compared only qualitatively. Supplementary Table~\ref{tab:cluster}
compares the native models with the waters beyond the nearest 32 constrained to zero net charge and zero net spin (both spin channels set to zero). In MACE-POLAR-1 the
constraint keeps \clPolarConQMin--\clPolarConQMax~$e$ on phenol and raises the cation energy by up to
\clPolarConCost~eV, and the IP still rises with $n$. Its IP is the sum of the model's electrostatic and electron-energy
outputs; the local interaction energy does not depend on the charge (changes below 0.1~meV). The electrostatic part
falls from \clPolarEsSmall\ to \clPolarEsBig~eV between $n=16$ and 256, and the electron-energy part grows by
\clPolarElRise~eV between $n=64$ and 256 natively and by \clPolarElRiseCon~eV with the constraint, so net charge transfer alone cannot explain the rise, which follows the response of the learned electron-energy term to added outer shells. Targets set to the native region charges reproduce the native IP to within
\clClosurePolarMin--\clClosurePolarMax~eV (AIMNet2-NSE: \clClosureAimMax~eV), below the effect of the constraint. The two spin channels of MACE-POLAR-1 are
model-internal quantities that are not trained against spin densities; in the cation their populations reach
\clPolarSpinPhenolMax\ on phenol and range from $-0.9$ to $+\clPolarSpinMax$ on whole water shells, with opposite signs on neighbouring shells
(Supplementary Fig.~\ref{fig:cluster_spin}). A local population above one does not by itself violate the doublet constraint, which
concerns the total, but the reference keeps the unpaired spin on phenol, so these populations are not interpreted as
spin densities in the main text. In AIMNet2-NSE the constraint lowers the cation energy for $n\geq128$, by up to \clAimConGain~eV, and the neutral energy by up to
\clAimConNeutral~eV: the native charges are not at the minimum of the model's own energy. Neither result depends on
where the boundary is drawn (Supplementary Table~\ref{tab:region}): with 16, 32, 64 or 128 inner waters,
MACE-POLAR-1 keeps \regPolarQMin--\regPolarQMax~$e$ on phenol at $n=256$ while its IP rises to
\regPolarIPMin--\regPolarIPMax~eV, and the constraint lowers the AIMNet2-NSE cation energy at $n=512$ by
\regAimShiftMin--\regAimShiftMax~eV. The spin-independent AceFF models take no spin input, so the radical cations of the cluster test
and the radical pairs of the dissociation test lie outside their scope; their closed-shell ions do not.

\paragraph{Dissociating radicals.} At 50~\AA\ every error of the singlet radical pairs equals twice the model's single-radical singlet-label error (its energy with a singlet label, leaving it without net spin, relative to its doublet), to within
\singletIdMaxMeV~meV (Supplementary Table~\ref{tab:singlet}). The exact limit is two doublet radicals, and OMol25
computes bond-breaking singlets with broken symmetry,\cite{levine2025omol25} so its data allow this limit. In the global-embedding models each radical receives the
singlet label itself; in the charge-normalized models each receives zero net spin. For the triplets the global-embedding models
follow $2[E(X;0,3)-E(X;0,2)]$ to within \tripletIdMaxMeV~meV, whereas the charge-normalized models give each radical one
unpaired electron and err by at most a few meV. A radical without net spin is an equal mixture of its two doublets,
whose exact energy is that of a doublet;\cite{morisanchez2009flatplane} MACE-POLAR-1 happens to satisfy this for the
methyl radical and not for hydroxyl, AIMNet2-NSE for neither. Moving the spin of one radical between the channels at
fixed total charge (Supplementary Fig.~\ref{fig:spin}a) shows the whole curve: for MACE-POLAR-1 it stays within \spinPolarMeMax~eV
of the doublet for methyl but rises to \spinPolarOHzero~eV at zero spin and \spinPolarOHflip~eV for the flipped doublet
of hydroxyl, which exact theory makes degenerate with the original; for AIMNet2-NSE it rises to \spinAimMeZero\ and
\spinAimOHzero~eV at zero spin and \spinAimMeFlip\ and \spinAimOHflip~eV for the flipped doublets (methyl, hydroxyl)
and falls up to \spinAimBelow~eV below the doublet at intermediate spin. The realized spin equals the target at every
point (to $10^{-4}$).
The singlet errors are therefore part of a spin energy surface that is neither flat nor symmetric under spin flip, not
a property of the singlet label alone.

\paragraph{Small-molecule ionization energies.} The near-zero IP of water in MACE-OMOL-0 and DPA4-Plus was re-checked
(Supplementary Table~\ref{tab:recheck}). The charge and multiplicity that the MACE calculator places in the network
input are those requested (total charge 1, multiplicity 2 for the cation). The IP of water is at most \recheckWaterMax~eV
for four geometries (G2, both O--H bonds stretched or compressed by 5\%, MMFF) and is also near zero for HF; in
MACE-OMOL-0 NH$_3$, CH$_4$, CH$_3$OH, C$_2$H$_6$ and ethanol have IPs of \recheckOmolSmallMin--\recheckOmolSmallMax~eV, and in
DPA4-Plus methanol, ethanol, acetone and CO$_2$ have 0.18--0.91~eV, whereas both give the water dimer
\recheckDimerMin--\recheckDimerMax~eV and benzene about 9~eV. MACE-POLAR-1, AIMNet2-NSE and OrbMol-v2 give all these
molecules IPs of 9--16~eV. The small values are therefore properties of these two models for small molecules, not of the input.

\paragraph{DPA4-Plus input.} DPA4-Plus takes the charge and the spin multiplicity as one two-component input (default
$[0,1]$). Recording this input at the network evaluation for each label confirms that the requested labels arrive:
$[1,2]$ for the cation, $[-1,2]$ for the anion, and $[1,4]$ and $[0,3]$ for two high-spin labels. Its ASE calculator
decides whether to recompute from the structure alone, so changing only the labels returns the cached energy of the
previous label; every calculation here resets the calculator before each label. With the labels verified, the IPs are
\dpaIPwater~eV for water, \dpaIPmeoh~eV for methanol and \dpaIPbenz~eV for benzene, and the quartet-cation and
triplet-neutral labels give the energy of the neutral singlet to within \dpaHighSpinMaxMeV~meV for all three molecules:
the model hardly responds to these labels, and for water and methanol hardly even to the doublet cation label that the electron count allows.

For the charge-set test,
every molecule of the 300 pairs at 50~\AA\ was evaluated at charges $-2$ to $+2$; in MACE-OMOL-0, DPA4-Plus, OrbMol and spin-independent AceFF-1.0 the second
ionization energies are negative for most molecules (medians \csBcIPtwoMax\ to \csBcIPtwoMin~eV), so a minimization over
the wider set selects dications (230--600 of \csN\ cases), whereas UMA (+14.6~eV), the charge-normalized models and OrbMol-v2 give \csSmIPtwoMin--\csSmIPtwoMax~eV (zero changed cases).

\begin{table}[!htbp]
\centering\footnotesize
\caption{\textbf{Realistic systems} (eV). \textbf{a},~Ion columns: error of the ion with 63 distant waters ($N=64$)
relative to the ion and neutral waters; MeNH$_3^+$, methylammonium. IP: vertical ionization energy of phenol with 32
waters ($\omega$B97M-V \dftClIPthirtytwo~eV) and with the most waters evaluated ($n$ in parentheses). \textbf{b},~Dissociation:
error at 50~\AA\ at $Q=0$ for singlet (S) and triplet (T) states relative to two doublet radicals, and for NaCl and the
ion pair relative to the lower of the radicals and the ions with their Coulomb attraction (the NaCl error of
MACE-POLAR-1 is analysed in Supplementary Note~2). Charge set: cases (of \csN)
in which fragment charges of $\pm2$ lower the minimum, and the median second ionization energy IP$_2$. $^\dagger$No spin
input; $^\ddagger$odd-electron states, outside the scope of models without spin input (shown for completeness, not used
for conclusions). AIMNet2-NSE does not support Na.}
\label{tab:real}
\textbf{a}\quad ions with distant waters and solvated phenol\\[2pt]
\begin{tabular}{lrrrrrrr}
\toprule
& \multicolumn{5}{c}{ion + 63 waters} & \multicolumn{2}{c}{phenol IP}\\
\cmidrule(lr){2-6}\cmidrule(lr){7-8}
model & MeNH$_3^+$ & NH$_4^+$ & Na$^+$ & AcO$^-$ & Cl$^-$ & $n=32$ & largest $n$\\
\midrule
\input{nc_table_real}
\end{tabular}

\bigskip
\textbf{b}\quad dissociation and wider charge set\\[2pt]
\begin{tabular}{lrrrrrrrr}
\toprule
& \multicolumn{6}{c}{dissociation at 50~\AA} & \multicolumn{2}{c}{charge set}\\
\cmidrule(lr){2-7}\cmidrule(lr){8-9}
model & C$_2$H$_6$ S & C$_2$H$_6$ T & H$_2$O$_2$ S & H$_2$O$_2$ T & NaCl & ion pair & cases & IP$_2$\\
\midrule
\input{nc_table_real2}
\end{tabular}
\end{table}

\begin{table}[!htbp]
\centering\scriptsize
\caption{\textbf{Label responses of single molecules} (eV; G2 geometries from ASE): $E(+1,M=2)-E(0,M=1)$, the vertical IP with a label allowed by the electron count, and
$E(+1,M=1)-E(0,M=1)$, the response to a forbidden singlet-cation label that no state of these even-electron molecules' cations
has. Vertical IPs at these geometries are about 12.6 (H$_2$O), 10.8 (NH$_3$) and 14~eV (CH$_4$). $^\dagger$Spin-independent (no spin input).}
\label{tab:labels}
\begin{tabular}{lrrrrrr}
\toprule
& \multicolumn{3}{c}{IP, allowed label} & \multicolumn{3}{c}{forbidden label ($M=1$)}\\
\cmidrule(lr){2-4}\cmidrule(lr){5-7}
model & H$_2$O & NH$_3$ & CH$_4$ & H$_2$O & NH$_3$ & CH$_4$\\
\midrule
\input{nc_table_labels}
\end{tabular}
\end{table}

\begin{table}[!htbp]
\centering\scriptsize
\caption{\textbf{Phenol with $n$ waters, native and with outer waters held at zero net charge and zero net spin.} IP (eV) and charge
change on phenol ($e$); constrained: phenol and its 32 nearest waters one fragment, the other waters a second fragment
at zero net charge and zero net spin (both spin channels zero). AIMNet2-NSE spin: spin on phenol in the cation. MACE-POLAR-1 at $n=512$ did not fit in memory.}
\label{tab:cluster}
\begin{tabular}{rrrrr|rrrrr}
\toprule
& \multicolumn{4}{c|}{MACE-POLAR-1} & \multicolumn{5}{c}{AIMNet2-NSE}\\
$n$ & IP & IP constr. & $\Delta q$ & $\Delta q$ constr. & IP & IP constr. & $\Delta q$ & spin & $\Delta q$ constr.\\
\midrule
\input{nc_table_cluster}
\end{tabular}
\end{table}

\begin{table}[!htbp]
\centering\scriptsize
\caption{\textbf{Singlet dissociation predicted from one radical} (eV). Single-radical singlet-label error: $E(X;0,M=1)-E(X;0,M=2)$ of
the isolated radical X, where $M=1$ is a singlet label, which the odd electron count forbids; prediction: twice that error; measured: error of the singlet pair at 50~\AA\ relative to two
doublet radicals. Exact: all zero.}
\label{tab:singlet}
\begin{tabular}{lrrrrrr}
\toprule
& \multicolumn{3}{c}{C$_2$H$_6\to2\,$CH$_3$} & \multicolumn{3}{c}{H$_2$O$_2\to2\,$OH}\\
\cmidrule(lr){2-4}\cmidrule(lr){5-7}
model & shift & prediction & measured & shift & prediction & measured\\
\midrule
\input{nc_table_singlet}
\end{tabular}
\end{table}

\begin{figure}[!htbp]
\centering
\includegraphics[width=\textwidth]{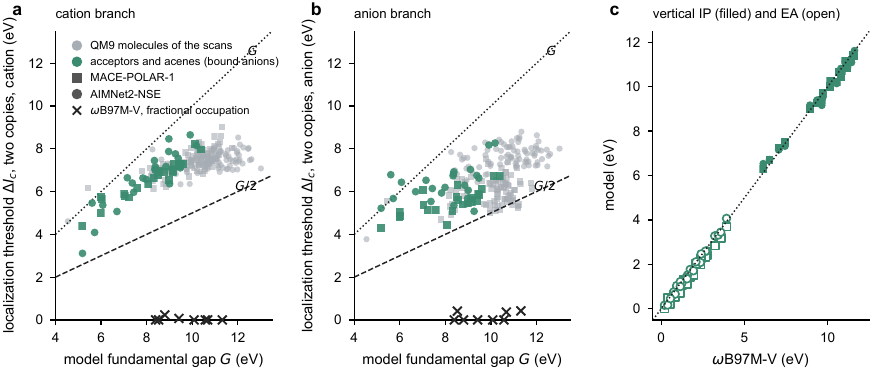}
\caption{\textbf{Localization threshold against fundamental gap.} Localization threshold $\Delta I_c$ of two copies of a
molecule, in the model's own energies, against the model's fundamental gap $G$ for the scanned QM9 molecules (grey;
anions mostly unbound in the models) and \accN\ electron acceptors and acenes (green; anions bound in both models),
MACE-POLAR-1 (squares) and AIMNet2-NSE (circles). \textbf{a},~Cation branch. \textbf{b},~Anion branch. Dotted, $G$;
dashed, $G/2$, an empirical reference line rather than a bound: by equation~(4) only the larger of the two thresholds of
a molecule must be at least $(G-\kappa)/2$, and either branch alone may lie below $G/2$. Crosses, $\omega$B97M-V with
fractional occupations for eight molecules (Supplementary Note~5), each at its own gap. \textbf{c},~Model vertical IPs
(filled) and electron affinities (open) of the acceptors and acenes against $\omega$B97M-V/def2-TZVPD; dotted, $y=x$.}
\label{fig:acceptors}
\end{figure}

\snote{Supplementary Note 8. Molecules with bound anions}
Two kinds of anion states must be distinguished. Most QM9 molecules of the scans have negative electron affinities in the reference and in both models (\eaNegPolar\% and \eaNegAim\% of the MACE-POLAR-1 and AIMNet2-NSE values): no bound anion exists, and the anion branch probes the models' continuation of a state without a physical counterpart (in a finite basis, a discretized continuum state). Equation~(5) remains an identity for the models' own curves, but its anion terms then carry no physical meaning. For the acceptors below, the reference and both models bind every anion, so both branches describe bound states. The cation localization thresholds use only cation curves, but the sum rule,
equation~(4), and the anion localization thresholds involve the anion. To test whether the failure depends on unbound anions, \accN\
electron acceptors and acenes were scanned in the same way (Methods; Supplementary Table~\ref{tab:acceptors}). Both
models bind every one of their anions (\accEAPosPct\% of the model electron affinities are positive, \accEAMin\ to
\accEAMax~eV), and their model fundamental gaps span \accGMin--\accGMax~eV, against about 10--11~eV for the QM9
molecules. The derivative discontinuity at the neutral integer is still only \accKappaMin--\accKappaMax\% of $G$ (medians), as for
the QM9 molecules. The localization threshold of two copies of a molecule, on either branch, lies between $G/2$ and $G$ in
\accInsidePct\% of the \accInsideN\ molecule, model and branch combinations of both sets (Supplementary
Fig.~\ref{fig:acceptors}); its median is \accRatioMin--\accRatioMax\ of $G$ for the acceptors and \qmRatioMin--\qmRatioMax\
for the QM9 molecules, and the cation localization thresholds correlate with $G$ across both sets (Pearson \accPearsonMin--\accPearsonMax).
Smaller fundamental gaps therefore give smaller localization thresholds, \accPentaMin--\accPentaMax~eV for pentacene, but never one small
enough to keep the charge of two molecules with similar ionization energies on one of them. The localization thresholds of several electronvolts quoted in the main text for the scanned pairs refer to molecules with model gaps of about 10~eV.

\paragraph{Copies with bound anions and fundamental-gap collapse.} For all \accCopyN\ acceptors and acenes, 2 to 64 copies
(grid, at least 50~\AA\ apart) were computed at $Q=+1$ and $-1$ in both models (for MACE-POLAR-1, tetracene and pentacene
on CPU, because 64 copies exceed the memory of a 16-GB V100). The single-molecule prediction
$N[D_+(1/N)+D_-(1/N)]+E_\mathrm C$ from the constrained-charge scans reproduces the sum of the two 64-copy errors to
within medians of \accPredMedMinMeV\ and \accPredMedMaxMeV~meV in the two models; the largest deviation, \accPredMax~eV,
belongs to TCNQ in MACE-POLAR-1. Its copies share the charge almost equally ($N_\mathrm{eff}=\accNeffMin$; imposing equal
sharing changes the energy by \tcnqNonuniMeV~meV), and the deviation stems instead from the response of neutral TCNQ to
distant charges (Supplementary Note~9). The sum lies
above $-(G-\kappa)$ by medians of \accOffMin--\accOffMax~eV (main-text Fig.~2d, open symbols), the finite-$N$ remainder, as
for the QM9 molecules (\qmOffMin--\qmOffMax~eV; Supplementary Fig.~\ref{fig:sizedetail}b). With the neutral grids computed at every $N$ (neutral non-additivity $|2S_{1,N}|\leq\gapSoneMaxMeV$~meV), the
fundamental gap of $N$ copies, $G_N=E_N(+1)+E_N(-1)-2E_N(0)$, collapses monotonically with $N$ as their ionization
energy $I_N=E_N(+1)-E_N(0)$ drops and the electron affinity $A_N=E_N(0)-E_N(-1)$ rises: across the \accCopyN\
bound-anion acceptors and acenes, median $I_N$ drops from \gapPolarIone\ to \gapPolarIsixtyfour~eV and median $A_N$ rises
from \gapPolarAone\ to \gapPolarAsixtyfour~eV in MACE-POLAR-1 ($N=1$ to $64$), collapsing median $G_N$ from
\gapPolarGone~eV at $N=1$ to \gapPolarSeries\ and \gapPolarSixtyFour~eV at $N=2,4,8,16,32,64$ (median per-molecule ratio
$G_{64}/G_1=\gapPolarPct\%$; 10th--90th percentiles \gapPolarPten--\gapPolarPninety\%); in AIMNet2-NSE median $I_N$ drops
from \gapAimIone\ to \gapAimIsixtyfour~eV and median $A_N$ rises from \gapAimAone\ to \gapAimAsixtyfour~eV, collapsing
median $G_N$ from \gapAimGone~eV to \gapAimSeries\ and \gapAimSixtyFour~eV (median per-molecule ratio \gapAimPct\%;
\gapAimPten--\gapAimPninety\%), approaching $G_\infty^{\mathrm{MLIP}}=\kappa$
(main-text Fig.~2e; extending the DFT $N$-copy gap relation\cite{morisanchez2008,cohen2008prb} to orbital-free
MLIPs; a total-energy gap in the many-copy limit, not metallic conductivity). Neither the half-gap bound nor the
collapse of $G_N$ rests on unbound anions.

At $\omega$B97M-V/def2-TZVPD (ORCA 6.1, RIJCOSX) every one of the \accDftN\ anions is bound (electron affinities
\accDftEAMin--\accDftEAMax~eV). The models reproduce the reference IPs and electron affinities with mean absolute
deviations of \accIPmaePolar\ and \accEAmaePolar~eV (MACE-POLAR-1) and \accIPmaeAim\ and \accEAmaeAim~eV (AIMNet2-NSE),
so their integer states are accurate. The functional's own end-slope criteria $g_0^\pm$ are signed: a positive value is
the IP difference below which a small transfer between the two molecules lowers the energy, a negative value means that no
small transfer is favoured even between identical molecules. They are at most \accDftGzeroPosMax~eV and mostly negative,
an energy slightly concave between the integers, whereas the models' localization thresholds are several electronvolts.
For p-benzoquinone and TCNE the fractional-occupation curves of Supplementary Note~5 confirm this with the full curve
(localization thresholds of at most \dftFracDIcCatMax~eV); the two codes give the same $I$ and $A$ to within 0.001~eV.

\begin{table}[!htbp]
\centering\scriptsize
\setlength{\tabcolsep}{3pt}
\caption{\textbf{Molecules with bound anions} (eV). Model vertical IP $I$, electron affinity $A$ and localization
thresholds of two copies on the cation and anion branches, $\Delta I_c^{+}$ and $\Delta I_c^{-}$ (the IP or EA difference
below which spreading the charge lowers the energy; exact, 0);
$\omega$B97M-V/def2-TZVPD vertical $I$ and $A$ and the Janak end-slope criteria $g_0^{\pm}=D_\pm'(1^-)-D_\pm'(0^+)$
(local $t\to0^+$ limit; zero for a linear curve, negative values indicate local concavity; ORCA 6.1, RIJCOSX).}
\label{tab:acceptors}
\begin{tabular}{lrrrrrrrrrrrr}
\toprule
& \multicolumn{4}{c}{MACE-POLAR-1} & \multicolumn{4}{c}{AIMNet2-NSE} & \multicolumn{4}{c}{$\omega$B97M-V}\\
\cmidrule(lr){2-5}\cmidrule(lr){6-9}\cmidrule(lr){10-13}
molecule & $I$ & $A$ & $\Delta I_c^{+}$ & $\Delta I_c^{-}$ & $I$ & $A$ & $\Delta I_c^{+}$ & $\Delta I_c^{-}$ & $I$ & $A$
& $g_0^{+}$ & $g_0^{-}$\\
\midrule
\input{nc_table_acceptors}
\end{tabular}
\end{table}

\begin{table}[!htbp]
\centering\scriptsize
\caption{\textbf{Vertical ionization energies of small molecules with labels allowed by the electron count} (eV;
$E(+1,M=2)-E(0,M=1)$ at the G2 geometries from ASE unless stated). Water at four geometries; the dimer at an O--O
distance of 2.9~\AA. Reference values for these molecules are 9--16~eV. -- where not evaluated.}
\label{tab:recheck}
\begin{tabular}{lrrrrrr}
\toprule
molecule & MACE-OMOL-0 & DPA4-Plus & UMA & MACE-POLAR-1 & AIMNet2-NSE & OrbMol-v2\\
\midrule
\input{nc_table_recheck}
\end{tabular}
\end{table}

\begin{table}[!htbp]
\centering\scriptsize
\caption{\textbf{Fractional charge in the reference functional and in the models} (eV). $I$, $A$: vertical IP and
electron affinity, each method's own. $D_\pm(\tfrac12)$: deviation from linearity with half an electron removed
($+$) or added ($-$), zero in exact theory. $\Delta I_c^\pm$: localization threshold of two copies of the molecule for
removing ($+$) and adding ($-$) charge. $\omega$B97M-V/def2-TZVPD with fixed fractional occupations: sampled thresholds,
evaluated on the occupation grid $x\in\{0.1,0.25,0.5,0.75,0.9,1\}$, which may miss a larger value between the grid
points; models from their constrained-charge scans (Supplementary Note~5). AIMNet2-NSE is an
$\omega$B97M-D3(BJ) model of the AIMNet2 family, whose $\omega$B97M data use def2-TZVPP (Methods) without diffuse
functions, which changes the electron affinities of unbound anions.}
\label{tab:frac}
\begin{tabular}{llrrrrrr}
\toprule
molecule & method & $I$ & $A$ & $D_+(\tfrac12)$ & $D_-(\tfrac12)$ & $\Delta I_c^+$ & $\Delta I_c^-$\\
\midrule
\input{nc_table_frac}
\end{tabular}
\end{table}

\begin{table}[!htbp]
\centering\scriptsize
\setlength{\tabcolsep}{3.5pt}
\caption{\textbf{Vertical ionization energies of single QM9 molecules} (eV; main-text Fig.~1a, Supplementary Fig.~\ref{fig:pairs}). $\omega$B97M-V/def2-TZVPD, $E(+1)-E(0)$ at the MMFF geometries of the pair tests: ORCA~6.1
(RIJCOSX) for the molecules of the ten selected pairs of Supplementary Note~5 (marked $^\ast$), GPU4PySCF with density
fitting for the other fractional-occupation molecules (the two codes agree to within 1~meV for the two molecules computed
in both). Models: $E(+1,M=2)-E(0,M=1)$ of the same structures. First column, QM9 number (gdb identifier; the code package's \texttt{molecules.json} maps it to the index of the 4,000-molecule set). Bold, model values more than 1~eV from $\omega$B97M-V. Bottom rows: median absolute deviation from $\omega$B97M-V and number of molecules deviating by more than 1~eV. These QM9 molecules may resemble the training data of
several models, so the deviations measure accuracy within the training distribution; the spin-independent AceFF models
take no spin input and are not listed.}
\label{tab:ipacc}
\resizebox{\textwidth}{!}{%
\begin{tabular}{llrrrrrrrr}
\toprule
QM9 & formula & $\omega$B97M-V & MACE-OMOL-0 & OrbMol & DPA4-Plus & UMA & MACE-POLAR-1 & AIMNet2-NSE & OrbMol-v2\\
\midrule
\input{nc_table_ipacc}
\end{tabular}}
\end{table}

\begin{table}[!htbp]
\centering\small
\caption{\textbf{Error decomposition along the constrained pair path} (eV; pairs 50~\AA\ apart at $Q=+1$; medians with
10th and 90th percentiles in brackets). $E_\mathrm{nat}-E_\mathrm{ref}$: native error relative to the model's own
integer-charge limit. Delocalization error, $E_\mathrm{pref}-E_\mathrm{ref}$: energy of the lowest point of the
constrained path. Non-variational error, $E_\mathrm{path}(t_\mathrm{nat})-E_\mathrm{pref}\geq0$: energy of the native charges on the path above that point. Constraint residual, $E_\mathrm{nat}-E_\mathrm{path}(t_\mathrm{nat})$, and its median
magnitude (meV). These three terms add up to the native error for every pair. $E_\mathrm{nat}-E_\mathrm{pref}$: native
energy above the constrained minimum. Bottom two rows: number of pairs in which the non-variational error exceeds once
or twice the magnitude of the constraint residual (Methods; Supplementary Note~2).}
\label{tab:fourenergy}
\begin{tabular}{lcc}
\toprule
 & MACE-POLAR-1 & AIMNet2-NSE\\
\midrule
\input{nc_table_fourenergy}
\end{tabular}
\end{table}

\begin{table}[!htbp]
\centering\footnotesize\setlength{\tabcolsep}{4pt}
\caption{\textbf{Diagnostics of electronic-state consistency}, what each needs, and what it found here (expanded from the
four core properties audited in main-text Fig.~5a). The black-box size-consistency tests can prove a violation but cannot
certify the states, because errors in the energies of different states can cancel.}
\label{tab:protocol}
\begin{tabular}{>{\raggedright\arraybackslash}p{2.2cm}>{\raggedright\arraybackslash}p{3.1cm}>{\raggedright\arraybackslash}p{3.7cm}>{\raggedright\arraybackslash}p{1.6cm}>{\raggedright\arraybackslash}p{4.3cm}}
\toprule
Property & Question & Diagnostic and output & Access & Found here\\
\midrule
Label admissibility \& sensitivity & Are fragment labels allowed by the electron count, and do monomers respond physically? & label responses of single molecules and radicals & black box & forbidden labels on fragments; near-zero water IP ($\leq$\recheckWaterMax~eV) even for allowed labels in two models (Tables~\ref{tab:labels}, \ref{tab:recheck}); isolated-solvent IP errors above 1~eV for 2--9 of ten electrolyte solvents in four models (Table~\ref{tab:precheck})\\
Size consistency & Do non-interacting fragments combine by equation~(1)? & neutral non-additivity $S_1$ and charged error $S_2$ of distant fragments; growth with $N$ against main-text Fig.~1 & black box & all nine potentials fail (main-text Fig.~1)\\
Piecewise linearity & Do fractional-charge and fractional-spin energies obey piecewise linearity? & fractional-charge and fractional-spin curves, initial-slope errors, localization thresholds; regional constraints & white-box (charge head) & fractional charge \fracHalfMin--\fracHalfMax~eV too low at half an electron removed or added (removed:
\fracHalfCatMin--\fracHalfCatMax~eV, main-text Fig.~2a; Figs.~2f and 3)\\
Variational state & Is the native output the model's own lowest state? & non-variational error (projected native state above constrained minimum) against constraint residual, an empirical yardstick & white-box (charge head) & clear discrepancies in AIMNet2-NSE (up to \selChoiceAimMax~eV; $>2\times$ residual in \selAboveTwoAim/\nScan\ pairs), smaller and near residual scale in MACE-POLAR-1 for pairs ($\leq$\selChoicePolarMax~eV; \selAboveTwoPolar/\nScan; main-text Fig.~2b) but \bndSelPolarMin--\bndSelPolarMax~eV for ions with 63 waters (Supplementary Fig.~\ref{fig:boundary})\\
Condensed-phase charge transfer & Does agreement with a cluster reference come from the right physics? & native energies and fragment charges against fragments held at integer charge; cluster shift against the sum of single-fragment shifts & white-box (charge head) or black box & cluster IPs reached by compensation (single-water sums \mechOthPwMin\ to \mechOthPwMax~eV against \mechDftPw~eV); MACE-POLAR-1 moves \mechPolarQw~$e$ onto water (main-text Fig.~3c)\\
Equilibrium response & At fixed $\mu$, are the returned states equilibrium states of $E$? & monotonicity of $Q(\mu)$, distance above lower convex hull, discrete $B(\mu)$, $\mu$ against $-\mathrm dE/\mathrm dQ$ & fixed-$\mu$ mode & \sioHullN\ of \sioHullTot\ states above hull (main-text Fig.~4d)\\
Energy continuity & Is the energy continuous across electronic switches, with forces its gradient? & energy jump and force--work residual along a path & black box & per-group integer charges: jumps of \cutJumpMin--\cutJumpMax~eV missed by forces (main-text Fig.~5e; Figs.~\ref{fig:cutoff}, \ref{fig:work})\\
\bottomrule
\end{tabular}
\par\smallskip{\raggedright\footnotesize Qualifications of main-text Fig.~5a. Per-group integer charges: size consistency
and the variational test are passed for groups not connected within the cutoff. MACE-SCF: size consistency is not tested because stacked
periodic cells interact (Supplementary Note~4); piecewise linearity is marked violated with a jellium-background
caveat, although deviations reach 2.7~eV (Supplementary Note~4, Fig.~17); the variational test is applied as
fixed-$\mu$ equilibrium (main-text Fig.~4). MACE-POLAR-1: the non-variational error is near the constraint residual
for pairs (main-text Fig.~2b) but \bndSelPolarMin--\bndSelPolarMax~eV above the constrained minimum for ions among 63
distant waters (Supplementary Fig.~\ref{fig:boundary}). Energy continuity across the cutoff was tested on
the controlled backbone only (Supplementary Fig.~\ref{fig:work}). Design target: piecewise linearity applies to
continuous-charge models. Smooth diabatic prototype: run on the checkpoints with per-group integer charges, without retraining,
for one excess charge without spin, with covalent fragments fixed by a bond-length rule and a coupling fitted to
$\omega$B97M-V transfer integrals (Supplementary Notes~13, 16); its piecewise linearity is not tested, because
fractional charge between fragments arises only through the coupling near contact.\par}
\end{table}

\begin{table}[!htbp]
\centering\small
\caption{\textbf{Size of the constrained inner region} (phenol clusters). Inner region: phenol and its nearest waters
(number given), at the cation's charge; the other waters are held at $(0,0)$ in both spin channels. MACE-POLAR-1 at
$n=256$ and AIMNet2-NSE at $n=512$: charge kept on phenol after ionization ($e$), vertical IP (eV) and the change of the
cation energy caused by the constraint (eV); last row, native model.}
\label{tab:region}
\begin{tabular}{rrrrrrr}
\toprule
& \multicolumn{3}{c}{MACE-POLAR-1, $n=256$} & \multicolumn{3}{c}{AIMNet2-NSE, $n=512$}\\
\cmidrule(lr){2-4}\cmidrule(lr){5-7}
inner waters & phenol & IP & cation shift & phenol & IP & cation shift\\
\midrule
\input{nc_table_region}
\end{tabular}
\end{table}

\begin{table}[!htbp]
\centering\small
\setlength{\tabcolsep}{4pt}
\caption{\textbf{Size-consistency error $S_2$ at 50, 100 and 200~\AA} (\nScan\ scanned pairs, $Q=+1$; fragment $B$
translated along the centroid axis). $S_2$: native error relative to the model's own integer-charge limit (median [10th,
90th percentile], eV). Residual: energy of the pair with the whole charge on the lower-IP molecule minus the sum of the
isolated fragments (median and largest magnitude, meV).}
\label{tab:far}
\resizebox{\textwidth}{!}{%
\begin{tabular}{rcrrcrr}
\toprule
& \multicolumn{3}{c}{MACE-POLAR-1} & \multicolumn{3}{c}{AIMNet2-NSE}\\
\cmidrule(lr){2-4}\cmidrule(lr){5-7}
distance (\AA) & $S_2$ & median residual & largest & $S_2$ & median residual & largest\\
\midrule
\input{nc_table_far}
\end{tabular}}
\end{table}

\begin{table}[!htbp]
\centering\footnotesize
\caption{\textbf{Randomly drawn pairs} (Supplementary Fig.~\ref{fig:pairs}, Note~5). QM9 numbers (gdb identifiers) and $\omega$B97M-V/def2-TZVPD
vertical IPs (eV) of their molecules at the MMFF geometries of the pair tests (UKS, density fitting, GPU4PySCF);
$^\ast$reference reused from Supplementary Table~\ref{tab:ipacc}.}
\label{tab:random}
\begin{tabular}{rrrcccrrrcc}
\toprule
pair & $A$ & $B$ & $I_A$ & $I_B$ & \hspace{1.2em} & pair & $A$ & $B$ & $I_A$ & $I_B$\\
\midrule
\input{nc_table_random}
\end{tabular}
\end{table}

\begin{table}[!htbp]
\centering\footnotesize
\caption{\textbf{Error measures and their references.} Each measure answers a different question; only the IP error uses
an external reference. Figures in the last column are main-text figures, tables and notes are Supplementary.}
\label{tab:notation}
\begin{tabular}{>{\raggedright\arraybackslash}p{3.0cm}>{\raggedright\arraybackslash}p{5.2cm}>{\raggedright\arraybackslash}p{3.9cm}>{\raggedright\arraybackslash}p{2.6cm}}
\toprule
Measure & Definition & Reference & Used in\\
\midrule
IP error & model vertical IP minus $\omega$B97M-V IP & external DFT & Fig.~1a; Supplementary Fig.~\ref{fig:pairs}; Tables~9, 12, 17\\
Size-consistency error ($S_2$, $\Delta E$) & energy of predicted state minus lowest integer charge assignment, equation~(1) &
model's own integer-state energies & Fig.~1; Tables~1, 2\\
Neutral non-additivity $S_1$ & energy of neutral pair minus sum of neutral fragments & model's own fragment energies &
Tables~1--3\\
Deviation from linearity $D_\pm$ & $D_+(q)=E(q)-E(0)-qI$; $D_-(x)=E(-x)-E(0)+xA$ & straight line between the method's own integer energies &
Fig.~2a,c; Table~11\\
Delocalization error, non-variational error, constraint residual & $E_\mathrm{pref}-E_\mathrm{ref}$; $E_\mathrm{path}(t_\mathrm{nat})-E_\mathrm{pref}$;
$E_\mathrm{nat}-E_\mathrm{path}(t_\mathrm{nat})$ & model's own constrained path & Fig.~2b; Supplementary Fig.~\ref{fig:pairpath}; Table~13\\
IP-mismatch cost $P$, fractional-charge error $B$ & equation~(5); complementary, not additive to the decomposition above &
model's own integer IPs and $D$ & Supplementary Figs.~1d, 3d, 4d\\
Localization threshold $\Delta I_c$ & IP difference below which spreading the charge lowers the energy & model's own $D$ &
Methods; Tables~3, 9, 11\\
Derivative discontinuity $\kappa$, fundamental gap $G$ & $E'(0^+)-E'(0^-)$ of the native branches (hole in channel 0, extra electron in channel 1); $I-A$ & model's own curves & Fig.~2d; Note~3\\
Fundamental gap of $N$ copies $G_N$ & $E_N(+1)+E_N(-1)-2E_N(0)$ with $E_N(0)$ computed; $=G_1+\Delta
E_N^++\Delta E_N^-$ when $E_N(0)=NE(0)$ & model's own monomer gap $G_1$ & Fig.~2e; Note~8\\
Prediction residual & $|\Delta E_\mathrm{meas}-\Delta E_\mathrm{pred}|/\max(|\Delta E_\mathrm{meas}|,0.1~\mathrm{eV})$ &
the model's measured error & Fig.~1c--e; Supplementary Fig.~\ref{fig:residuals}\\
$B_\mathrm{copy}$, $\Delta_0$ & global-embedding and shared-charge terms of equation~(6) & model's own single-molecule
energies & Fig.~1e; Note~6\\
Singlet-label error $\Delta_\mathrm{spin}$ & $E(X;0,1)-E(X;0,2)$ & model's own single-radical energies & Fig.~1f; Table~8; Note~10\\
Distance above the hull & $E(Q)$ minus lower convex hull of all sampled states & model's own sampled states & Fig.~4d\\
Excess grand potential & $E(Q_\mu)+\mu Q_\mu-\min_Q[E(Q)+\mu Q]$ (interpolated) and discrete sampled-state bound $B(\mu)$ &
model's own sampled states & Fig.~4\\
Fermi-level deviation $\delta_\mu$ & $\mu+\mathrm dE/\mathrm dQ$ & model's own energy & Supplementary Fig.~\ref{fig:fermislope}\\
Charge transition level, neutral range & $(+/0)=E(0)-E(+1)$ and $(0/-)=E(-1)-E(0)$ of the lowest states (fixed-$\mu$
readout: $\mu$ where $Q$ crosses $\pm\frac12$); neutral range, the Fermi levels between them, where the neutral state is
most stable (width, their difference) & authors' PBE energies of the same four cells &
Fig.~4a; Note~15\\
Work residual & $|\Delta E+\int\mathbf F\cdot\mathrm d\mathbf R|$ along a path & model's own energies and forces &
Fig.~5e; Supplementary Figs.~18, 21\\
\bottomrule
\end{tabular}
\end{table}

\clearpage
\snote{Supplementary Note 9. Heterogeneous assemblies, spectator response and cluster additivity}
\paragraph{Error growth for copies.} For the charge-normalized models the finite-$N$ form $N\,D(1/N)+E_\mathrm C$ is used because its limit $D'(0^+)$ alone deviates from the measured errors by medians of \asymTwoMin--\asymTwoMax~eV at $N=2$ and \asymSixtyFourMin--\asymSixtyFourMax~eV at $N=64$. The finite-$N$ prediction residuals (main-text Fig.~1c--e), which include the point-charge approximation, the remainder $r_N$ and any cancellations, have median relative deviations of $<0.01\%$, \relSpreadMedPct\% and 0.04\% for the three classes across the pooled sets of Supplementary Fig.~\ref{fig:residuals} (including AceFF-1.0 among the global-embedding models), 0.02~meV for MACE-OMOL-0 and DPA4-Plus alone and \orbPredMAE~meV, or 0.003\%, for OrbMol-v2 copies. The limit does not need equal charges. For fragment charges $q_i\geq0$ with $\sum_iq_i=1$ on non-interacting, additive fragments, $\Delta E_N-E_\mathrm C-r_N=\sum_iD(q_i)=D'(0^+)+\sum_iR(q_i)$ with $R(q)=D(q)-D'(0^+)q$; if $|D''|\leq L$ on $(0,\max_iq_i]$, then $|R(q)|\leq Lq^2/2$ and
\[
\bigl|\Delta E_N-E_\mathrm C-r_N-D'(0^+)\bigr|\leq\frac{L}{2N_\mathrm{eff}},\qquad N_\mathrm{eff}=\Bigl(\sum_iq_i^2\Bigr)^{-1},
\]
so the error approaches $D'(0^+)$ whenever the largest fragment charge vanishes, whether or not the charge is shared equally. In the native outputs for 64 QM9 copies $N_\mathrm{eff}\geq\neffMin$ (both signs and both models; a copy charge deviates from $1/N$ by at most \gridAsymPolarPct\% in MACE-POLAR-1 and \gridAsymAimPct\% in AIMNet2-NSE), and among the \accCopyN\ bound-anion acceptors $N_\mathrm{eff}\geq\accNeffMin$ (TCNQ in MACE-POLAR-1, whose deviation stems instead from the spectator response; below). For OrbMol-v2 the error crosses zero between four and eight copies for \orbSignFourEight\ of \orbSignN\ parent pairs (spanning \nHolders\ distinct hole-holding molecules) and never up to 64 copies for \orbSignNever. On these grids neutral copies interact only through multipoles, about $10^{-5}$~eV per pair at 50~\AA.

\paragraph{Heterogeneous assemblies.} For identical copies the predicted error growth follows from additivity and symmetry. To test
whether single-molecule information also predicts mixtures, \hetSets\ sets of 4 to 64 distinct molecules drawn from the
\hetMol\ scanned molecules were computed at $Q=+1$ in MACE-POLAR-1 and AIMNet2-NSE (Methods; 12, 12, 12, 8 and 6 sets for $N=4$, 8, 16, 32 and 64). Minimizing the sum of the
isolated-molecule curves and their point-charge Coulomb energy over non-negative fragment charges (sequential quadratic programming from uniform and localized starts), with no fitted
parameter, predicts the errors (medians \hetErrMin\ to \hetErrMax~eV) to median absolute deviations of
\hetPolarDevMin--\hetPolarDevMax~eV in MACE-POLAR-1
($N\leq16$) and \hetAimDevMin--\hetAimDevMax~eV in AIMNet2-NSE ($N\leq8$; Supplementary Fig.~\ref{fig:het}a). In larger
assemblies native charges turn negative on some molecules (median minimum fragment charge \hetPolarQmin\ and
\hetAimQmin~$e$ at $N=64$) and the errors lie up to \hetDevMax~eV above the prediction. The models' slopes at $q=0$ follow
their own electronegativity $\chi=(I+A)/2$ (Pearson $r=\hetRchiMin$--\hetRchiMax, against \hetRIAMin--\hetRIAMax\ for $I$
or $A$ alone; Supplementary Fig.~\ref{fig:het}b), as in charge equilibration, so a small transfer from $X$ to $Y$ lowers
the model energy whenever $E'_X(0^+)<E'_Y(0^-)$, which holds for \hetPolarFavPct\% and \hetAimFavPct\% of ordered molecule
pairs; the exact condition $I_X<A_Y$ holds for none (model IPs of at least 6.3~eV, electron affinities of at most
2.0~eV). These slopes belong to the native doublet branches, which differ in channel (Supplementary Note~3); for
transfers that conserve $M_S$ the channel slopes are continuous at the integer, so one of the two directions of every pair
lowers the model energy (Supplementary Note~2). The slopes $E'(0^\pm)$ are finite differences over $\pm0.001\,e$ of the isolated scans, and $\chi$, $I$ and $A$ are the model's own; fragment charges below $-0.02\,e$ count as negative, and a negative fragment meets the model criterion if its $E'(0^-)$ exceeds the smallest $E'(0^+)$ in its assembly. \hetNegFlag\ of the \hetNegTot\ negative fragments at $N\geq16$ meet the model criterion against a partner in
their assembly, and fragment charges fall with $E'(0^-)$ (median Spearman $\rho=\hetRhoPolar$ and \hetRhoAim;
Supplementary Fig.~\ref{fig:het}c). The energy-preferred state with signed charges ($-1\leq q_k\leq1$) also separates
charge (median minimum \hetSignedQminPolar\ and \hetSignedQminAim~$e$ at $N=64$): the separation is a property of the
models' fractional-charge energies, which the native charges overshoot. The isolated curves do not capture negative
fragments in cationic assemblies well (their anion branches are evaluated from the neutral molecule alone), which limits
the prediction at large $N$.

\paragraph{Chemical-potential labels.} Equalizing chemical potentials, as these models do, is exact between metallic
subsystems, whose energies are smooth in their charge; there, labelling the electronic chemical potential of each subsystem
fixes the charge they exchange.\cite{li2026hidden} For molecules the exact slope instead jumps from $A$ to $I$ at
neutrality. An energy quadratic in the charges, as in charge equilibration, has no derivative discontinuity ($\kappa=0$): fitted to $I$
and $A$, its slope at neutrality is $\chi$, and by main-text equation~(4) its initial slopes err by $G$ in total.
Chemical-potential labels can therefore set the level of the equalization but cannot remove it.

\paragraph{Spectator response.} With explicit electrostatics, a neutral molecule interacts with a distant charge through
charge--dipole and induction terms, which decay as $R^{-2}$ and $R^{-4}$. In MACE-POLAR-1 a neutral TCNQ held at zero
charge and spin responds instead to a TCNQ cation as $\delta(R)=c/R$, with $c=\specTcnqC$~eV\,\AA\ (log--log slope
\specTcnqSlope\ beyond 100~\AA), and to an anion with $c=\specTcnqMinusC$~eV\,\AA; p-benzoquinone gives
$c=\specPbqC$~eV\,\AA, whereas water shows no $1/R$ term (slope \specWaterSlope, the charge--dipole law), and
AIMNet2-NSE stays within \specAimMaxMeV~meV at a 50~\AA\ gap (Supplementary Fig.~\ref{fig:spectator}a). Of the TCNQ
coefficient, the learned electron-energy output contributes \specTcnqEl\ and the electrostatic output \specTcnqEs~eV\,\AA,
the latter through potential-driven charge redistribution within the neutral molecule. The architecture explains the
term: MACE-POLAR-1 computes the electrostatic potentials of the $\alpha$ and $\beta$ charge densities separately and
passes both at each atom, including their absolute, gauge-dependent values, into its learned charge updates and
electron-energy readout (mace-torch 0.3.17), so a uniform shift of either potential changes the energy of a neutral
molecule, and the channel potentials of a distant ion are locally such shifts. Placing the ion's unit charge in either
channel (Methods) separates charge from spin. In each channel the coefficient is odd in the charge to within
\swapOddPct\%: $c=\swapCatA$ and \swapAnA~eV\,\AA\ for the cation and the anion with the charge in $\alpha$, and
\swapCatB\ and \swapAnB~eV\,\AA\ with it in $\beta$, so $c=g_\alpha q_\alpha+g_\beta q_\beta$ for the channel charges
$q_\sigma$ of the ion. The native doublets put the cation's hole in $\alpha$ and the anion's extra electron in $\beta$,
which is why both native ions give positive coefficients. The part that follows the total charge,
$(g_\alpha+g_\beta)/2=\swapCharge$~eV\,\AA, is smaller than the part that follows the spin,
$(g_\alpha-g_\beta)/2=\swapSpin$~eV\,\AA, although the spin density of a distant ion has no electrostatic field.
p-Benzoquinone gives smaller coefficients, also odd in the charge but mostly from the total charge
(\swapBqCatA\ and \swapBqAnA~eV\,\AA\ with the charge in $\alpha$, \swapBqCatB\ and \swapBqAnB~eV\,\AA\ in $\beta$),
and a water spectator stays within \swapWaterMax~eV\,\AA\
in every placement. Summed
pairwise over the copies with the centroid distances of the grid, the cation coefficient reproduces the excess energy of
TCNQ copies with integer charges at every $N$ (\tcnqIntMeas\ against \tcnqIntPair~eV at $N=64$), and with charges
$1/N$ on every copy and both signs of the charge it gives \tcnqUniPair~eV, against the native deviation of
\accPredMax~eV (Supplementary Fig.~\ref{fig:spectator}b). For $N$ copies in three dimensions, $\sum_j1/R_{0j}$ grows as
$N^{2/3}$, so this term eventually outgrows the saturating fractional-charge error.

\paragraph{Phenol--water additivity.} Evaluating each water alone with phenol at its cluster position (hole on phenol,
water neutral) and adding these shifts to the bare IP (the neutral-water sum; Supplementary Note~11) gives IPs of
\addPolarMin--\addPolarMax~eV for $n=16$--256 in MACE-POLAR-1, without an
upward trend, whereas the cluster with every water held neutral rises from \clNeutPolarSixteen\ to
\clNeutPolarOneTwoEight~eV for $n=16$--128 (Supplementary Fig.~\ref{fig:spectator}c). The learned electron-energy output
carries the difference (additive \addPolarElMin--\addPolarElMax~eV; cluster \clNeutPolarElSixteen\ to
\clNeutPolarElOneTwoEight~eV), so the drift is a many-body response of the potential-dependent readout to the solvent
network rather than a sum of single-water responses. In AIMNet2-NSE the all-neutral cluster IPs stay within
\addAimClMin--\addAimClMax~eV and the additive sum gives \addAimMin--\addAimMax~eV.

\snote{Supplementary Note 10. Radical spin benchmark}
\spinRadN\ C-, N-, O- and S-centred radicals (Methods) test whether the two-radical results of Supplementary Note~7
generalize. Each radical is its closed-shell parent (RDKit ETKDG and MMFF, fixed seed) with one hydrogen removed from the radical centre, at the parent geometry; the model energies at $Q=0$ and $M=1$, 2 and 3 give $\Delta_\mathrm{spin}$ and the triplet-label error $E(X;0,3)-E(X;0,2)$, and fragment spins are summed from the spin-channel charges where available. The singlet-label error $\Delta_\mathrm{spin}=E(X;0,1)-E(X;0,2)$ is a single-molecule fractional-spin error: the energy of
the radical with zero spin (spin-channel normalization) or with a singlet label that its electron count forbids (global embedding), relative to
its doublet, whereas $N$ radicals coupled to total spin zero have, exactly, the energy of $N$ doublets at infinite
separation. Its values span \spinDzMedMin--\spinDzMedMax~eV (model medians) in five models and are smaller in MACE-POLAR-1
(median \spinDzMedPolar~eV, above 0.1~eV for \spinDzPolarAbove\ radicals) and UMA (Supplementary Fig.~\ref{fig:spinbench}a);
$\Delta_\mathrm{spin}$ is negative for \spinDzNeg\ of the \spinDzTot\ model--radical combinations, which places the $N$-radical singlet
below its exact limit. In six models the error of $N=2$--32 copies at $M=1$ equals $N\Delta_\mathrm{spin}$ within \spinLinDevPct\% for $|N\Delta_\mathrm{spin}|\ge0.5$~eV and within \spinSmallDevMeV~meV below
(main-text Fig.~1f), reaching \spinErrMax~eV at $N=32$. In the two spin-normalized models each copy carries zero spin
(fragment spins at most \spinFragMax\ in magnitude), so the error per copy does not shrink with $N$ as the charge per copy
does. For two radicals at $M=3$, whose exact limit is again two doublets, these models give each radical one unpaired
electron and are exact within \spinTripNormMaxMeV~meV, whereas the four global-embedding models err by twice the single-radical triplet-label error (within \spinTripBcDevMeV~meV; up to \spinTripBcMax~eV).

UMA departs from $N\Delta_\mathrm{spin}$: its error per radical changes with $N$ (Supplementary Fig.~\ref{fig:spinbench}b; median
deviation from $\Delta_\mathrm{spin}$ of \spinUmaDevMed~eV and up to \spinUmaDevMax~eV at $N=32$). Its mixture-of-experts routing
averages element embeddings in a mean that includes the initial zero entry (model version 1.0 in fairchem-core 2.21.0),
dividing the summed embeddings by the number of atoms plus one; for $N$ copies of an $n$-atom molecule the routing input
is $Nn/(Nn+1)$ of the true mean, so the experts mixed for one molecule differ from those mixed for many copies and
converge only as $Nn$ grows. Closed-shell neutral copies of the \spinUmaNeutN\ distinct parents confirm this: their
energies deviate from additivity by \spinUmaNeutMinMeV--\spinUmaNeutMaxMeV~meV per copy at $N=32$ (Supplementary
Fig.~\ref{fig:spinbench}c), and identical charged copies follow equation~(2) within \replUmaDevMaxPct\% (median
\replUmaDevMedPct\%). UMA also shifts three of its 128 scalar feature channels after each layer so that they sum to the
total charge, a partial charge normalization; its charge errors nevertheless follow equation~(2).

\snote{Supplementary Note 11. Condensed-phase consequences}
\paragraph{Phenol--water clusters.} The static clusters test each model against $\omega$B97M-V on the same structures,
not against experiment: the reference IP is \dftClIPmax~eV at $n=\dftClNmax$ and \clDftOneTwoEight\ and \clDftTwoFiveSix~eV at
$n=128$ and 256 (aqueous phenol: $7.8\pm0.1$~eV\cite{ghosh2012phenol}). At $n=128$ and 256 (GPU4PySCF, Methods)
$\omega$B97M-V keeps spin \clDftBigSpin\ and \clDftBigHoleMin~$e$ of the hole (Mulliken) on phenol, while the
models miss its $n=256$ IP by up to \clModelErrTwoFiveSixMax~eV. Natively, MACE-POLAR-1 leaves \clPolarPhenolBig~$e$ on phenol at $n=256$.
Holding the waters beyond the nearest 32 at zero charge and spin restores phenol's
charge in MACE-POLAR-1 to \clPolarConQMin--\clPolarConQMax~$e$ (near the $\omega$B97M-V Hirshfeld charge), raising the
cation energy by \clPolarConCost~eV, which confirms that native delocalization lowers the energy; on top of this, the IP
drifts upward from \clIPPolar\ to \clPolarConIP~eV at $n=256$ (main-text Fig.~3a), regardless of inner-shell size
(16--128 waters; Supplementary Table~15). Across four independent clusters, the six models match $\omega$B97M-V within
\seedAgreeMax~eV at $n=32$ before drifting to $n=256$ by \seedPolarDriftMin\ to \seedPolarDriftMax~eV in MACE-POLAR-1
and \seedAimDriftMax\ to \seedAimDriftMin~eV in AIMNet2-NSE (Supplementary Fig.~14c). At fixed geometry MACE-POLAR-1's
local term cancels identically in vertical ionization, leaving electrostatics and the learned electron-energy head,
which rises \clPolarElRise~eV from $n=64$ to 256 (\clPolarElRiseCon~eV constrained; Supplementary
Fig.~\ref{fig:phenolsi}c). This drift is not a sum of single-water responses: adding the shifts of single waters held
neutral gives IPs of \addPolarMin--\addPolarMax~eV without an upward trend for $n=16$--256, whereas the cluster with
every water held neutral rises from \clNeutPolarSixteen\ to \clNeutPolarOneTwoEight~eV for $n=16$--128 (Supplementary
Note~9, Fig.~22c); the rise is a many-body response of the potential-dependent learned readout to the solvent network.
AIMNet2-NSE shows no such rise: with every water neutral its cluster IPs stay within \addAimClMin--\addAimClMax~eV, and
the additive sum gives \addAimMin--\addAimMax~eV. Holding only the waters beyond the nearest 32 neutral leaves
\clAimConQ~$e$ on phenol in AIMNet2-NSE yet lowers its cation energy by up to \clAimConGain~eV, a disfavoured native
state. On closed-shell ions with 63 distant waters (Supplementary Table~5), spin-aware charge-normalized models err
by 0.01--0.60~eV in magnitude (OrbMol-v2 by 0.31--0.71~eV), global-embedding and pooled models reach 144~eV (MACE-OMOL-0 and
DPA4-Plus stay within 0.39--1.79~eV only because their isolated water IPs collapse to \waterIPOmol\ and \waterIPDpa~eV;
Supplementary Table~10) and spin-independent AceFF models err by 0.23--6.06~eV.

\paragraph{Single-water decomposition.} In the \mechNdimer\ phenol--water pairs (Methods) $\omega$B97M-V keeps the hole on
phenol: the spin on the water stays below \mechDftSpinW, and beyond 9~\AA\ the water's Hirshfeld charge changes by a
median \mechDftDqFar~$e$ on ionization. Summed over the nearest 16, 32 and 64 waters, the single-water shifts give
\mechDftPwSixteen, \mechDftPwThirtyTwo\ and \mechDftPw~eV, against cluster shifts of \mechDftClSixteen,
\mechDftClThirtyTwo\ and \mechDftCl~eV (\mechDftOverPct\% more at $n=64$; main-text Fig.~3b), with \mechDftQw~$e$ on the waters of the 64-water
cation. OrbMol-v2 is additive in the same way (\mechOrbtwoPw~eV summed, \mechOrbtwoCl~eV for the cluster). Only \mechFarN\ of the
64 waters lie more than 6~\AA\ from every phenol atom, and they add at most \mechFarSumMax~eV to any model's sum, so
the sums do not come from the far-fragment errors of main-text Fig.~1. Natively, MACE-POLAR-1
moves a median \mechPolarDimQw~$e$ onto a single water on ionization, still \mechPolarDimQwFar~$e$ beyond 9~\AA, and its native single-water sum is only \mechPolarPw~eV, yet its cluster shift reaches \mechPolarCl~eV; AIMNet2-NSE moves charge the other way (median \mechAimDimQw~$e$) and
raises the IP with the waters (native sum \mechAimPw~eV; Supplementary Fig.~\ref{fig:r12si}a). Holding each water
neutral gives neutral-water sums at $n=64$ of \mechPolarConPw\ and \mechAimConPw~eV, short of the reference \mechDftPw~eV, and the clusters
with all waters neutral move the IP up instead (\mechPolarConCl\ and \mechAimConCl~eV).

\paragraph{Electrolyte clusters.} The nested EC clusters reach a radius of 16~\AA\ at $N=128$. The droplet was built on a jittered lattice with random orientations, rejecting overlapping placements. In every
$\omega$B97M-V/def2-SVPD cation (to $N=\ecDftNmax$) the spin sits on one molecule ($\geq$\ecDftSpinMin), which for $N\geq2$ is never the central one. MACE-POLAR-1
puts its largest molecular charge on that molecule for $N=2$--\ecPolarSiteUpTo\ (\ecPolarSiteQmin--\ecPolarSiteQmax~$e$;
IPs within \ecPolarAgreeMax~eV of $\omega$B97M-V) but keeps at most \ecPolarQmaxDft~$e$ on any molecule at
$N=\ecDftNmax$, where its IP is \ecPolarErrMax~eV low; AIMNet2-NSE spreads the hole nearly evenly from the start
(\ecAimFourMin--\ecAimFourMax~$e$ per molecule at $N=4$). At $N=128$ they keep at most
\ecPolarQmaxBig\ and \ecAimQmaxBig~$e$ on any molecule. Started from
the default atomic guess, GPU4PySCF converged to excited cation states 0.7, 0.2 and 0.2~eV above the lowest one for
$N=1$, 2 and 4 (anions were unaffected); every ion was therefore restarted from the converged neutral density, and the lowest converged state is reported. At $N=\ecDftNmax$ the neutral-density start itself converged to an excited state, with the hole on another molecule. Starting the hole on the molecule that holds it at $N=16$ (the beta electron removed from the highest occupied neutral orbital with most of its Mulliken weight on that molecule, then converged with a level shift) gave a state \ecSiteBaseAbove~eV lower, with the hole on that molecule; this state is reported, and the IP then falls from $N=16$ to \ecDftNmax\ (main-text Fig.~3d). At $N=64$ the hole was
started on molecule \ecSixtySite, which holds the highest occupied neutral orbital, and on molecule 33, where the
lowest integer charge assignment of MACE-POLAR-1 puts it (below); the reported state has spin \ecSixtySpin\ on molecule \ecSixtySite\ and an
IP of \ecSixtyDft~eV (\ecSixtyRise~eV relative to $N=\ecDftNmax$); the start on molecule 33 kept the hole there
(spin \ecSixtyOtherSpin) and converged \ecSixtyOtherAbove~eV higher. Against the reported IP, DPA4-Plus and OrbMol stay within
\ecSixtyKeepMax~eV, MACE-OMOL-0, UMA and OrbMol-v2 miss by \ecSixtyMissMin--\ecSixtyMissMax~eV, and MACE-POLAR-1 and
AIMNet2-NSE err by \ecSixtyPolarErr\ and \ecSixtyAimErr~eV. Any converged state bounds the ground-state energy from above, so such restarts can only lower a reported IP; at $N=4$ the same procedure reproduces the reported state when started on its hole molecule and gives a state \ecSiteFourDE~eV higher when started on another. The neutral-density restart also lowered the IPs of \randExcitedN\ of the randomly drawn QM9 molecules (Supplementary Note~5), so vertical IPs from this code should be checked in this way, and in clusters the hole should also be started on candidate molecules. Vertical attachment energies
(Supplementary Fig.~\ref{fig:r12si}c) depend on the basis set---\ecMonoEAsvpd~eV for the isolated molecule with
def2-SVPD against \ecMonoEAtzvpd~eV with def2-TZVPD---and serve only for trends.

The lowest integer charge assignment (main-text Fig.~3d, dashed) holds every molecule at integer charge and puts the hole on the
molecule that gives the lowest energy. The criterion was fixed before the runs: a model counts as corrected if its IPs stay within \ecAgreeMax~eV of $\omega$B97M-V (the largest error of the five models without charge equilibration) for
every $N=2$--\ecDftNmax. Both MACE-POLAR-1 and AIMNet2-NSE put the hole on the molecule that holds the $\omega$B97M-V spin
at all \ecSiteN\ sizes to $N=\ecDftNmax$. At $N=64$, beyond the sizes on which the criterion was fixed, neither does:
MACE-POLAR-1 ranks the $\omega$B97M-V molecule second, \ecPartPolarSixtyGapMeV~meV above its choice, and AIMNet2-NSE
ranks it fifth, \ecPartAimSixtyGapMeV~meV above. In $\omega$B97M-V the hole on MACE-POLAR-1's choice lies
\ecSixtyOtherAbove~eV above the reported state, so the two sites are nearly degenerate in both methods and the site
choice accounts for little of MACE-POLAR-1's error at this size. AIMNet2-NSE's IPs lie within \ecPartAimErrMax~eV of $\omega$B97M-V for
$N=2$--\ecDftNmax\ (\ecPartAimErrBig~eV at $N=\ecDftNmax$, \ecPartAimErrSixty~eV at $N=64$) and change little up to
$N=128$ (\ecPartAimIPdft\ to \ecPartAimIPbig~eV), so the integer charge assignment corrects them. MACE-POLAR-1's IPs exceed
$\omega$B97M-V by up to \ecPartPolarErrMax~eV for $N=2$--\ecDftNmax\ and by \ecPartPolarErrAll~eV at $N=64$, and climb
from \ecPartPolarIPdft\ to \ecPartPolarIPbig~eV between $N=\ecDftNmax$ and 128, as its phenol IP does with the waters
held neutral (Supplementary Note~9), whereas $\omega$B97M-V changes by \ecSixtyRise~eV from $N=\ecDftNmax$ to 64. Holding every molecule neutral also raises the
energy of MACE-POLAR-1's neutral cluster by \ecPartPolarNeutBig~eV at $N=128$ (AIMNet2-NSE: \ecPartAimNeutBig~eV),
because natively charge also moves between the neutral molecules.

\paragraph{Isolated solvents, traps and neutral pairs.} Supplementary Table~\ref{tab:precheck} lists the isolated-molecule
IP errors of ten electrolyte solvents and two aromatic controls. MACE-OMOL-0 and DPA4-Plus give IPs of at most \preCollapseMax~eV for EC, PC, FEC, DMC,
DME and sulfolane (EC: \ecOmolOne\ and \ecDpaOne~eV), whereas vinylene carbonate and the aromatic controls are
reproduced. In the trap test, OrbMol-v2's
error changes sign, from below zero for few hosts to \trapOrbtwoBig~eV at $N=64$, the cancelling-then-growing behaviour
of its hybrid class (main-text Fig.~1e). Every model puts tetracene's isolated IP \trapGapMin--\trapGapMax~eV below
anthracene's, so the lowest integer charge assignment holds the hole on tetracene. Evaluated in the assemblies with every
molecule at integer charge (main-text Fig.~2f), it leaves errors of at most \trapPartAimMaxMeV~meV in AIMNet2-NSE
and \trapPartPolarMaxMeV~meV in MACE-POLAR-1. MACE-POLAR-1's residual follows the summed inverse distance from tetracene to
the hosts (ratio \trapPartPolarCmax\ to \trapPartPolarCmin~eV\,\AA), the neutral-spectator term of Supplementary
Note~9. Among the \daPairs\ neutral pairs, the largest transfers occur for TCNQ--azulene
in MACE-POLAR-1 (\daPolarQmax~$e$) and DDQ--pentacene in AIMNet2-NSE (\daAimQmax~$e$), with median errors of
\daPolarMedMeV\ and \daAimMedMeV~meV and maxima of \daPolarErrMax\ and \daAimErrMax~eV, while UMA, OrbMol and
OrbMol-v2 err by up to \daUmaMax, \daOrbMax\ and \daOrbtwoMax~eV (Supplementary Fig.~\ref{fig:r12si}b). MACE-OMOL-0 and DPA4-Plus are exact at
$Q=0$ (at most \daBcMaxMeV~meV), since their global label is then the same as for each isolated molecule.
In MACE-POLAR-1 and AIMNet2-NSE, every ion pair lies at least \daPartMarginMin~eV above the neutral pair in the model's own isolated
energies (attraction at the pair spacing included), so the lowest integer charge assignment holds both molecules neutral.
Evaluated in the pairs, it leaves errors of at most \daPartAimMaxMeV~meV in AIMNet2-NSE and \daPartPolarMaxMeV~meV in MACE-POLAR-1.

\paragraph{Pair forces.} Natively the pair force is repulsive across all closest contacts $\geq20$~\AA\ in \forceRepPolar\ (MACE-POLAR-1) and \forceRepAim\ (AIMNet2-NSE) of \forceNAim\ pairs (medians \forceNatFiftyPolar\ and \forceNatFiftyAim~meV\,\AA$^{-1}$ at a 50-\AA\ closest contact); with integer charges its power-law exponent is \forceExpIntPolar\ and \forceExpIntAim\ (main-text Fig.~5d).

\paragraph{Spectator relaxation.} Relaxing the scanned cationic pairs drives the distant neutral partner towards its
cation geometry in MACE-OMOL-0 (median $s=\relaxSpecOmol$ on a neutral-to-cation scale) and slightly in AIMNet2-NSE
($s=\relaxSpecAim$), whereas MACE-POLAR-1 keeps it near neutral ($s=\relaxSpecPolar$; Supplementary
Fig.~\ref{fig:phenolsi}d).

\snote{Supplementary Note 12. Long-range mechanical coupling}
When fragment charges follow the geometry of a distant molecule, so do the forces. A neutral TCNQ was placed 50, 100 or
200~\AA\ from an F$_4$-TCNQ anion ($Q=-1$; centroid distances), the nitrile carbon and nitrogen atoms of the TCNQ were
displaced along their symmetric stretch $u$ (unit-norm displacement without net translation), and the central
difference of the forces on the F$_4$-TCNQ atoms, with their mean removed, gives one column $\partial\mathbf F/\partial u$
of the cross-fragment Hessian (Methods). Its norm bounds that of the whole cross-fragment block from below. Natively it
falls from \hesPolarFifty\ to \hesPolarTwoHundred~eV\,\AA$^{-2}$ between 50 and 200~\AA\ in MACE-POLAR-1 and stays at
\hesAimMin--\hesAimMax~eV\,\AA$^{-2}$ in AIMNet2-NSE, and the anion's charge follows the stretch by \hesDqPolar\ and
\hesDqAim~$e$\,\AA$^{-1}$ at every distance (means over the three distances; each within \hesDqSpread~$e$\,\AA$^{-1}$
of its mean). A neutral molecule couples to a distant charge only through its multipoles and polarizability, whose
cross-fragment force constants decay at least as $R^{-3}$; with integer fragment charges, which keep each model's
electrostatics, the column norm is at most \hesIntMax~eV\,\AA$^{-2}$. Natively at $Q=0$, where both molecules should stay
neutral, the norm is still \hesZeroPolarMin--\hesZeroPolarMax~eV\,\AA$^{-2}$ in MACE-POLAR-1 and up to
\hesZeroAim~eV\,\AA$^{-2}$ in AIMNet2-NSE, because the models also transfer charge between neutral molecules
(Supplementary Note~11) and the transfer follows the stretch (\hesZeroDqPolar\ and \hesZeroDqAim~$e$\,\AA$^{-1}$). The
native norms from steps of 0.005 and 0.01~\AA\ agree within \hesStepPct\%.

\snote{Supplementary Note 13. Smooth diabatic prototype}
The per-group integer charges of Supplementary Note~1 are exact for decoupled fragments but jump when two fragments connect
(main-text Fig.~5e). The prototype keeps integer fragment charges with a continuous energy. On the three checkpoints
with per-group integer charges on normalization + Coulomb, without retraining, fragments are covalently bonded molecules, defined by a bond-length rule
(connected components of interatomic distances below 1.95~\AA; in every tested geometry, the individual molecules), so
they do not change as molecules approach through the 5~\AA\ cutoff. At $Q=\pm1$ each diabatic state $a$ puts the whole
excess charge on fragment $a$, distributed within it by the trained normalization weights (the other fragments keep their
trained atomic charges, summing to zero), and has the energy of the trained network plus a Gaussian Coulomb energy over
all atom pairs. States are coupled by $V_{ab}=-t_{ab}$ for an excess hole and $+t_{ab}$ for an excess electron, where
$t_{ab}$ is built on the overlap of the two fragments' frontier orbitals and fitted to $\omega$B97M-V transfer
integrals (Supplementary Note~16). The prototype's first version used a hand-set coupling,
$V_{ab}=-V_0\exp[-\gamma(d_{ab}-d_0)]$, where $d_{ab}$ is a soft minimum of the interatomic distances between fragments
$a$ and $b$, $V_0=0.05$~eV, $\gamma=1.5$~\AA$^{-1}$ and $d_0=3.5$~\AA; it is kept as a control. The energy is the lowest eigenvalue $\lambda_0$ of this Hamiltonian, so the returned state minimizes the
energy used to evaluate it, and the forces are $-\nabla\lambda_0$ by automatic differentiation. Neutral systems have one
state, the continuous normalization + Coulomb model with all-pair Coulomb energy.

Against each checkpoint's own integer limit, the median error of one lower-IP molecule with $N-1$ copies of its
higher-IP partner (ten test pairs; molecules on a 55~\AA\ cubic grid) grows slowly with $N$ to
\diabSixteenMin--\diabSixteenMax~meV at $N=16$ over the three seeds (largest single error \diabSixteenAbsMax~meV),
against \ctlSmoothSixteenMin--\ctlSmoothSixteenMax~eV for the continuous charge-normalized schemes and zero for the
per-group integer charges
(Supplementary Note~1). These residuals include the Coulomb energy between the charged fragment and the atomic charges of
the neutral fragments, which the integer limit omits; the coupling is negligible at these distances. The fundamental gap
$G_N=E_N(+1)+E_N(-1)-2E_N(0)$ of $N$ copies of each of five test molecules keeps \diabGapPct\% of $G_1$ at $N=16$
(lowest of the three seed medians). Along the \pathNpairs\ paths of Supplementary Figs.~\ref{fig:cutoff} and
\ref{fig:work} through the 5~\AA\ cutoff, the
energy changes by at most \diabJumpMax~eV across it at $Q=+1$, against \cutJumpMin--\cutJumpMax~eV for the per-group integer charges,
and the work of the autograd forces matches the energy change to within \diabWorkMax~meV. With the hand-set coupling
the same tests give \handDiabSixteenMin--\handDiabSixteenMax~meV, \handDiabGapPct\%, \handDiabJumpMax~eV and
\handDiabWorkMax~meV.

The prototype shows that integer charges and a continuous potential are compatible; it is not a general architecture.
Its coupling is tested against reference transfer integrals, and against $\omega$B97M-V's hole localization in the EC
clusters, in Supplementary Note~16; the size-consistency and gap tests above use 55-\AA\ spacings, where any coupling
vanishes, and the diabatic energies are those of the GFN2-xTB-trained checkpoints. The bond-length rule would merge hydrogen-bonded or ion-paired molecules into one fragment, within which the
charge is again continuous. The basis holds one excess charge, so $|Q|\geq2$ and charge-separated states of neutral
systems are absent. Spin is not treated, so the failures of singlet-coupled radicals (main-text Fig.~1f) remain. Where the
coupling vanishes, as between distant molecules, $\lambda_0$ has a kink wherever two diabatic energies cross, as the
exact ground-state energy does at infinite separation: the energy stays continuous, but the forces change abruptly there
(for identical copies, at the symmetric geometry itself), so dynamics through such crossings needs a nonadiabatic
treatment.

\snote{Supplementary Note 14. Reference data for the diabatic coupling}
The prototype's first coupling (Supplementary Note~13) was set by hand. Two tests, with pass criteria fixed before the
analysis, asked whether a semi-empirical coupling could be built from quantities that MLIPs already provide.

\textit{Decay with distance.} For the eleven cofacial $\pi$-dimer cations of HAB11 (3.5--5.0~\AA; MRCI+Q and NEVPT2
references\cite{kubas2014hab11} as tabulated in ref.~\citenum{manna2018otrsh}), the decay constant of $|H_{ab}|$
(1.34--1.53~\AA$^{-1}$) does not follow the tunnelling estimate $\sqrt{2m_eI}/\hbar$ from the ionization energy $I$ of
the monomer\cite{nist_webbook} (Spearman $\rho=-0.03$; Supplementary Fig.~\ref{fig:coupling}a). In leave-one-out tests
a constant (1.43~\AA$^{-1}$) predicts it to 3.5\% (largest error 7.8\%), the tunnelling estimate with a fitted factor
to 5.7\% and the hand-set $\gamma=1.5$~\AA$^{-1}$ to 5.5\%. The amplitude is the problem: for cofacial ethylene and
benzene at 3.5~\AA\ the hand-set coupling gives 75 and 85~meV, against 519 and 435~meV.

\textit{Dependence on orientation.} Hole couplings $t$ between the HOMOs of the two monomers were computed by the
projection method\cite{valeev2006polarization} from $\omega$B97M-V/def2-TZVPD neutral
dimers\cite{mardirossian2016,rappoport2010} (GPU4PySCF\cite{li2025gpu4pyscf,wu2025gpu4pyscf}) for 228 stacked homodimers of ethylene,
thiophene, furan and pyrrole (G2 geometries\cite{curtiss1997g2,larsen2017ase}): at 3.5~\AA\ with molecule B rotated
about the stacking axis (7.5$^\circ$ steps) or slipped along either in-plane axis (0--4~\AA, 0.25-\AA\ steps), and
eclipsed at 4.0--5.0~\AA. The eclipsed couplings are 0.97--1.14 times the HAB11 references at all four distances. With
one global scale per predictor over the 216 geometries at 3.5~\AA\ (mean $|t|$ 257~meV), the signed overlap of the two
HOMOs, $|t|\approx5.6~\mathrm{eV}\times|S_{AB}|$ (5.5--5.8~eV for the individual molecules), reproduces $|t|$ to
9.6~meV root-mean-square and all six interior nodes, where $|t|$ falls to 0.4--27~meV (Supplementary
Fig.~\ref{fig:coupling}b--d); the HOMOs projected onto the MINAO minimal basis\cite{knizia2013iao}, as in the analytic
overlap method\cite{gajdos2014aom}, give 23~meV. The phaseless analogue
$\sum_{i\in A,j\in B}\sqrt{f_if_j}\,e^{-\kappa r_{ij}}$, with the HOMO L\"owdin populations as $f$ (the best case for
per-atom weights) and $\kappa=1.43$~\AA$^{-1}$, misses all six nodes and errs by 126~meV (118~meV with $\kappa$
refitted). The HOMOs of the three five-membered rings change sign across the mirror plane perpendicular to the ring
through the heteroatom, so $t$ nearly vanishes at 90$^\circ$ rotation and at a 1.75-\AA\ slip across that plane, where
the phaseless form predicts 257--344~meV; for ethylene, whose HOMO has one sign, it follows all three scans (within-scan
Pearson $r\geq0.99$). Restoring the coefficient signs in the same isotropic sum recovers the nodes but not a scale that
transfers between molecules (62~meV at best). The hand-set coupling stays at 70--82~meV under rotation.

A coupling that follows orientation therefore needs signed orbital coefficients and directional orbital overlap:
overlap-based couplings with precomputed orbital coefficients supply both for intact molecules, and minimal-basis or
tight-binding layers (route (iii) of the main-text Discussion) carry them natively; per-atom charges and normalization weights do
not. The tests cover hole couplings of four small $\pi$-conjugated homodimers along one-dimensional cuts at one distance;
tilted and combined displacements were not tested, and in the rotated pyrrole dimers the HOMO pair mixes with other
orbitals (10--20\%). Supplementary Note~16 fits an overlap-based coupling to data-set dimers and uses these stacks as an
independent test.

\snote{Supplementary Note 15. Charge transition levels against PBE}
The certificate of the main text needs no reference. To see what its violations do to the quantity a defect
calculation is for, the stable charge state at a given Fermi level, both readouts of the three fixed-point models were
compared with the authors' own PBE energies (main-text Fig.~4a, Supplementary Figs.~\ref{fig:levels} and \ref{fig:relax} and
Table~\ref{tab:levels}).

\paragraph{Reference and model data.} The authors' data set contains the FHI-aims PBE energies of their four relaxed
242-atom vacancy cells (VO at $Q=0$, Vm at $-1$, Edi and Epuc at $+1$; Supplementary Note~4), identified by exact
coordinate match; each appears twice in the training split and not in the validation split. With the lowest state of
each charge, PBE places the $(+/0)$ level, $E(0)-E(+1)$, at \sioLevPbePlus~eV (Epuc) and the $(0/-)$ level,
$E(-1)-E(0)$, at \sioLevPbeMinus~eV; between them lies the neutral range, where the neutral state is most stable,
\sioLevPbeWinTwo~eV wide. These supercell levels carry no
finite-size correction; the models were trained on, and are compared with, the same uncorrected supercell energies. The
model energies and fixed-$\mu$ scans (34 values of $\mu$ from $-12$ to $-1$~eV) are those of the four cells strained
by $\leq$0.3\% to a common lattice (Supplementary Note~4); for the neutral cell, this changes the models' vertical
levels by at most \sioLevStrainLevMax~eV.

\paragraph{Readouts.} The integer-charge readout takes, at each $\mu$, the lowest $E_s(Q)+\mu Q$ over the four cells $s$
and $Q=-1$, 0 and $+1$, the usual construction of defect levels. The fixed-$\mu$ readout takes the SCF output of lowest
$E+\mu Q$ among the four cells; its levels are where its charge crosses $\pm1/2$ (linear interpolation on a 0.33-eV
grid).

\paragraph{Levels.} The integer-charge readout on the models' own energies places $(+/0)$ within \sioLevIntPlusMax~eV of PBE
and $(0/-)$ \sioLevIntMinusMin--\sioLevIntMinusMax~eV too high, an error of the energies that no readout
removes. The fixed-$\mu$ readout moves $(+/0)$ up by \sioLevScfPlusMin--\sioLevScfPlusMax~eV and $(0/-)$ down by
\sioLevScfMinusMin--\sioLevScfMinusMax~eV, shrinking the neutral range to \sioLevScfWinMin--\sioLevScfWinMax~eV: the
charge state is wrong over \sioLevWrongScfMin--\sioLevWrongScfMax~eV of Fermi level, against
\sioLevWrongIntMin--\sioLevWrongIntMax~eV with the integer-charge readout (Table~\ref{tab:levels}). The positive state that
persists beyond PBE's $(+/0)$ level sits on the puckered geometry of the positive vacancy, the configuration associated with the
paramagnetic E$'$ centre of silica.

\paragraph{Two mechanisms.} In the many-body model (Supplementary Fig.~\ref{fig:levels}b), the fixed-$\mu$ readout inside
PBE's neutral range comes from two cells. At the neutral cell VO the SCF returns fractional negative charge
(\sioLevVoQmax\ to \sioLevVoQmin~$e$) up to \sioLevVoExcessMax~eV above the model's lowest integer state, a state
ruled out by the model's own energy, as in the main-text certificate. Near the $(+/0)$ level the puckered cell Epuc
returns $Q=\sioLevBeyondQmin$ to \sioLevBeyondQmax, beyond the training charges ($-1$, 0 and $+1$), up to \sioLevBeyondBelow~eV below
every integer state (\sioLevBeyondBelowMin--\sioLevBeyondBelow~eV across models): at $\mu=\sioLevBeyondMu$~eV its
energy lies only \sioLevBeyondSlope~eV per removed electron above the same cell at $Q=+1$, whereas equilibrium at this
$\mu$ needs \sioLevBeyondMuNeg~eV. The model's own energy prefers these states, so equilibrium over continuous charge
would keep them; restricting the charge to the trained integers removes them. Within $|Q|\leq1$, the charge of
lowest $E(Q)+\mu Q$ at the cell of main-text Fig.~4b,d also stays fractional inside PBE's neutral range
(\sioLevPrefMin\ to \sioLevPrefMax~$e$; Supplementary Fig.~\ref{fig:levels}a, orange).

\paragraph{Relaxation at fixed Fermi level.} The readouts above use the PBE geometries. To see what a
constant-potential simulation with these models predicts, each of the four cells was relaxed at the \sioLevWinN\ grid
Fermi levels inside PBE's neutral range, all within the Kohn--Sham gap of the authors' neutral cell, by minimizing the
model's own grand potential $E+\mu Q$ (Methods; Supplementary Fig.~\ref{fig:relax}). In the many-body model the cell
started from the puckered positive vacancy stays puckered at every $\mu$ and is the most stable state from the bottom
of the neutral range up to \sioRlxEpAbove~eV above PBE's $(+/0)$ level, \sioRlxEpGapMin--\sioRlxEpGapMax~eV below the other
cells, with $Q=\sioRlxEpQmin$ to \sioRlxEpQmax\ and a Si--Si distance of \sioRlxEpDmin--\sioRlxEpDmax~\AA\ (PBE,
\sioRlxEpDpbe~\AA\ at $Q=+1$); at the top of this range it charges beyond $Q=+3$ and was stopped. A neutral oxygen
vacancy holds two electrons in its Si--Si bond, so a cell charge above $+2$ at a Fermi level inside the gap would need
holes in the valence band. Above this range the most stable state is the Si--Si dimer, reached from the three other
cells, with $Q=\sioRlxDimQmax$ to \sioRlxDimQmin, close to the unrelaxed readout. The one-body models keep a positive
state most stable up to \sioRlxPosAboveOne~eV above $(+/0)$, with puckered E$'$ charges of \sioRlxEpQminOne\ to
\sioRlxEpQmaxOne~$e$; in the linear model the margin at the top of this range is only \sioRlxGapLinMin~eV, and in the
nonlinear model two cells charge beyond $+3$ at the two lowest Fermi levels. Relaxation therefore raises $(+/0)$
further and shrinks the neutral range to \sioRlxWinMin--\sioRlxWinMax~eV (Table~\ref{tab:levels}). Of the \sioRlxN\
relaxations, \sioRlxConv\ converged, \sioRlxRunaway\ were stopped beyond $|Q|=3$, two (many-body, from Vm at the two
lowest Fermi levels, at least \sioRlxMaxStepGap~eV above the most stable state) reached the step limit, and one
(one-body linear, from Vm at $\mu=-3.33$~eV) ended in SCF divergence and is left out.

\paragraph{Scope.} PBE references exist only for $Q=-1$, 0 and $+1$, so outputs with $|Q|>1$ have no reference; the
relaxations find local minima of each model's grand potential from the four PBE cells, so lower minima may exist;
and every SCF, in the scans and at every relaxation step, starts from the default density, as do the single-cell scans that continuation sweeps reproduce (Supplementary Note~4). For the
one-body nonlinear model the fixed-charge SCF at $Q=-1$ does not converge at the neutral cell (as in Supplementary
Note~4), so its integer $(0/-)$ level uses the other three cells and is an upper bound.

\snote{Supplementary Note 16. A fitted diabatic coupling}
The prototype's first coupling (Supplementary Note~13) was set by hand. Against reference hole couplings it is 5--7
times too small for cofacial stacks at 3.5~\AA\ and does not change with orientation (Supplementary Note~14), and in the
EC clusters it spreads a hole that $\omega$B97M-V localizes (below). We fitted it first to energies and then to transfer
integrals (Supplementary Fig.~\ref{fig:tcoupling}, Supplementary Table~\ref{tab:tcoupling}).

\paragraph{Energies of a delocalizing reference.} GFN2-xTB, which labels the controlled backbone, does not localize
the hole of a cationic pair. Along the \pathNpairs\ approach paths of Supplementary Fig.~\ref{fig:cutoff}, the minority
molecule still carries \xtbDeFarQmin--\xtbDeFarQmax\ of the hole at 30~\AA, where the energy lies
\xtbDeFarEmin--\xtbDeFarEmax~eV below the integer limit; on the \xtbDeTestN\ held-out $Q=+1$ test dimers its median
share is \xtbDeTestMed\ (\xtbDeTestPct\% above 0.2). We trained a pairwise neural coupling,
$V_{ab}=-\sum_{i\in a,j\in b}g_\theta(\mathbf{s}_i+\mathbf{s}_j,\mathbf{s}_i\odot\mathbf{s}_j,r_{ij},Q)\,
e^{-\gamma(r_{ij}-3~\text{\AA})}$, with $g_\theta\geq0$ a network of two hidden layers (64 units) over the backbone
features $\mathbf{s}_i$, together with the backbone on all GFN2-xTB monomer and dimer energies and forces ($Q=0,\pm1$;
15 epochs, three seeds). Fine-tuned this way, the model lowers the mean absolute energy error on the \diabTestDimN\
$Q=\pm1$ test dimers from \handDimMae~eV (hand-set coupling, backbone unchanged) to \jointDimMae~eV, and its coupling
copies GFN2-xTB's error. At a closest contact of 3.5~\AA, the minority molecule of the approach paths carries
\jointPathMinorMin--\jointPathMinorMax\ of the hole (GFN2-xTB: \xtbPathMinorMin--\xtbPathMinorMax), and more than 5\%
of the hole moves up to closest contacts of \jointPathEndMin--\jointPathEndMax~\AA, beyond which the exponential factor
removes the coupling (Supplementary Fig.~\ref{fig:tcoupling}a). Over the labelled dimers (seed~0), the coupling is
\jointVnear~eV at closest contacts below 4~\AA\ and \jointVfar~meV at 7--9~\AA, where $\omega$B97M-V gives \jointTnear\
and \jointTfar~meV (medians; Supplementary Fig.~\ref{fig:tcoupling}b), and it fails every test below
(Supplementary Table~\ref{tab:tcoupling}).

\paragraph{Transfer integrals.} We therefore fitted the coupling to transfer integrals: hole and electron couplings
between the frontier orbitals (HOMOs, LUMOs) of the two molecules, by the projection method from
$\omega$B97M-V/def2-TZVP neutral dimers (GPU4PySCF, density fitting) as in Supplementary Note~14, for \tcNtrain\ dimers
of the backbone's training split and \tcNtest\ of its test split at their data-set geometries (closest contacts
\tcDmin--\tcDmax~\AA), with \tcNshift\ training dimers also rigidly separated to closest contacts of 5.5, 6.5 and
8.0~\AA. For the eclipsed stacks of Supplementary Note~14, def2-TZVP reproduces the def2-TZVPD couplings to within
\tcBasisPct\%, and for \tcDzN\ of the separated training dimers recomputed in def2-TZVPD it does so at the data-set
geometries (median difference \tcDzBase\%), but not beyond: there the def2-TZVPD couplings are larger by median factors
of \tcDzFive, \tcDzSix\ and \tcDzEight\ at 5.5, 6.5 and 8.0~\AA, and decay by \tcDzDecay~\AA$^{-1}$ between 5.5 and
8.0~\AA, against \tcTzDecay~\AA$^{-1}$ in def2-TZVP (medians; Supplementary Fig.~\ref{fig:tcoupling}g). The def2-TZVPD
decay is close to $\sqrt{2m_eI}/\hbar=\tcKappa$~\AA$^{-1}$, that of an orbital bound by the monomers'
$I=-\varepsilon_\mathrm{HOMO}$ (median); def2-TZVP lacks the diffuse functions that carry these tails. The fits weight
the separated geometries little (squared error plus a logarithmic term floored at 1~meV), so the def2-TZVP labels serve
there, and the def2-TZVPD couplings test the decay.

\paragraph{Orbitals.} Each fragment's frontier orbital $\phi_a$ comes from an extended H\"uckel calculation on the
fragment alone, with single Slater orbitals, standard parameters\cite{hoffmann1963eht} and the Wolfsberg--Helmholz
constant 1.75. Extended H\"uckel theory gives every oxygen 2p orbital the same energy whatever the atom's charge,
and for EC it does not place the oxygen lone pairs highest: its HOMO has a Mulliken share of \tcHetEcEht\ on
oxygen, against \tcHetEcRef\ in $\omega$B97M-V/def2-SVP (medians over the molecules of the EC pairs).
We made it charge-self-consistent: each valence orbital energy is shifted by the potential of the fragment's own
Mulliken charges, $h_\mu=h_\mu^0-\sum_B\gamma_{AB}q_B$, with the Klopman--Ohno $\gamma_{AB}$\cite{klopman1964,ohno1964} of the DFTB Hubbard
parameters\cite{elstner1998scc} scaled by $u$, iterated with damped mixing (all \tcScRuns\ fragment calculations
converged). We set $u$ without couplings, by the HOMO's Mulliken share on N, O, F and S in the training monomers
against $\omega$B97M-V/def2-SVP (median share \tcHetRef): the mean absolute error is \tcHetEht\ for extended H\"uckel,
\tcHetQ, \tcHetH, \tcHetT\ and \tcHetO\ for $u=0.25$, 0.5, 0.75 and 1, and \tcHetHf\ for HF/STO-3G; we use $u=\tcU$ (EC: oxygen share \tcHetEcSc).
Scaled by one constant per method (the median $t/S$ over the training geometries), the HOMO overlap $S$ of these
orbitals ranks the hole couplings of the EC pairs with Spearman $\rho=\tcLadEcSc$, against \tcLadEcEht\ for extended
H\"uckel, \tcLadEcSvp\ for $\omega$B97M-V/def2-SVP and \tcLadEcRef\ for the def2-TZVP orbitals of the labels, and the
constant that fits the EC pairs is \tcLadKEcSc\ times that of the training dimers (extended H\"uckel: \tcLadKEcEht;
def2-TZVP: \tcLadKEcRef). On the training dimers, $\rho$ is \tcLadTrEht\ (extended H\"uckel), \tcLadTrSc\
(self-consistent), \tcLadTrHfMin\ and \tcLadTrWbMin\ (HF and $\omega$B97M-V/STO-3G), \tcLadTrSvp\
($\omega$B97M-V/def2-SVP) and \tcLadTrRef\ (def2-TZVP): minimal-basis SCF orbitals do no better than the self-consistent
ones, and what remains is the basis (Supplementary Fig.~\ref{fig:tcoupling}h,i). Where a fragment's frontier orbital
is degenerate (gap below 1~meV: acetylene and benzene in HAB11, and one training dimer for electrons), we take the combinations of the two degenerate sets
with the largest overlap, the leading singular vectors of their overlap matrix, which do not depend on how the
eigensolver orients each set.

\paragraph{Form.} The overlap of these minimal-basis orbitals decays too fast between separated molecules, by
\tcSDecay~\AA$^{-1}$ between 5.5 and 8.0~\AA\ (median over the separated training dimers). Writing the overlap as a sum
over atom pairs, $S=\sum_{i\in a,j\in b}x_{ij}$, we use
\begin{equation*}
t_{ab}=C\,S\,\bar S^{\,p-1},\qquad \bar S=\Big(\sum_{i\in a,j\in b}x_{ij}^2\Big)^{1/2},
\end{equation*}
with $C$ and $p$ fitted. $\bar S$, the root-sum-square of the pair terms, has no cancellation between atom pairs. At a fixed
separation $t_{ab}$ is therefore linear in $S$: it keeps the sign of the overlap and passes linearly through its zeros,
which the orbital phases set. As the fragments separate, $\bar S$ decays with the largest pair terms, and $p<1$ slows the
decay of the single-$\zeta$ tails. $V_{ab}=-t_{ab}$ for holes and $+t_{ab}$ for electrons, with $C=\tcC$~eV and
$p=\tcP$ for holes (\tcCe~eV and \tcPe\ for electrons). The coupling needs no cutoff, and the orbitals, overlaps and
coupling are differentiable in the coordinates. For speed, the implementation leaves fragments whose closest atoms are
more than 20~\AA\ apart uncoupled; at 20~\AA, where $\bar S$ has reached the floor $\varepsilon=10^{-15}$ added to keep
$\bar S^{\,p-1}$ finite ($\bar S^2=\sum x_{ij}^2+\varepsilon^2$), the couplings of the \tcNtrain\ training and \tcNtest\
test dimers translated rigidly to that contact are below \tcSkipVh~eV (holes) and \tcSkipVe~eV (electrons). Removing a
coupling moves the lowest eigenvalue by at most its magnitude, so the energy changes by less than this where a pair
crosses 20~\AA.

\paragraph{Choice of form.} On the same labels we fitted the form of the hand-set coupling, a phaseless form over the
orbital populations, a free Slater--Koster form, and the overlap times one scale, with exponent scales per element, with
an added overlap of twice as diffuse orbitals and raised to a power, on both kinds of orbitals (Supplementary
Table~\ref{tab:tcoupling}; squared error plus the logarithmic term, L-BFGS, restarts ranked by the training loss,
rerun in short steps where the line search diverged). The
choice used training dimers only. On 20\% of them held out, the forms differ by less than the noise: the coupling used
has an RMSE of \tcValMain~meV, the extended-H\"uckel overlap with one scale \tcValOld~meV (95\% bootstrap interval of
the difference over dimers, \tcValLo\ to \tcValHi~meV), and the free Slater--Koster form \tcSkVal~meV. They differ
between separated molecules. The overlap with one scale decays by \tcDecayOld\ (extended H\"uckel) and
\tcDecayB~\AA$^{-1}$ (self-consistent) and gives \tcFarOld\ of the def2-TZVPD couplings at 8.0~\AA; the Slater--Koster,
phaseless and distance-only forms decay by \tcDecaySlowMin--\tcDecaySlowMax~\AA$^{-1}$ and exceed them \tcFarOverMin- to
\tcFarOverMax-fold; the coupling used decays by \tcDecayMain~\AA$^{-1}$ and gives \tcFarFive\ and \tcFarEight\ of the
def2-TZVPD couplings at 5.5 and 8.0~\AA\ (medians over the \tcDzN\ dimers). Raising the overlap itself to a power,
$t_{ab}=C\,\mathrm{sgn}(S)\,|S|^p$, also decays correctly (\tcPowDecay~\AA$^{-1}$) but is not analytic where $S$
vanishes and flattens the interior minima of the stacks of Supplementary Note~14 (\tcPowNodes\ of \tcNfNodesAll\
kept), so the power acts on $\bar S$ alone; we added the envelope after seeing this.

\paragraph{Tests.} No fit saw the test dimers, the stacks of Supplementary Note~14, HAB11 or the EC pairs; $u$, $C$
and $p$ were set without them. On the held-out test dimers, whose couplings are small (mean \tcTestMeanRef~meV), the
coupling used has an RMSE of \tcTestRmse~meV, $\rho=\tcTestRho$ and \tcTestThree\% within a factor of three, with a
median ratio to the references of \tcTestRatio; the extended-H\"uckel overlap with one scale has \tcOldTestRmse~meV,
$\rho=\tcOldTestRho$, \tcOldTestThree\% and \tcOldTestRatio. The \tcLpN\ test dimers whose two HOMOs lie mainly on
N, O, F or S (Mulliken share above one half in $\omega$B97M-V/def2-SVP), a lone-pair test set independent of EC, give
$\rho=\tcLpRho$, \tcLpThree\% within a factor of three and a median ratio of \tcLpRatio, against \tcOldLpRho, \tcOldLpThree\%
and \tcOldLpRatio\ for the extended-H\"uckel overlap and \tcEnvEhtLpRho, \tcEnvEhtLpThree\% and \tcEnvEhtLpRatio\ for the form
used on extended-H\"uckel orbitals: on this set the self-consistent orbitals improve the ranking, not the amplitudes. The forms built on the signed orbitals reproduce the
interior minima of the stacks of Supplementary Note~14 along rotations and slips (the coupling used \tcNfNodes\ of
\tcNfNodesAll, against none for the distance-only and phaseless forms), and the coupling used follows their amplitudes: its RMSE is \tcNfRmse~meV
on these stacks and \tcHabRmse~meV on HAB11 ($r=\tcHabR$), against \tcOldNfRmse\ and \tcOldHabRmse~meV for the
extended-H\"uckel overlap and \tcHandNfRmse\ and \tcHandHabRmse~meV for the hand-set coupling (Supplementary
Fig.~\ref{fig:tcoupling}d,e). The form used on extended-H\"uckel orbitals fits these $\pi$ stacks better
(\tcEnvEhtNfRmse\ and \tcEnvEhtHabRmse~meV; median ratio \tcEnvEhtNfRatio\ on the stacks of Supplementary Note~14, against
\tcNfRatio), but it overestimates the EC pairs \tcEnvEhtEcRatio-fold and ranks them with $\rho=\tcEnvEhtEcRho$. Across the cofacial stacks of HAB11, whose couplings decay by 1.34--1.53~\AA$^{-1}$
(Supplementary Note~14), the coupling used goes from \tcHabRatioNear\ to \tcHabRatioFar\ of the references between 3.5 and 5.0~\AA\
(medians; extended-H\"uckel overlap, \tcOldHabRatioNear\ to \tcOldHabRatioFar). Gaussian expansions of the orbitals
shorten the tails further: with STO-3G orbitals\cite{hehre1969sto3g} the carbon $2p\pi$--$2p\pi$ overlap at the fitted
exponent ($\zeta=\tcStoZeta$) is \tcStoTailFour\% of the exact value at 4~\AA\ and \tcStoTailFive\% at 5~\AA, and the
STO-3G coupling with trained exponents falls to \tcGexpHabRatioFar\ of HAB11 at 5.0~\AA. For the \tcEcPairN\ pairs of EC
molecules within 4~\AA\ in the clusters of Supplementary Note~11 ($\omega$B97M-V couplings of median \tcEcRefMed~meV,
at most \tcEcRefMax~meV), the coupling used follows the references ($\rho=\tcEcRho$, RMSE \tcEcRmse~meV,
\tcEcThree\% within a factor of three, median ratio \tcEcRatio), whereas no form on extended-H\"uckel orbitals does
($\rho$ from \tcEcRhoOrbMin\ to \tcEcRhoOrbMax; the extended-H\"uckel overlap has an RMSE of \tcOldEcRmse~meV and a
median ratio of \tcOldEcRatio) and the distance-only form ranks them with $\rho=\tcEcDistRho$. Electron couplings are
not reproduced by any form ($\rho\leq\tcElRhoMax$); for \tcLumoPosPct\% of the dimers both monomer LUMOs of
$\omega$B97M-V lie above the vacuum level, where the anion is unbound and a finite-basis LUMO is not a physical state.

\paragraph{In the diabatic model.} With the fitted coupling, the prototype passes the tests of Supplementary Note~13
(16-molecule errors \diabSixteenMin--\diabSixteenMax~meV, gap \diabGapPct\%, step across the cutoff at most
\diabJumpMax~eV, force--work residual at most \diabWorkMax~meV). On the $Q=+1$ test dimers its median coupling is
\tcDimV~meV (hand-set: \handDimV~meV), and the minority molecule carries more than 1\% of the hole in \tcDimMinorPct\% of
them (GFN2-xTB: a median share of \xtbDeTestMed). Along the approach paths it carries less than \tcPathMinorFour\ of the
hole beyond closest contacts of 4~\AA\ (Supplementary Fig.~\ref{fig:tcoupling}a); closer in, the two states mix where
their energies cross (\tcPathCrossShare\ at \tcPathCrossAt~\AA\ on one path of one seed). In the EC clusters ($N\leq\ecDftNmax$) the
fitted coupling between nearest neighbours is \tcEcVmin--\tcEcVmax~meV (medians over molecules), against
\diabEcVmin--\diabEcVmax~eV for the hand-set one. With the integer-charge states of MACE-POLAR-1 as diabatic states,
the hole stays on one molecule, as in $\omega$B97M-V (at most \tcEcPolarSecondMax\% on the second molecule, against
\tcEcDftSecondMax\%), and the IPs change by at most \tcEcPolarIpShift~meV, so the integer-charge result of
Supplementary Note~11 stands (Supplementary Fig.~\ref{fig:tcoupling}f). With the states of AIMNet2-NSE, whose four sites
at $N=4$ lie within \tcEcAimGapFour~meV of each other (MACE-POLAR-1: \tcEcPolarGapFour~meV), at most
\tcEcAimSecondMax\% of the hole moves to the second molecule. The hand-set coupling instead leaves
\diabEcDimerMin--\diabEcDimerMax\% of the hole on the second molecule of the dimer (\ecDftDimerMinor\% in
$\omega$B97M-V), spreads it over up to \diabEcSpreadMax\ molecules and lowers the IPs by \diabEcDropMin--\diabEcDropMax~eV,
changing the largest IP errors from \ecPartPolarErrMax\ to \diabEcPolarErr~eV (MACE-POLAR-1) and from
\ecPartAimErrMax\ to \diabEcAimErr~eV (AIMNet2-NSE). Neither coupling removes MACE-POLAR-1's rise from $N=\ecDftNmax$ to
128 (\diabEcPolarRise~eV), which lies in the integer-charge energies themselves. Because the fitted couplings of the
EC pairs follow the references (above), these cluster results test the coupling as well as the site energies.

\paragraph{Limits.} One self-consistent extended-H\"uckel orbital per molecule in a minimal basis ranks the couplings
less well than split-valence DFT orbitals do, and the two parameters, set at close contacts, leave the couplings at
5.5--8.0~\AA\ at \tcFarEight--\tcFarFive\ of the def2-TZVPD values (medians) and those of $\pi$ stacks about a sixth too
small. The coupling changes abruptly where a fragment's frontier orbitals
cross, and the diabatic model does not yet take the largest-overlap combination for degenerate ones. The electron coupling is not validated, and fractional-charge energetics across fragments were not tested. The
coupling ($\omega$B97M-V) and the diagonal energies (the GFN2-xTB-trained checkpoints) come from different references; a
production model would take both from one reference that localizes charge.

\begin{table}[!htbp]
\centering\footnotesize
\setlength{\tabcolsep}{2.8pt}
\caption{\textbf{Isolated-molecule IP check for electrolyte solvents} (eV; RDKit/MMFF geometries). Vertical IP from
$\omega$B97M-V/def2-TZVPD (GPU4PySCF, ions started from the converged neutral density) and model IP errors; bold,
errors larger than 1~eV. Main-text Fig.~3 uses def2-SVPD, which raises these IPs by \basisOffMin--\basisOffMax~eV
(EC \ecDftIPone~eV at $N=1$, phenol \dftClIPzero~eV at $n=0$).}
\label{tab:precheck}
\begin{tabular}{lrrrrrrrr}
\toprule
Molecule & $\omega$B97M-V & \shortstack{MACE-\\OMOL-0} & \shortstack{DPA4-\\Plus} & OrbMol & UMA & \shortstack{OrbMol-\\v2} &
\shortstack{AIMNet2-\\NSE} & \shortstack{MACE-\\POLAR-1}\\
\midrule
\input{nc_table_precheck}
\end{tabular}
\end{table}

\begin{table}[!htbp]
\centering\scriptsize
\setlength{\tabcolsep}{3pt}
\caption{\textbf{Reference electronic-structure calculations.} $\omega$B97M-V throughout, except the dispersion check;
vertical energies at the geometries of the model tests; figure numbers refer to the main text. ORCA~6.1: RIJCOSX with
def2/J, DefGrid2, TightSCF. GPU4PySCF~1.9.3 (PySCF~2.15.1): density fitting (DF) or exact Coulomb and exchange integrals
(exact J/K). Populations are summed over each molecule or fragment. Neutral-density start: the ion SCF starts from the
converged density of the neutral system.}
\label{tab:refsets}
\begin{tabular}{>{\raggedright\arraybackslash}p{3.5cm}>{\raggedright\arraybackslash}p{1.9cm}>{\raggedright\arraybackslash}p{1.8cm}>{\raggedright\arraybackslash}p{1.6cm}>{\raggedright\arraybackslash}p{3.7cm}>{\raggedright\arraybackslash}p{2.2cm}}
\toprule
Reference set (where used) & Code & Basis & Populations & Ionic states & Cross-check\\
\midrule
Ten cationic QM9 pairs and their molecules (Fig.~1a; Supplementary Fig.~\ref{fig:pairs}; Note~5) & ORCA & def2-TZVPD & Mulliken & default guess and merged
fragment orbitals with the charge on either fragment; SCF stability analysis & two molecules in GPU4PySCF: $\leq1$~meV\\
Same pairs, dispersion check (Note~5) & ORCA & def2-TZVPP & Mulliken & as above, $\omega$B97M-D3(BJ) & --\\
Acceptors and acenes: $I$, $A$, Janak slopes (Fig.~2d; Note~8) & ORCA & def2-TZVPD & -- & default guess &
p-benzoquinone and TCNE in GPU4PySCF: $\leq1$~meV\\
Fractional occupations, eight molecules (Fig.~2a; Note~5) & GPU4PySCF, DF & def2-TZVPD & -- & fixed fractional
occupations, aufbau at every step, each point from the previous density & Janak slopes within \dftFracJanakDev~eV/$e$\\
Random QM9 pairs (Supplementary Fig.~\ref{fig:pairs}; Note~5) & GPU4PySCF, DF & def2-TZVPD & -- & default guess and neutral-density start, lower
state kept & --\\
Phenol--water clusters, $n\leq\dftClNmax$, and three further clusters at $n=32$ (Fig.~3a,b; Supplementary
Fig.~14c; Notes~7, 11) & ORCA &
def2-SVPD & Hirshfeld & default guess & nested series in GPU4PySCF, exact J/K: IPs within \xcodeClMaxMeV~meV\\
Phenol with single waters (Fig.~3b; Note~11) & ORCA & def2-SVPD & Hirshfeld & default guess & --\\
Phenol with 128 and 256 waters (Fig.~3a; Note~11) & GPU4PySCF, exact J/K & def2-SVPD & Mulliken & neutral-density
start & --\\
EC clusters, $N\leq\ecDftNmax$ (Fig.~3d; Note~11) & GPU4PySCF, exact J/K & def2-SVPD & Mulliken & neutral-density start (also atomic guess for $N\leq4$; hole started on chosen molecules at $N=4$ and \ecDftNmax), lowest state kept & --\\
EC cluster, $N=64$ (Fig.~3d; Note~11) & GPU4PySCF, exact J/K & def2-SVPD & Mulliken & hole started on two chosen
molecules, lower state kept & --\\
Isolated solvents and aromatic controls (Table~\ref{tab:precheck}) & GPU4PySCF, exact J/K & def2-TZVPD,
def2-SVPD & -- & neutral-density start & --\\
\bottomrule
\end{tabular}
\end{table}

\begin{table}[!htbp]
\centering\footnotesize
\caption{\textbf{Charge transition levels of the oxygen vacancy in MACE-SCF} (eV; Supplementary Note~15). PBE: $(+/0)$
\sioLevPbePlus, $(0/-)$ \sioLevPbeMinus, width of the neutral range \sioLevPbeWinTwo. Model columns: level minus the
PBE level, and the width of the neutral range; fixed-$\mu$ levels are where the charge of the most stable state crosses $\pm\frac12$, interpolated on a 0.33-eV grid, and relaxed levels are read the same way from the most stable of the four cells relaxed at each $\mu$ (Supplementary Fig.~\ref{fig:relax}; the many-body $(+/0)$ is interpolated from a cell stopped beyond $Q=+3$, entered with its charge when stopped). The main text and Supplementary Note~15 quote instead the highest sampled $\mu$ at which a positive state is most stable (many-body: \sioLevEpAbove~eV above PBE's $(+/0)$ before relaxation, \sioRlxEpAbove~eV after), less than one grid step below these crossings. $^\dagger$Upper bounds: the fixed-charge SCF
at $Q=-1$ does not converge at the neutral cell, so the other three cells are used.}
\label{tab:levels}
\begin{tabular}{lrrrrrrrrr}
\toprule
& \multicolumn{3}{c}{Integer-charge readout} & \multicolumn{3}{c}{Fixed-$\mu$ readout} & \multicolumn{3}{c}{Relaxed at fixed $\mu$}\\
\cmidrule(lr){2-4}\cmidrule(lr){5-7}\cmidrule(lr){8-10}
Model & $(+/0)$ & $(0/-)$ & Width & $(+/0)$ & $(0/-)$ & Width & $(+/0)$ & $(0/-)$ & Width\\
\midrule
Many-body & \sioLevIntPlusMb & \sioLevIntMinusMb & \sioLevIntWinMb & \sioLevScfPlusMb & \sioLevScfMinusMb & \sioLevScfWinMb & \sioRlxPlusMb & \sioRlxMinusMb & \sioRlxWinMb\\
One-body linear & \sioLevIntPlusLin & \sioLevIntMinusLin & \sioLevIntWinLin & \sioLevScfPlusLin & \sioLevScfMinusLin & \sioLevScfWinLin & \sioRlxPlusLin & \sioRlxMinusLin & \sioRlxWinLin\\
One-body nonlinear & \sioLevIntPlusNl & \sioLevIntMinusNl$^\dagger$ & \sioLevIntWinNl$^\dagger$ & \sioLevScfPlusNl & \sioLevScfMinusNl & \sioLevScfWinNl & \sioRlxPlusNl & \sioRlxMinusNl & \sioRlxWinNl\\
\bottomrule
\end{tabular}
\end{table}

\begin{table}[!htbp]
\centering\scriptsize
\setlength{\tabcolsep}{2.0pt}
\caption{\textbf{Diabatic hole couplings against reference data} (RMSE in meV; Supplementary Note~16). All forms except
the hand-set one were fitted to the same training-split labels; none saw the test sets. Rows from ``EHT overlap, exact
Slater'' on use the Slater overlap of extended-H\"uckel (EHT) frontier orbitals, the last five of charge-self-consistent
ones (SC-EHT); ``diffuse overlap'' adds the overlap of orbitals with halved exponents, and the powers act on the overlap
itself or on its envelope (Supplementary Note~16). Par., parameters fitted to couplings; val., 20\% of the training
dimers held out (fit on the rest); decay, median decay constant of $|t|$ (\AA$^{-1}$) between closest contacts of 5.5
and 8.0~\AA, and 8~\AA, median ratio to the def2-TZVPD coupling at 8.0~\AA, over the \tcDzN\ separated training
dimers recomputed in def2-TZVPD (decay \tcDzDecay~\AA$^{-1}$); test, held-out test-split dimers ($\times3$, share within
a factor of three among references above 0.1~meV); Note~14, the 228 stacked homodimers of Supplementary Note~14 (nodes,
interior minima of the reference reproduced); HAB11, eleven cofacial dimer cations at 3.5--5.0~\AA\ (MRCI+Q/NEVPT2
references); EC, \tcEcPairN\ molecule pairs from the EC clusters of Supplementary Note~11 ($\rho$, Spearman).
References other than HAB11 are $\omega$B97M-V projection couplings. $^a$Pairwise network over the backbone features,
trained with the backbone on GFN2-xTB energies and forces (seed 0); not evaluated on the EC pairs; thiophene excluded
(no S in the backbone). $^b$Hubbard scale $u=\tcU$, set by the HOMO character of the training monomers (not counted).}
\label{tab:tcoupling}
\begin{tabular}{lrrrrrrrrrrrr}
\toprule
& & \multicolumn{3}{c}{Training dimers} & \multicolumn{2}{c}{Test dimers} & \multicolumn{2}{c}{Note~14 stacks} &
\multicolumn{2}{c}{HAB11} & \multicolumn{2}{c}{EC pairs}\\
\cmidrule(lr){3-5}\cmidrule(lr){6-7}\cmidrule(lr){8-9}\cmidrule(lr){10-11}\cmidrule(lr){12-13}
Coupling & Par. & Val. & Decay & 8~\AA & RMSE & $\times3$ (\%) & RMSE & Nodes & RMSE & $r$ & RMSE & $\rho$\\
\midrule
\input{nc_table_coupling}
\end{tabular}
\end{table}

\clearpage
\section*{Supplementary Figures}

\begin{figure}[!htbp]
\centering
\includegraphics[width=\textwidth]{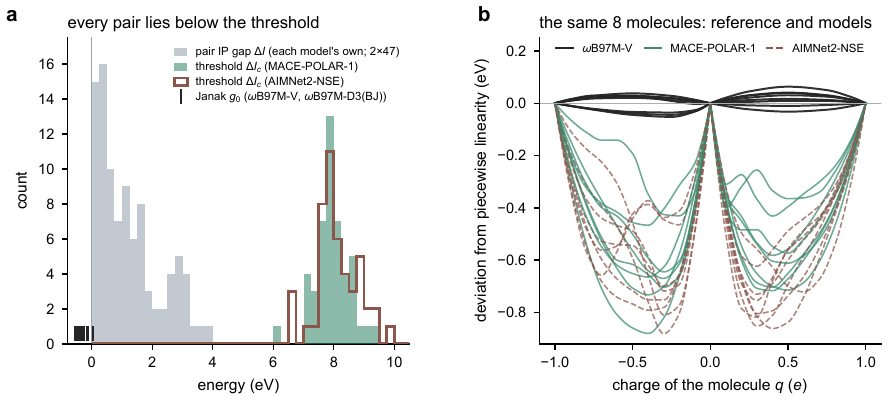}
\caption{\textbf{Localization thresholds and the reference functional.} \textbf{a},~Localization thresholds $\Delta I_c$
of the \nScan\ scanned cation pairs in MACE-POLAR-1 (filled) and AIMNet2-NSE (outline) (histograms; grid maximum of the quotient that defines them; the
supremum is reached at the smallest transfer, so the values approach the limit $t\to0$), the IP differences $\Delta I$ of
the pairs in each model's own IPs (grey; both models pooled, 2$\times$\nScan) and the Janak end-slope criteria $g_0$ of $\omega$B97M-V and $\omega$B97M-D3(BJ) for ten
pairs each (ticks): a local criterion, the limit $t\to0$ of the quotient that defines the threshold, not the full threshold of
the functional. \textbf{b},~Deviation from linearity of eight molecules (six QM9 molecules of the scanned pairs,
p-benzoquinone and TCNE) in $\omega$B97M-V with fixed fractional occupations (black) and in the constrained-charge scans
of the two models (green); $q<0$, anion branch; $q>0$, cation branch. The thresholds sampled on the occupation grid of
$\omega$B97M-V are given in Supplementary Table~\ref{tab:frac}.}
\label{fig:critical_pairs}
\end{figure}

\begin{figure}[!htbp]
\centering
\includegraphics[width=\textwidth]{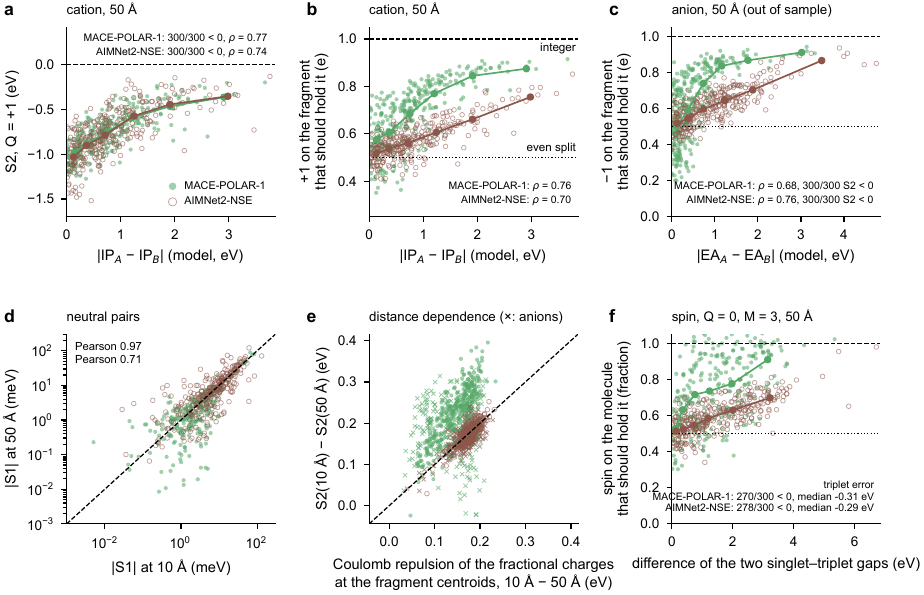}
\caption{\textbf{Charge-normalization signatures.} MACE-POLAR-1 (green, filled) and AIMNet2-NSE (brown, open), pairs
50~\AA\ apart unless stated; lines, binned means; $\rho$, Spearman correlations. \textbf{a},~Charged size-consistency
error $S_2$ and \textbf{b},~charge on the lower-IP fragment, against the model IP difference. \textbf{c},~Anions: charge
on the higher-EA fragment against the electron-affinity difference. \textbf{d},~Neutral non-additivity $|S_1|$ at 10 and
50~\AA\ (Pearson correlations: MACE-POLAR-1 upper, AIMNet2-NSE lower). \textbf{e},~Change of $S_2$ between 10 and 50~\AA\
against the Coulomb repulsion of the model's fractional fragment charges placed at the centroids (crosses, anions); for
MACE-POLAR-1 the change exceeds this estimate because its polarization updates respond to the other fragment (cations, no
fit: mean observed change 0.23~eV against 0.14~eV estimated; AIMNet2-NSE 0.18 against 0.18~eV). \textbf{f},~Spin-triplet
pairs: fraction of the spin on the lower-gap molecule against the difference of the two singlet--triplet gaps (fractions
above 1 occur when the other molecule carries opposite spin density).}
\label{fig:signatures}
\end{figure}

\begin{figure}[!htbp]
\centering
\includegraphics[width=\textwidth]{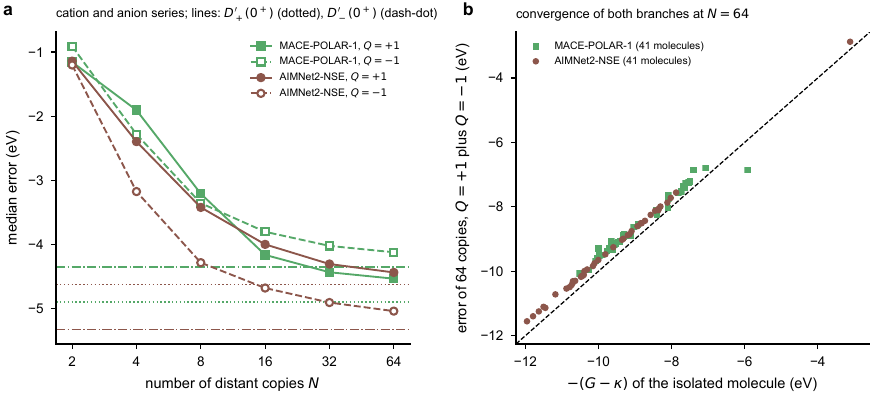}
\caption{\textbf{Cation and anion series of the charge-normalized models.} \textbf{a},~Median error of $N$ copies at
$Q=+1$ (filled) and $Q=-1$ (open); lines, the limits $D_+'(0^+)$ (dotted) and $D_-'(0^+)$ (dash-dot), medians over the
lower-IP molecules in these series. \textbf{b},~Error of 64 copies at $Q=+1$ plus that at $Q=-1$, two separate
calculations, against $-(G-\kappa)$ of the isolated molecule; by equations~(3) and (4) the two agree in the limit of many
copies, so the offset measures how far 64 copies are from it.}
\label{fig:sizedetail}
\end{figure}

\begin{figure}[!htbp]
\centering
\includegraphics[width=\textwidth]{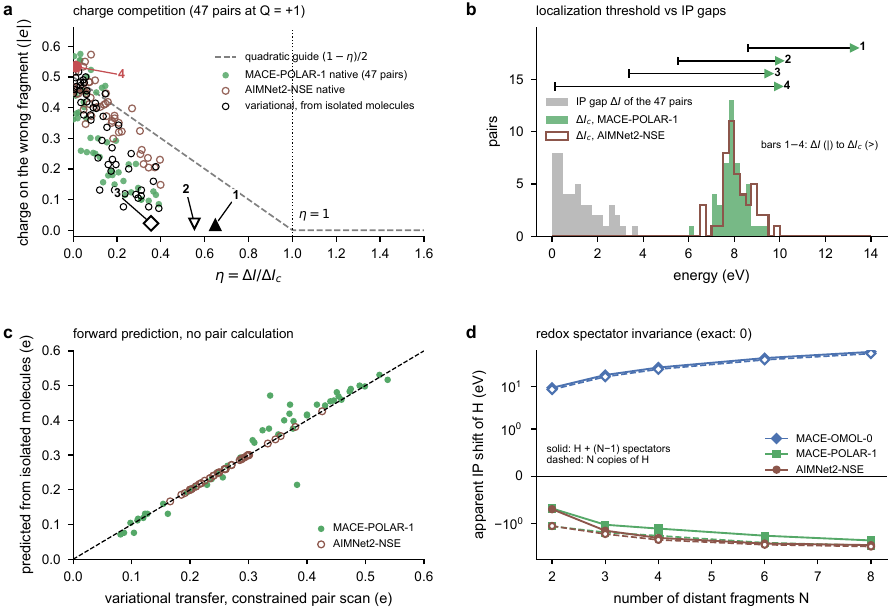}
\caption{\textbf{Localization threshold and apparent ionization energy} ($Q=+1$, 50~\AA). \textbf{a},~Charge on the
higher-IP fragment against $\eta=\Delta I/\Delta I_c$ for the scanned pairs: native charges of both models and variational charges predicted from the isolated molecules; large symbols, MACE-POLAR-1 for four further systems: (1)
H$_3$O$^+$(H$_2$O)$_2$ next to (H$_2$O)$_3$, (2) OH$^-$(H$_2$O)$_2$ next to (H$_2$O)$_3$ and (3) Cl$^-$ next to Cl$_2$
(ion + cluster; open symbols, anions), and (4) a water radical cation shared by (H$_2$O)$_3$ and (H$_2$O)$_2$ at $Q=+1$
(red), where the fragments compete; dashed, $(1-\eta)/2$, the minimum for two equal quadratic curves. \textbf{b},~Localization thresholds $\Delta I_c$ of both models
and IP differences $\Delta I$ of the pairs; bars 1--4, $\Delta I$ (|) to $\Delta I_c$ ($>$) of the same systems.
\textbf{c},~Variational transfer predicted from the isolated molecules against the minimum of the constrained pair scan
(Pearson $r=\critPredRPolar$ and \critPredRAim, mean absolute deviations \critPredMAEPolar\ and \critPredMAEAim~$e$ in the
transfer and \critPredMeVPolar\ and \critPredMeVAim~meV in the energy, MACE-POLAR-1 and AIMNet2-NSE). \textbf{d},~Shift
of the apparent IP of $H$, the lower-IP molecule of a pair, caused by $N-1$ distant spectators (solid) or for $N$ copies (dashed); exact, 0.}
\label{fig:critical}
\end{figure}

\begin{figure}[!htbp]
\centering
\includegraphics[width=0.85\textwidth]{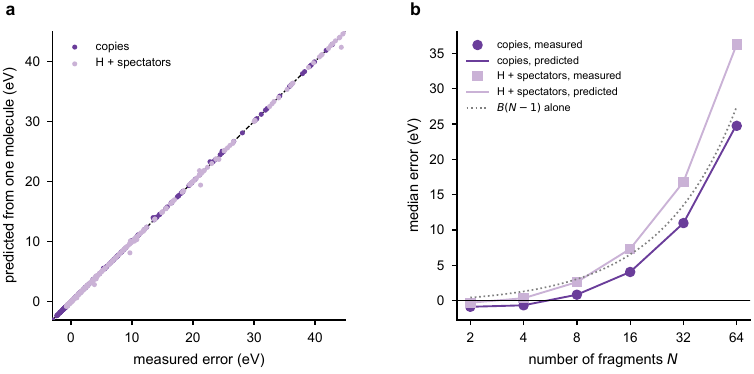}
\caption{\textbf{OrbMol-v2 predicted from single molecules.} Errors of $N$ distant fragments at total charge $+1$ from
equation~(6). \textbf{a},~Predicted against measured error for every pair and $N$ (copies, and $H$, the lower-IP molecule of a pair, with $N-1$
spectators); dashed, $y=x$. \textbf{b},~Median error against $N$, measured (symbols) and predicted (lines), and the linear
term $B_\mathrm{copy}(N-1)$ of the two-term fit alone (dotted).}
\label{fig:orbmol}
\end{figure}

\begin{figure}[!htbp]
\centering
\includegraphics[width=\textwidth]{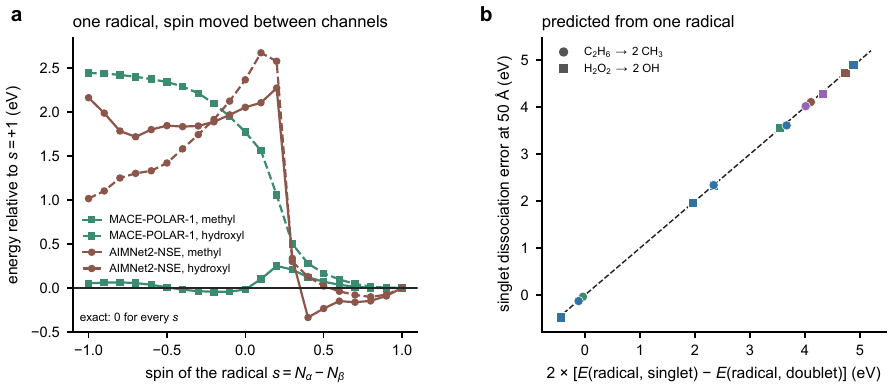}
\caption{\textbf{Spin of distant radicals.} \textbf{a},~Energy of one methyl or hydroxyl radical against
$s=N_\alpha-N_\beta$ in MACE-POLAR-1 (squares) and AIMNet2-NSE (circles), with the two spin-channel charges prescribed
at total charge 0 (per-fragment constraint), relative to the doublet $s=+1$; exact theory gives the same energy for
every $s$. \textbf{b},~Singlet dissociation error at 50~\AA\ of ethane and H$_2$O$_2$ against twice the model's
single-radical singlet-label error ($M=1$ minus $M=2$) for the seven spin-aware models (blue, global embedding and
pooled;
green, charge-normalized; purple, hybrid OrbMol-v2); dashed, $y=x$.}
\label{fig:spin}
\end{figure}

\begin{figure}[!htbp]
\centering
\includegraphics[width=\textwidth]{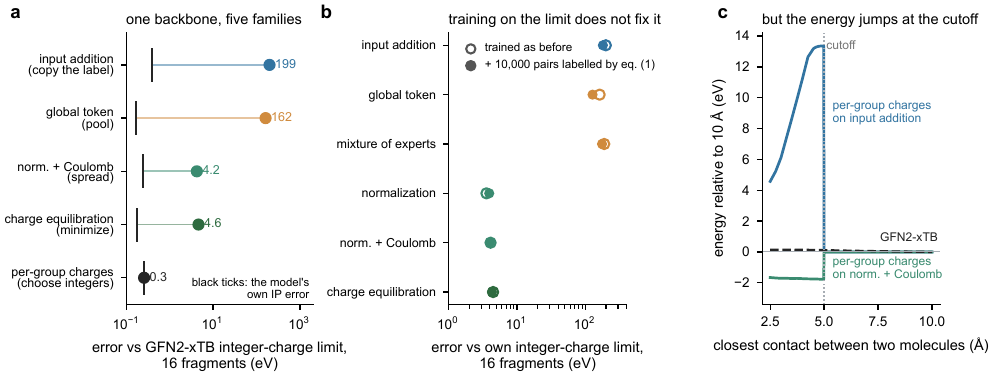}
\caption{\textbf{Controlled backbone} (one PaiNN-type backbone trained on GFN2-xTB data; means over three seeds).
\textbf{a},~Error of one molecule with fifteen distant spectators sharing one positive charge, against the GFN2-xTB
integer-charge limit (equation~(1)), for five families of conditioning schemes; ticks, each model's own IP error.
\textbf{b},~Error of the same system against the model's own integer-charge limit, without (open) and with (filled)
\ctlNaug\ added pairs labelled by equation~(1). \textbf{c},~Energy of a pair at total charge $+1$ against its closest
contact, relative to 10~\AA\ (medians over \pathNpairs\ pairs): per-group integer charges jump where the molecules enter each
other's 5~\AA\ cutoff.}
\label{fig:backbone}
\end{figure}

\begin{figure}[!htbp]
\centering
\includegraphics[width=\textwidth]{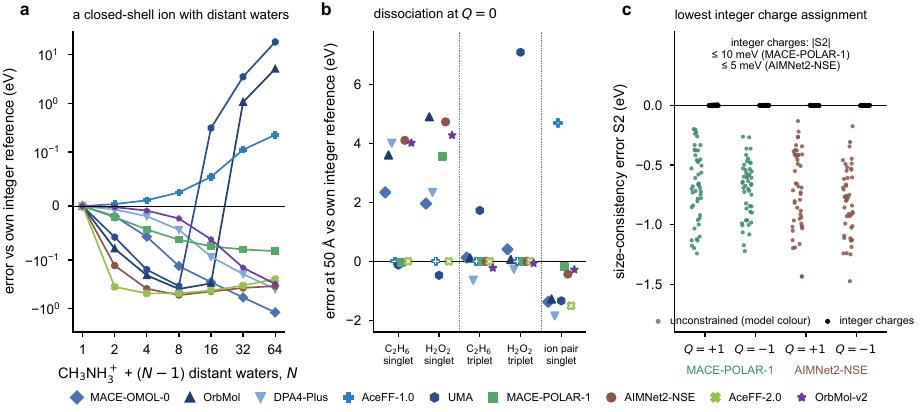}
\caption{\textbf{Ions, dissociating radicals and integer charges.} \textbf{a},~A methylammonium ion with $N-1$ waters
55~\AA\ apart: error relative to the model's own integer-charge limit (closed-shell ion and neutral waters; symmetric
logarithmic axis); other ions in Supplementary Table~\ref{tab:real}. \textbf{b},~Error at 50~\AA\ of dissociating
pairs at $Q=0$ relative to the model's own limit: two doublet radicals for C$_2$H$_6$ and H$_2$O$_2$, and the lower of
the neutral radicals and the ions with their Coulomb attraction for the ion pair CH$_3$NH$_3^+$/CH$_3$COO$^-$; open
symbols, spin-independent models. \textbf{c},~Size-consistency error $S_2$ of the \nScan\ scanned pairs (50~\AA) for
MACE-POLAR-1 and AIMNet2-NSE, unconstrained and with the lowest integer charge assignment of the model's own fragment energies.}
\label{fig:realistic}
\end{figure}

\begin{figure}[!htbp]
\centering
\includegraphics[width=\textwidth]{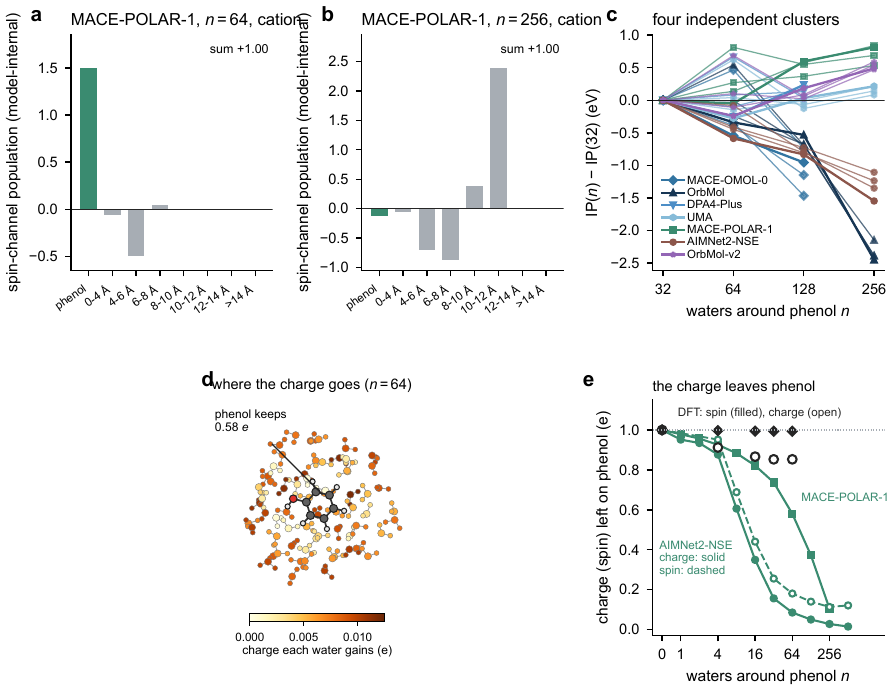}
\caption{\textbf{Phenol--water clusters: spin channels, configurations and where the charge goes.} \textbf{a},\textbf{b},~Spin-channel populations of MACE-POLAR-1 (cation;
difference of the two spin-channel charges summed over phenol and over water shells by the distance of the oxygen from
the phenol centroid). These are model-internal quantities, not trained against spin densities; the $\omega$B97M-V spin
on phenol is at least \dftClSpinMin\ up to $n=\dftClNmax$. \textbf{a},~$n=64$. \textbf{b},~$n=256$.
\textbf{c},~Change of the vertical IP from $n=32$ for the cluster of the main text (thick) and three further clusters
built and relaxed in the same way with other random seeds (thin), for the models evaluated on all four. At $n=32$
$\omega$B97M-V gives IPs of \seedDftIPmin--\seedDftIPmax~eV in the four clusters, with \seedDftHoleMin--\seedDftHoleMax~$e$ of
the Hirshfeld charge on phenol, and MACE-OMOL-0, MACE-POLAR-1, OrbMol, OrbMol-v2, DPA4-Plus and UMA stay within
\seedAgreeMax~eV of it in every cluster. Between
$n=32$ and 256 the IP changes by \seedPolarDriftMin\ to \seedPolarDriftMax~eV (MACE-POLAR-1), \seedOrbTwoDriftMin\ to
\seedOrbTwoDriftMax~eV (OrbMol-v2), \seedUmaDriftMin\ to \seedUmaDriftMax~eV (UMA), \seedAimDriftMax\ to \seedAimDriftMin~eV
(AIMNet2-NSE) and \seedOrbDriftMax\ to \seedOrbDriftMin~eV (OrbMol); MACE-OMOL-0 changes by \seedOmolDriftMax\ to
\seedOmolDriftMin~eV up to $n=128$. \textbf{d},~Phenol with 64 waters, each water coloured by the charge it gains on
ionization in MACE-POLAR-1. \textbf{e},~Charge, and AIMNet2-NSE spin, left on phenol (native models), with the
Hirshfeld charge and spin of $\omega$B97M-V.}
\label{fig:cluster_spin}
\end{figure}

\begin{figure}[!htbp]
\centering
\includegraphics[width=\textwidth]{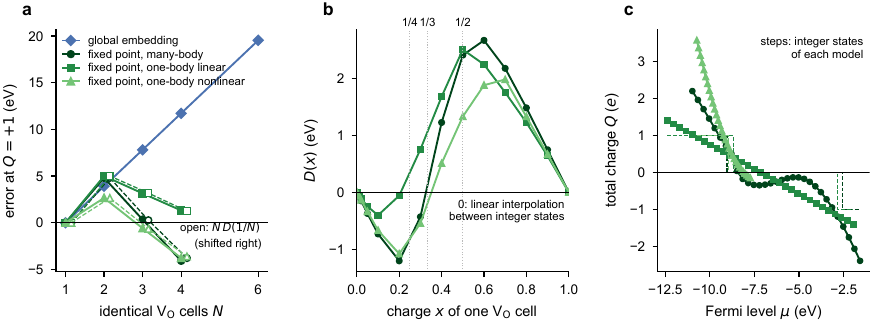}
\caption{\textbf{Oxygen vacancies in $\alpha$-quartz SiO$_2$} (vertical; models of ref.~\citenum{baldwin2026designspace}).
\textbf{a},~Charging-energy deviation of $N$ identical vacancy cells at total charge $+1$ (relative to single-cell
integer charging in an interacting periodic stack; not the non-interacting limit of equation~(1)): global charge
embedding (equal to $(N-1)$ times the charging energy of one cell) and three fixed-point models (filled), with
$N\,D(1/N)$ from the single-cell scan (open, shifted right). \textbf{b},~$D(x)$ of one vacancy cell at total charge $+x$
(fixed-point models), relative to the linear interpolation between the model's integer-charge energies (zero line); for a
periodic cell the reference also contains a neutralizing-background term, estimated in Supplementary
Fig.~\ref{fig:periodic}. \textbf{c},~Total charge of one vacancy cell against the Fermi level; thin steps, the integer
charge states that each model's own energies make most stable.}
\label{fig:sio2}
\end{figure}

\begin{figure}[!htbp]
\centering
\includegraphics[width=\textwidth]{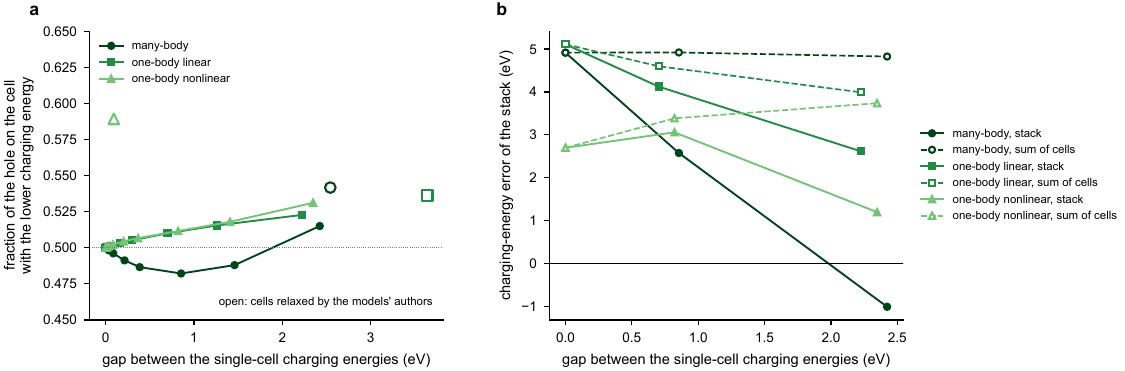}
\caption{\textbf{Two different vacancy cells sharing a hole} (stacked 242-atom cells at total charge $+1$; the second
cell interpolated toward the positive-dimer geometry; fixed-point models of ref.~\citenum{baldwin2026designspace}).
\textbf{a},~Fraction of the hole (charges summed over each cell) on the cell with the lower single-cell charging energy,
against the difference between the single-cell charging energies; open, double-vacancy cells relaxed by the models' authors.
\textbf{b},~Charging-energy deviation of the interacting periodic stack (filled; not the non-interacting limit of
equation~(1)) and of the two single cells at the same split (open). The two agree for identical cells by periodicity and
part as the cells become different, so single-cell charging-energy differences do not fix the preferred division of the hole.}
\label{fig:sio2split}
\end{figure}

\begin{figure}[!htbp]
\centering
\includegraphics[width=0.55\textwidth]{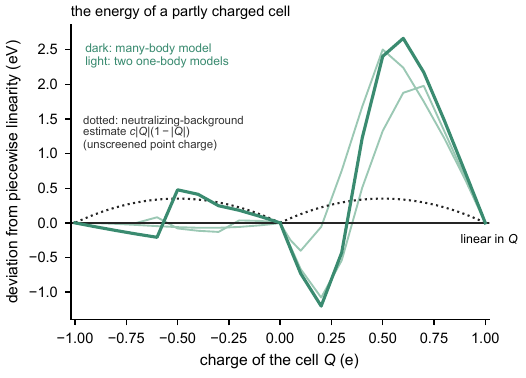}
\caption{\textbf{Energy of a partly charged vacancy cell} (fixed-point models of
ref.~\citenum{baldwin2026designspace}): deviation from linearity between the integer-charge energies (dark,
many-body model; light, one-body models). Dotted, the deviation that a neutralizing background contributes in our
estimate, $+\alpha k_\mathrm e|Q|(1-|Q|)/2L$ on both branches, the deviation of $-\alpha k_\mathrm eQ^2/2L$ for a point charge in a cubic cell of the same volume without screening (an
estimate, not a bound; Supplementary Note~4).}
\label{fig:periodic}
\end{figure}

\begin{figure}[!htbp]
\centering
\includegraphics[width=\textwidth]{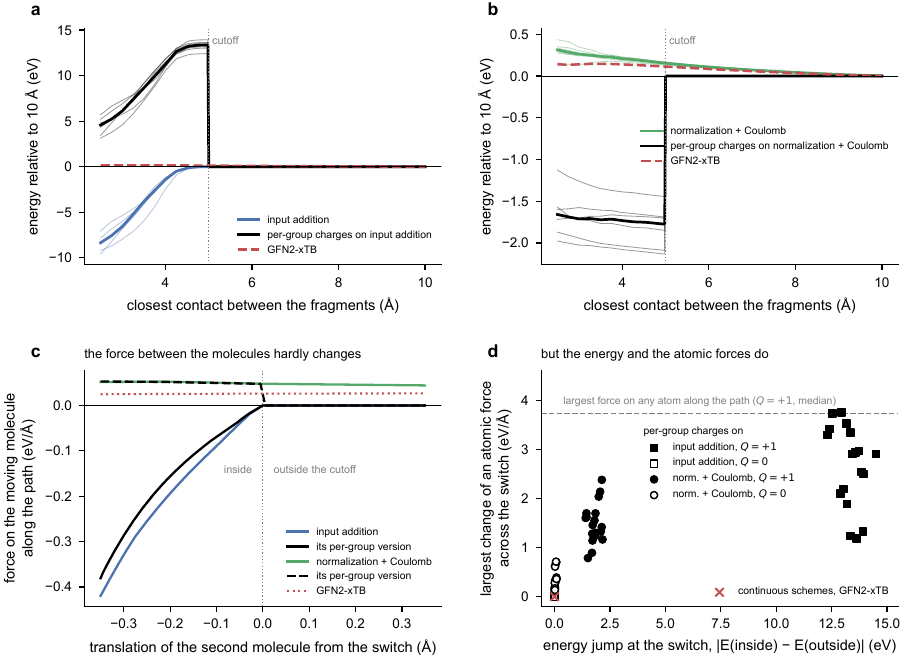}
\caption{\textbf{Per-group integer charges at the cutoff.} Two test molecules of the controlled backbone brought
together along the line of their centroids at total charge $+1$. \textbf{a},\textbf{b},~Energy relative to a closest
contact of 10~\AA\ for \pathNpairs\ pairs (thin) and their median (thick), with GFN2-xTB (dashed, median), for input
addition and the per-group integer charges built on it (\textbf{a}) and for normalization + Coulomb and the per-group
charges built on it (\textbf{b}). Beyond the 5~\AA\ cutoff the per-group models sit at their own integer-charge limit; inside it
they become their continuous counterparts. \textbf{c},~Autograd force on the moving molecule along the path near the
switch (medians over the pairs, one seed). \textbf{d},~Largest change of an atomic force across the switch against the
energy jump, for every pair and \cutNseeds\ seeds; dashed, the median of the largest atomic force along the paths at
$Q=+1$.}
\label{fig:cutoff}
\end{figure}

\begin{figure}[!htbp]
\centering
\includegraphics[width=0.65\textwidth]{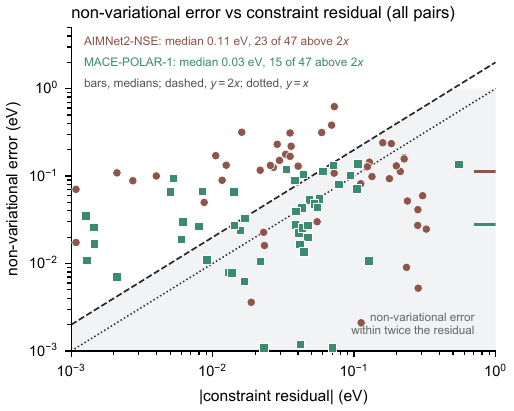}
\caption{\textbf{Pairwise comparison of non-variational error and constraint residual.} Energy of the projected native
state above the constrained minimum (non-variational error) against the magnitude of the difference between the native
output and its projection (constraint residual), for all \nScan\ pairs. Bars at the right edge show medians; dashed,
$y=2x$; dotted, $y=x$. Values below 1~meV are drawn at 1~meV. Twice the residual is an empirical diagnostic threshold,
not a bound (Supplementary Table~\ref{tab:fourenergy}).}
\label{fig:selection}
\end{figure}

\begin{figure}[!htbp]
\centering
\includegraphics[width=0.72\textwidth]{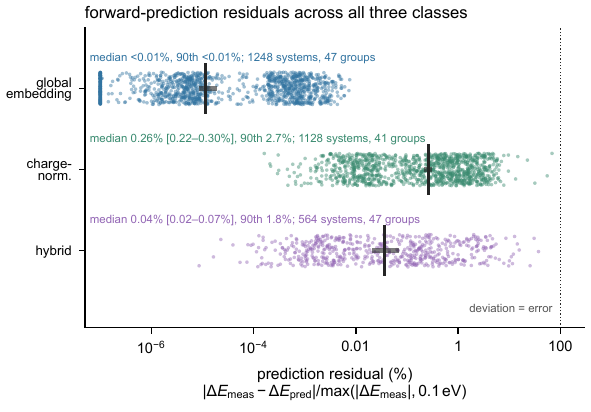}
\caption{\textbf{Relative forward-prediction residuals across all three architecture classes.} Deviation of the finite-$N$
single-molecule prediction from the measured multi-fragment error,
$100|\Delta E_\mathrm{meas}-\Delta E_\mathrm{pred}|/\max(|\Delta E_\mathrm{meas}|,0.1~\mathrm{eV})$ (\%), per system
(dots; bars, medians; thick grey segments, 95\% intervals of the median from 2,000 bootstrap resamples of whole parent pairs or hole-holding molecules, since the instances of one molecule are correlated; the labels give medians, intervals,
90th percentiles and the numbers of instances and groups): global embedding (MACE-OMOL-0,
DPA4-Plus and AceFF-1.0, where AceFF-1.0 is included strictly as an architectural check of equation~(2) outside its
spin-independent closed-shell physical scope; \resCopyN\ instances; OrbMol and UMA excluded owing to global pooling and
MoLE routing), charge-normalized (MACE-POLAR-1 and AIMNet2-NSE, copies at $Q=\pm1$; \resSpreadN\ instances), and hybrid
(OrbMol-v2, copies and spectators; \resBothN\ instances). Values below $10^{-7}\%$ are drawn at $10^{-7}\%$. In
energy, the mean absolute deviations are \resCopyMeanMeV\ (global embedding), \resSpreadMeanMeV\ (charge-normalized) and
\resBothMeanMeV~meV (hybrid), as quoted in the main text.}
\label{fig:residuals}
\end{figure}

\begin{figure}[!htbp]
\centering
\includegraphics[width=0.72\textwidth]{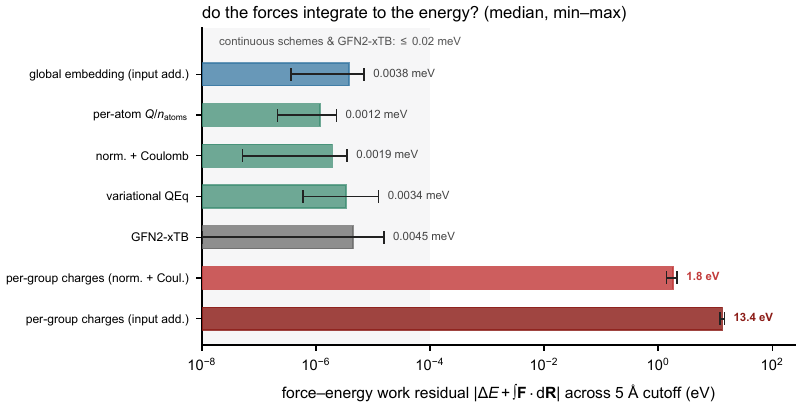}
\caption{\textbf{Force--work residuals across the 5~\AA\ cutoff.} $|\Delta E+\int\mathbf F\cdot\mathrm d\mathbf R|$ along
approach paths at $Q=+1$ across every test pair and seed of the controlled backbone (bars, medians; whiskers, ranges): all four tested continuous schemes
(input addition, per-atom $Q/n_\mathrm{atoms}$, normalization + Coulomb and variational QEq) and GFN2-xTB integrate their forces to
their energies within $\leq0.02$~meV, whereas per-group integer charges miss the entire cutoff energy jump
(Supplementary Note~1 and Supplementary Fig.~\ref{fig:cutoff}).}
\label{fig:work}
\end{figure}

\begin{figure}[!htbp]
\centering
\includegraphics[width=\textwidth]{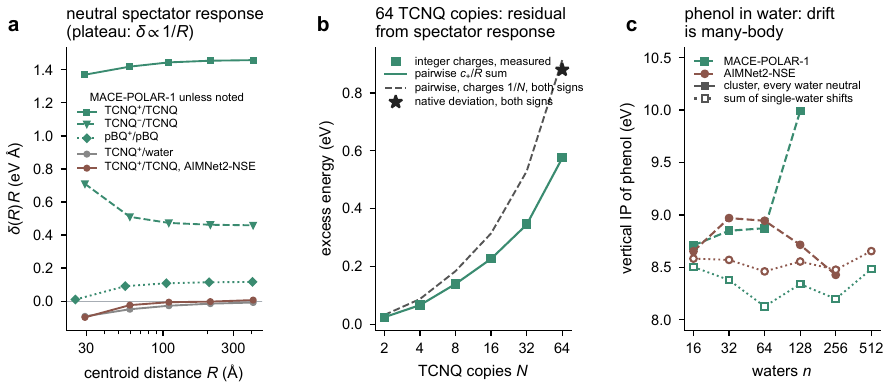}
\caption{\textbf{Response of neutral spectators and phenol--water additivity} (Supplementary Note~9). \textbf{a},~Pair
energy of a charged molecule and a neutral spectator held at zero charge and spin, minus the isolated fragments, times
the centroid distance, $\delta(R)R$, against $R$ (closest contacts 20--400~\AA; MACE-POLAR-1 unless noted): a plateau
is a $1/R$ law, a decay to zero a faster law. \textbf{b},~TCNQ copies with integer charges at $Q=+1$ in MACE-POLAR-1:
excess energy relative to the model's own integer-charge limit (squares) against the pairwise sum of the cation
coefficient over the copies (solid); dashed, the same sum with charges $1/N$ on every copy and both signs of the charge;
star, the native deviation of the 64-copy sum $\Delta E_{64}(+1)+\Delta E_{64}(-1)$ from its single-molecule prediction.
\textbf{c},~Vertical IP of phenol with every water held at zero charge and spin (filled) and from the sum of single-water
shifts at the cluster positions (open), for MACE-POLAR-1 (to $n=128$, GPU memory) and AIMNet2-NSE.}
\label{fig:spectator}
\end{figure}

\begin{figure}[!htbp]
\centering
\includegraphics[width=\textwidth]{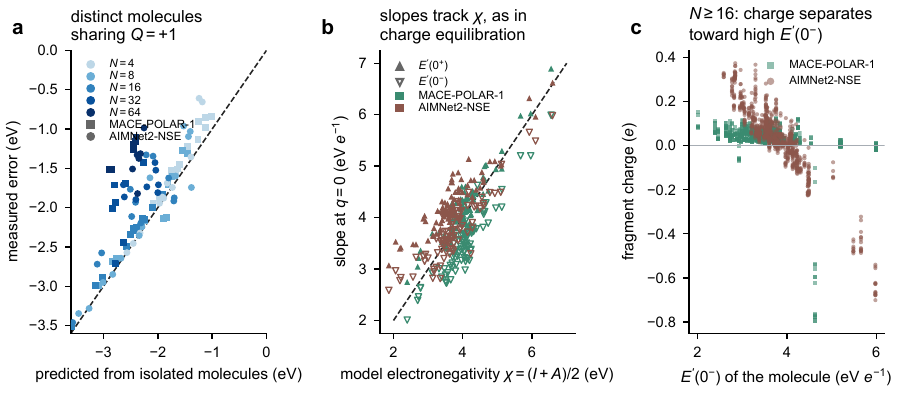}
\caption{\textbf{Heterogeneous assemblies at $Q=+1$} (Supplementary Note~9). \textbf{a},~Measured error of \hetSets\ sets
of $N=4$--64 distinct molecules against the prediction from the isolated-molecule curves with point-charge Coulomb
energies and non-negative fragment charges; dashed, $y=x$. \textbf{b},~Slopes $E'(0^+)$ and $E'(0^-)$ of the isolated
curves against the model's own electronegativity $\chi=(I+A)/2$ for the \hetMol\ molecules; dashed, slope $=\chi$.
\textbf{c},~Native fragment charges in assemblies of $N\geq16$ against the molecule's $E'(0^-)$.}
\label{fig:het}
\end{figure}

\begin{figure}[!htbp]
\centering
\includegraphics[width=\textwidth]{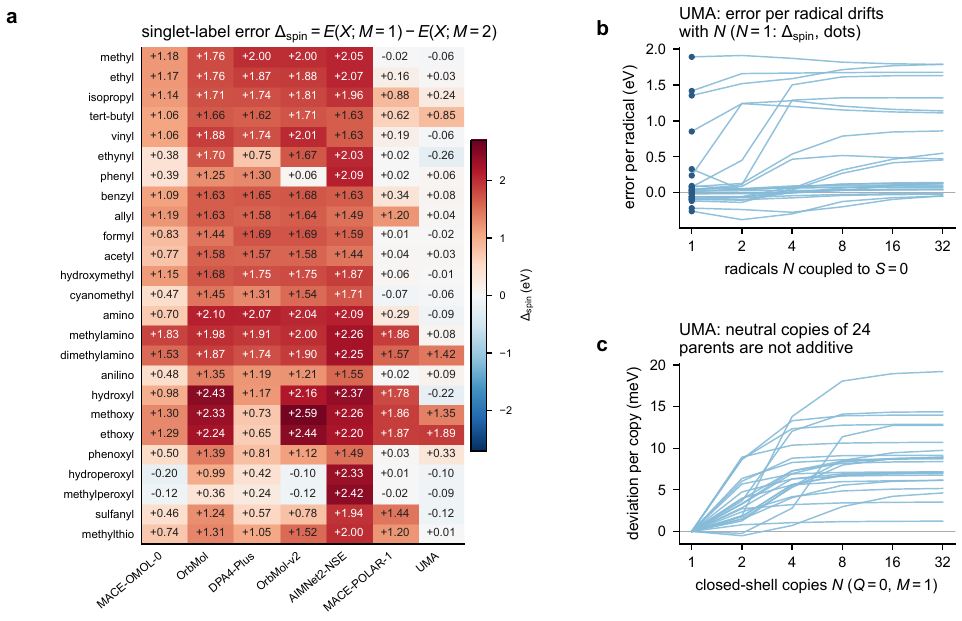}
\caption{\textbf{Radical spin benchmark} (Supplementary Note~10). \textbf{a},~Singlet-label error
$\Delta_\mathrm{spin}=E(X;0,1)-E(X;0,2)$ (eV) of \spinRadN\ radicals in the seven spin-aware models. \textbf{b},~UMA: error per
radical of $N$ copies coupled to total spin zero ($M=1$) against $N$; $N=1$ marks $\Delta_\mathrm{spin}$ (dots).
\textbf{c},~UMA: deviation from additivity per copy of $N$ closed-shell neutral copies ($Q=0$, $M=1$) of the
\spinUmaNeutN\ distinct parents.}
\label{fig:spinbench}
\end{figure}

\begin{figure}[!htbp]
\centering
\includegraphics[width=\textwidth]{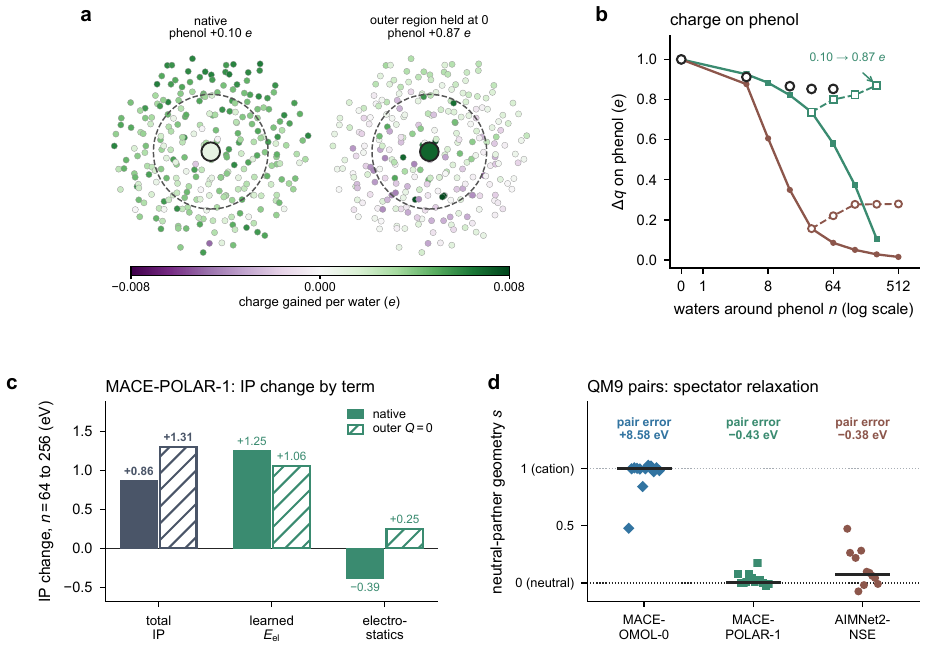}
\caption{\textbf{Phenol--water clusters: where the hole goes} (Supplementary Note~11). \textbf{a},~Charge gained per
water on ionization in MACE-POLAR-1 ($n=256$), natively and with waters beyond the nearest 32 (dashed ring) held at
$Q=0$ and zero spin as one region, so single waters can still polarize; centre, phenol (PhOH), a large disc shaded from 0 to 1~$e$, with its charge above each map (enlarged from main-text
Fig.~3c). \textbf{b},~Ionization-induced
charge change $\Delta q$ on phenol versus water count $n$: MACE-POLAR-1 and AIMNet2-NSE natively (solid) and
constrained (dashed), and the $\omega$B97M-V Hirshfeld charge to $n=64$ (black circles). \textbf{c},~MACE-POLAR-1 IP
change ($n=64$ to 256) split into its learned electron-energy head and multipole electrostatics. \textbf{d},~Relaxed
geometry of the distant neutral spectator (\forceNpairs\ isolated QM9 pairs at 50~\AA, $Q=+1$) projected onto each
model's own neutral ($s=0$) to cation ($s=1$) displacement (bars, medians; top, median relaxed pair errors $S_2$ against the lowest integer charge assignment). Relaxed geometries do not certify energies:
MACE-POLAR-1 keeps the distant neutral partner near its neutral geometry despite a \relaxStwoPolar~eV energy error.}
\label{fig:phenolsi}
\end{figure}

\begin{figure}[!htbp]
\centering
\includegraphics[width=\textwidth]{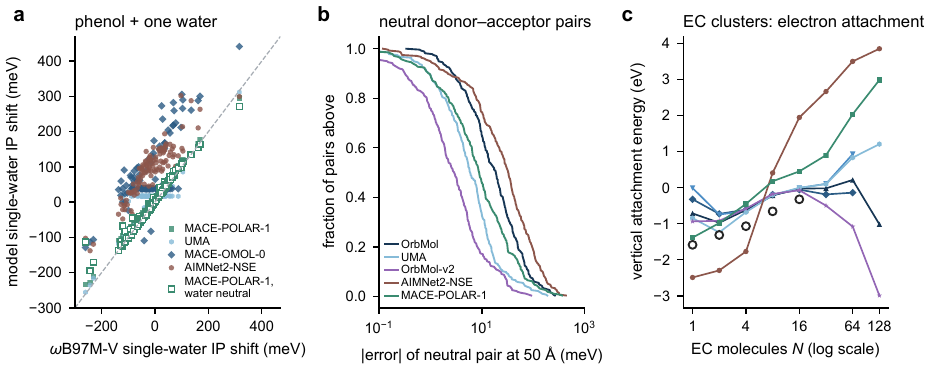}
\caption{\textbf{Single waters, neutral donor--acceptor pairs and electron attachment to EC clusters} (Supplementary
Note~11). \textbf{a},~IP shift of phenol by one water at its cluster position (\mechNdimer\ waters): models natively
(filled) and MACE-POLAR-1 with the water held neutral (open) against $\omega$B97M-V/def2-SVPD; dashed, equality.
\textbf{b},~Fraction of the \daPairs\ neutral pairs of molecules with bound anions (50~\AA\ apart, $Q=0$) whose error
exceeds a given magnitude; MACE-OMOL-0 and DPA4-Plus are exact and do not appear on the logarithmic axis.
\textbf{c},~Vertical attachment energy $E_N(0)-E_N(-1)$ of the nested EC clusters: models and $\omega$B97M-V/def2-SVPD
(open circles; basis-sensitive, Supplementary Note~11).}
\label{fig:r12si}
\end{figure}

\begin{figure}[!htbp]
\centering
\includegraphics[width=\textwidth]{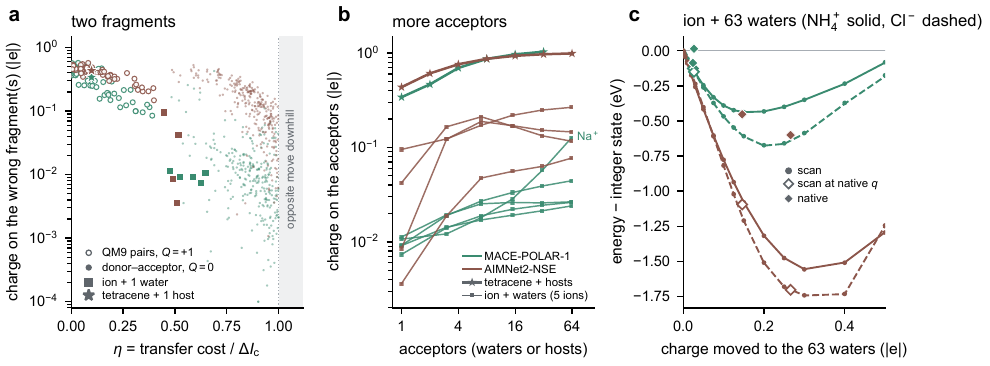}
\caption{\textbf{When charge normalization looks localized} (MACE-POLAR-1 green, AIMNet2-NSE brown; fragments 50--55~\AA\
apart; Supplementary Note~2). \textbf{a},~Native charge on the wrong fragment(s) of two-fragment systems against
$\eta$ = (integer transfer cost)/$\Delta I_c$, where the localization threshold $\Delta I_c$ is the cost the integer state
needs to be a minimum: \nScan\ QM9 pairs at $Q=+1$ (open circles), \daPairs\ neutral
donor--acceptor pairs (dots; two MACE-POLAR-1 pairs below $10^{-4}$~$e$ drawn at $10^{-4}$), five ions with one water
(squares; AIMNet2-NSE without Na$^+$) and tetracene with one anthracene (stars); shaded, $\eta\geq1$, where the plotted transfer costs energy; the opposite transfer is then downhill, for closed-shell pairs and, as the positive control shows, for doublets (Supplementary Note~2 and Supplementary Fig.~\ref{fig:posctl}). \textbf{b},~Native charge on the acceptors against their number: ions with up to 63 waters (thin lines) and
tetracene with up to 64 anthracene hosts (thick lines, stars). \textbf{c},~Energy of NH$_4^+$ (solid) and Cl$^-$ (dashed) with 63 waters relative to the integer state along the spin-symmetric path that moves charge from the ion to the waters: constrained-charge scans of the 64-fragment system (circles) and the isolated molecules plus the Coulomb energy of the fragment charges (lines); open diamonds, constrained energy at the native fragment charges (its height above the scan minimum is the non-variational error); filled diamonds, native energy (its offset from the open diamond is the constraint residual).}
\label{fig:boundary}
\end{figure}

\begin{figure}[!htbp]
\centering
\includegraphics[width=\textwidth]{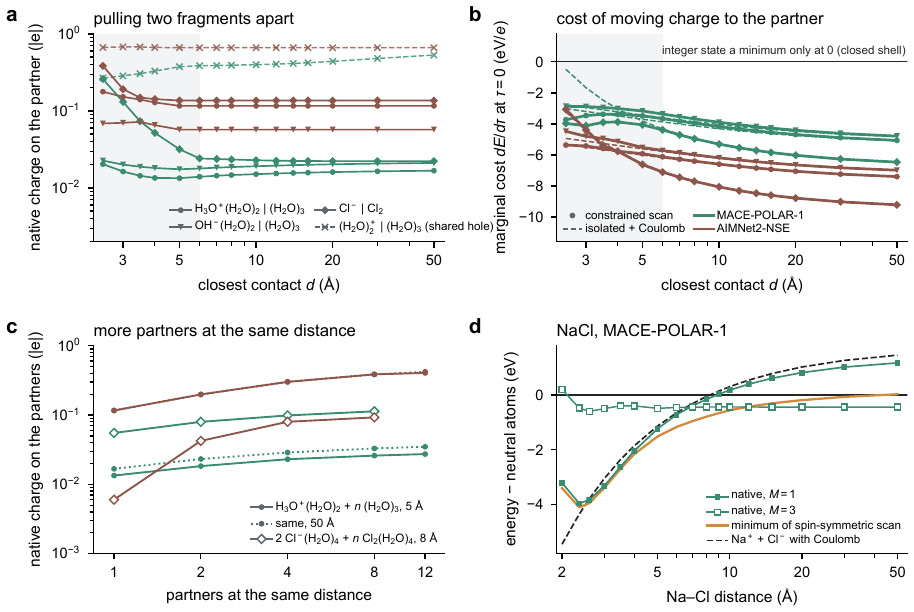}
\caption{\textbf{Distance and number of partners} (MACE-POLAR-1 green, AIMNet2-NSE brown; Supplementary Note~2).
\textbf{a},~Native charge on the partner against the closest contact $d$ for systems 1--4 of Supplementary
Fig.~\ref{fig:critical}a; crosses, the shared-hole water cation, in which exact theory puts the hole on the lower-IP fragment once the fragments separate; shaded, within the 6-\AA\ cutoff of MACE-POLAR-1. \textbf{b},~Marginal cost of moving charge from
the integer state to the partner (d$E$/d$\tau$ at $\tau=0$, $\tau$ the charge moved), from the constrained-charge scans (symbols) and from the isolated molecules plus the
Coulomb energy of the fragment charges (dashed); the integer state of closed-shell fragments can be a minimum only at
zero. \textbf{c},~Native charge on the acceptors against their number at the same contact: H$_3$O$^+$(H$_2$O)$_2$ with
water trimers at 5 (solid) and 50~\AA\ (dotted; for AIMNet2-NSE the two coincide), and two Cl$^-$(H$_2$O)$_4$ clusters
with Cl$_2$(H$_2$O)$_4$ clusters at 8~\AA\ (open diamonds), the analogues of MACE-POLAR-1's localization tests.
\textbf{d},~NaCl in MACE-POLAR-1 at $Q=0$, relative to the neutral atoms: native energy of the singlet ($M=1$, filled
squares) and the triplet ($M=3$, open squares), minimum of the spin-symmetric constrained scan from the ions to the
neutral atoms (orange), and Na$^+$ and Cl$^-$ with their Coulomb attraction (dashed).}
\label{fig:distance}
\end{figure}

\begin{figure}[!htbp]
\centering
\includegraphics[width=\textwidth]{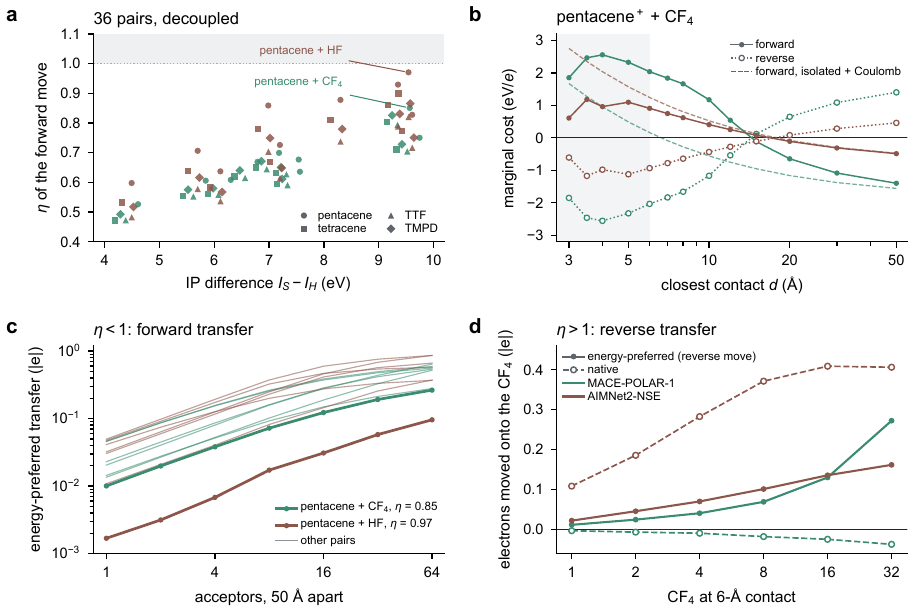}
\caption{\textbf{Positive control: shared holes far apart in IP} (doublet cations, $Q=+1$; MACE-POLAR-1 green,
AIMNet2-NSE brown; Supplementary Note~2). \textbf{a},~$\eta$ of the forward move (the hole from the donor to the neutral
acceptor, in the hole's channel) against the models' IP difference $I_S-I_H$ (acceptor minus donor) for four donors (symbols) and nine acceptors,
decoupled; shaded, $\eta\geq1$. \textbf{b},~Marginal cost of the forward and the reverse move (further positive charge
onto the donor, an electron onto the acceptor) for pentacene$^+$ with CF$_4$ on its plane normal against the closest
contact, from constrained-charge scans; dashed, the forward cost from the isolated molecules plus the point-charge
Coulomb energy; shaded, within the 6-\AA\ cutoff of MACE-POLAR-1. The integer state is a minimum only where both costs
are non-negative. \textbf{c},~Energy-preferred forward transfer against the number of acceptors, 50~\AA\ apart, for the
seven pairs with up to 64 acceptors (isolated molecules plus the Coulomb energy of the fragment charges); thick, the pair
nearest $\eta=1$ in each model. \textbf{d},~Pentacene$^+$ with 1--32 CF$_4$ at a closest contact of 6~\AA, where
$\eta>1$: energy-preferred reverse transfer from constrained-charge scans (filled) and the native electron charge on the
CF$_4$ (open; negative for MACE-POLAR-1, whose native charges move slightly the other way).}
\label{fig:posctl}
\end{figure}

\begin{figure}[!htbp]
\centering
\includegraphics[width=\textwidth]{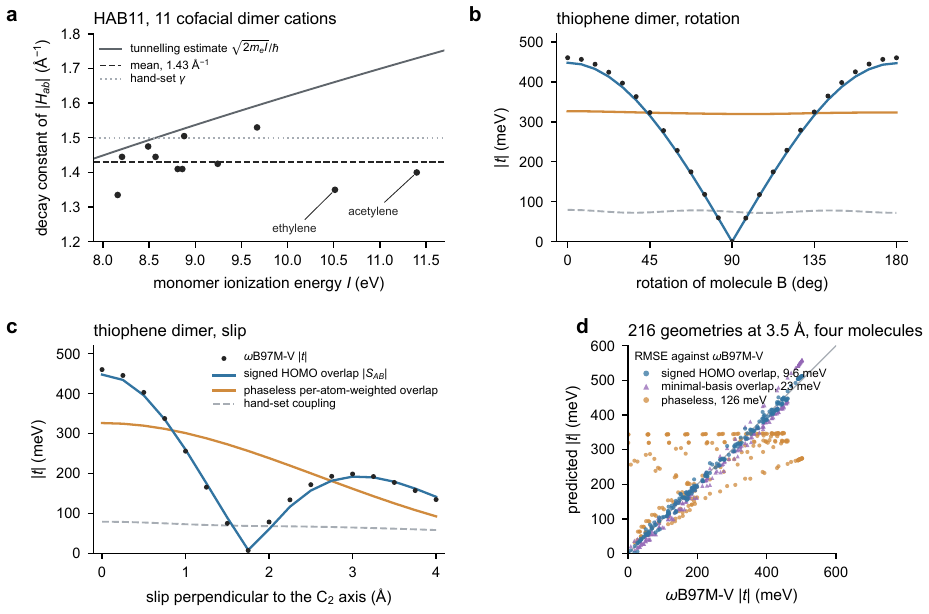}
\caption{\textbf{Reference data for the diabatic coupling} (Supplementary Note~14). \textbf{a},~Decay constant of the
reference hole coupling $|H_{ab}|$ of the eleven HAB11 cofacial dimer cations against the adiabatic ionization energy
of the monomer, with the tunnelling estimate
$\sqrt{2m_eI}/\hbar$ (line), the mean (dashed) and the hand-set $\gamma$ of the prototype's first version, kept as a control (dotted). \textbf{b},\textbf{c},~Hole
coupling of the thiophene dimer at 3.5~\AA\ against the rotation of molecule B about the stacking axis (\textbf{b}) and
its slip perpendicular to the C$_2$ axis (\textbf{c}): $\omega$B97M-V projection couplings (black) against the signed
HOMO overlap $|S_{AB}|$ (blue) and its phaseless analogue built on per-atom HOMO populations (orange), each with one global scale fitted over
all four molecules, and the first version's hand-set coupling (grey, dashed). \textbf{d},~Predicted against $\omega$B97M-V
$|t|$ for all geometries at 3.5~\AA\ (ethylene, thiophene, furan and pyrrole), including the overlap of the HOMOs
projected onto a minimal basis (purple); line, $y=x$.}
\label{fig:coupling}
\end{figure}

\begin{figure}[!htbp]
\centering
\includegraphics[width=\textwidth]{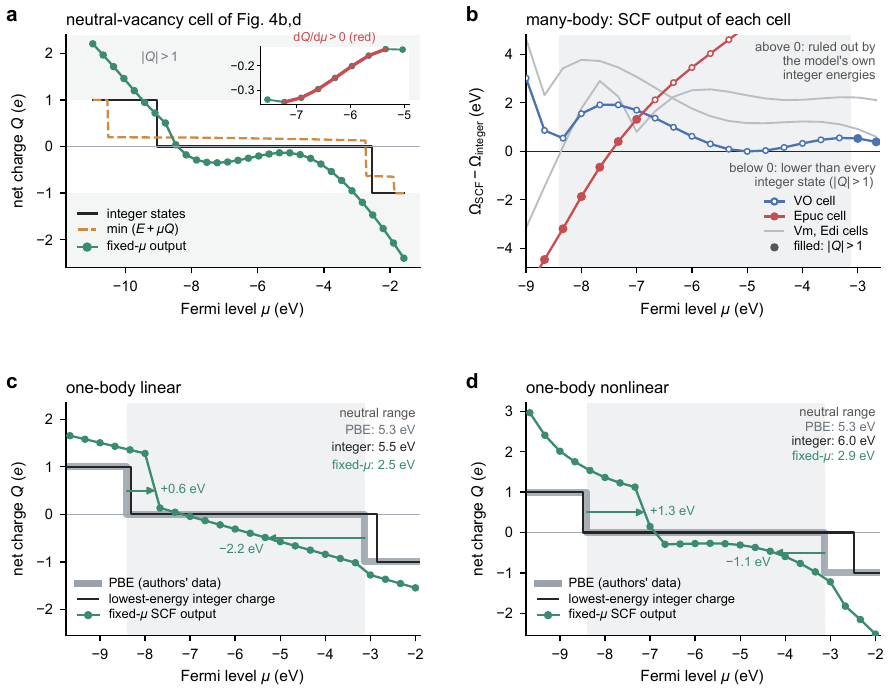}
\caption{\textbf{Defect charge states against PBE} (Supplementary Note~15). \textbf{a},~Neutral-vacancy cell of main-text Fig.~4b,d:
fixed-$\mu$ SCF output (green), the charge minimizing its own $E(Q)+\mu Q$
within $|Q|\leq1$ (orange) and its integer states (black), with $|Q|>1$ shaded; inset, steps where the charge rises
with $\mu$ (red). \textbf{b},~Many-body model on the four PBE-relaxed cells (VO, neutral vacancy; Vm, negative; Edi, Si--Si dimer and Epuc,
puckered E$'$ centre, both positive): grand potential of each cell's fixed-$\mu$
output relative to the model's lowest integer state; filled symbols, $|Q|>1$; shading, PBE's neutral range.
\textbf{c},\textbf{d},~As the unrelaxed readouts of main-text Fig.~4a for the one-body linear (\textbf{c}) and nonlinear (\textbf{d}) models.}
\label{fig:levels}
\end{figure}

\begin{figure}[!htbp]
\centering
\includegraphics[width=\textwidth]{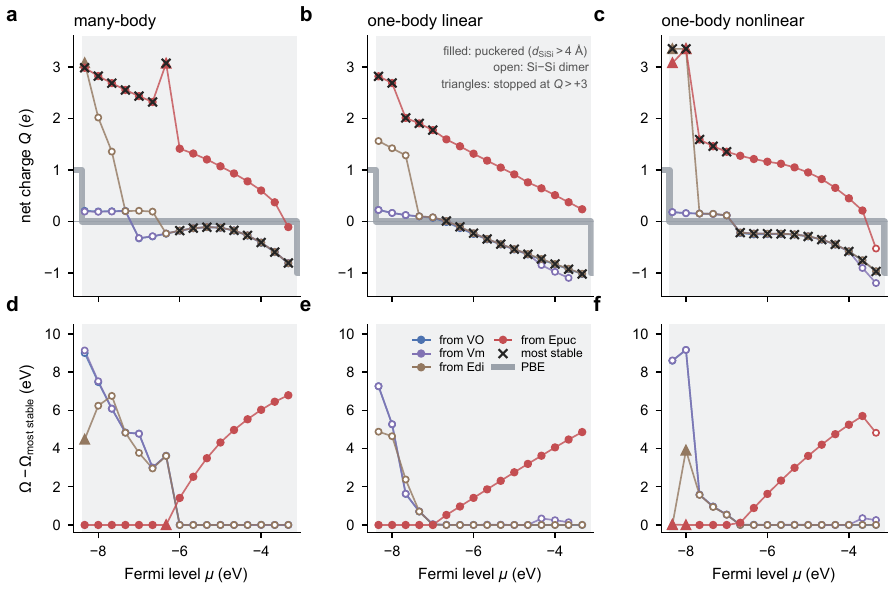}
\caption{\textbf{Relaxation at fixed Fermi level} (Supplementary Note~15). Each of the four PBE cells relaxed on the
model's own grand potential at every grid Fermi level inside PBE's neutral range (shading; Methods).
\textbf{a}--\textbf{c},~Net charge of each relaxed cell (colour, start cell; filled, puckered, Si--Si distance above
4~\AA; open, Si--Si dimer; triangles, stopped beyond $|Q|=3$, drawn at their charge when stopped, at most 3.35), the
most stable state (crosses) and PBE (grey) for the many-body (\textbf{a}), one-body linear (\textbf{b}) and one-body
nonlinear (\textbf{c}) models. \textbf{d}--\textbf{f},~Grand potential of each relaxed cell above the most stable state.
Where only one of the VO and Vm starts is visible, the two coincide; one one-body linear relaxation (from Vm at
$\mu=-3.33$~eV) ended in SCF divergence and is omitted.}
\label{fig:relax}
\end{figure}

\begin{figure}[!htbp]
\centering
\includegraphics[width=\textwidth]{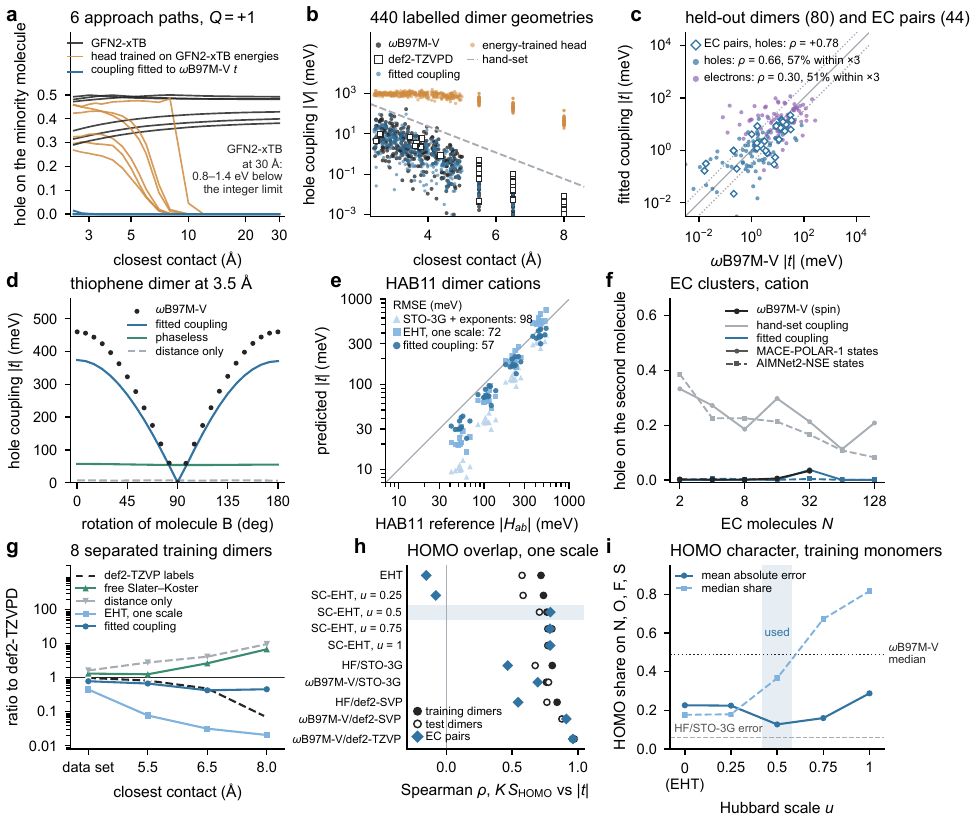}
\caption{\textbf{Fitted diabatic coupling} (Supplementary Note~16). \textbf{a},~Hole share of the minority molecule
along the \pathNpairs\ $Q=+1$ approach paths of Supplementary Fig.~\ref{fig:cutoff}: GFN2-xTB (black), the coupling
head trained with the backbone on GFN2-xTB energies (orange) and the smooth diabatic model with the fitted coupling (blue); seed~0. \textbf{b},~Hole coupling against the closest contact for every
labelled dimer geometry: $\omega$B97M-V/def2-TZVP (black), def2-TZVPD for the \tcDzN\ separated dimers
(open squares), the fitted coupling (blue), the energy-trained head (orange) and the hand-set coupling (grey, dashed,
drawn against the closest contact instead of its soft minimum); values below $10^{-3}$~meV are drawn at $10^{-3}$~meV.
\textbf{c},~Fitted coupling against $\omega$B97M-V for the held-out test dimers (holes, blue; electrons, purple) and the
EC pairs from the clusters (open diamonds); lines, $y=x$ and factors of three. \textbf{d},~Thiophene dimer of
Supplementary Note~14 at 3.5~\AA, molecule B rotated about the stacking axis: $\omega$B97M-V (points) against the
fitted coupling and the phaseless and distance-only forms fitted to the same labels (none fitted to these stacks).
\textbf{e},~HAB11 references against the fitted coupling, the extended-H\"uckel overlap with one scale and the overlap
with STO-3G orbitals and trained exponents (the distance-only form gives \tcDistHabRmse~meV, mostly below the axis);
line, $y=x$. \textbf{f},~EC clusters: hole weight on the second molecule with the integer-charge states of
MACE-POLAR-1 (solid) and AIMNet2-NSE (dashed) as diabatic states, coupled by the hand-set (grey) or fitted (blue)
coupling, against the spin on the second molecule in $\omega$B97M-V (black). \textbf{g},~Couplings of the \tcDzN\
separated training dimers relative to def2-TZVPD (medians), at the data-set geometry and rigidly separated: the
def2-TZVP labels, the fitted coupling and other forms fitted to the same labels. \textbf{h},~Spearman $\rho$ between one
scale times the overlap of the two monomer HOMOs and the hole couplings, for extended H\"uckel (EHT), its
charge-self-consistent version (SC-EHT) at four Hubbard scales $u$, HF and $\omega$B97M-V in STO-3G and def2-SVP, and the
def2-TZVP orbitals of the labels; the scale is the median $t/S$ over the training geometries; shading, the orbitals
used. \textbf{i},~Choice of $u$ without couplings: the HOMO's Mulliken share on N, O, F and S in the training monomers
against $\omega$B97M-V/def2-SVP (median share and mean absolute error); $u=0$ is extended H\"uckel; shading, the value
used.}
\label{fig:tcoupling}
\end{figure}

\begin{figure}[!htbp]
\centering
\includegraphics[width=0.52\textwidth]{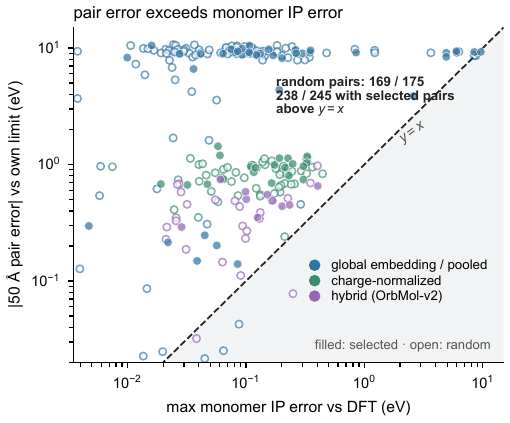}
\caption{\textbf{Pair errors exceed monomer IP errors} (Supplementary Note~5). Larger monomer IP error (versus
$\omega$B97M-V) against the absolute 50~\AA\ pair size-consistency error ($Q=+1$, versus each model's own
integer-charge limit) for the seven spin-aware models: \pairN\ selected pairs (filled; the eight with the smallest
MACE-POLAR-1 IP differences and two controls; Supplementary Table~12) and \randN\ random pairs (open; Supplementary
Table~17); dashed, $y=x$. \randAbove\ of \randTot\ random model--pair combinations, and \pairAbove\ of \pairTot\
selected ones, lie above it.}
\label{fig:pairs}
\end{figure}

\begin{figure}[!htbp]
\centering
\includegraphics[width=0.52\textwidth]{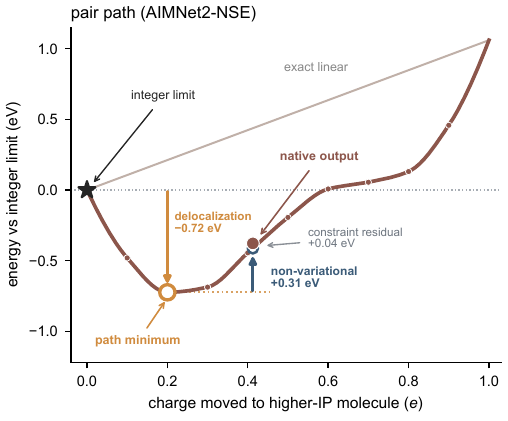}
\caption{\textbf{Constrained pair path} (Supplementary Note~2, Table~13). AIMNet2-NSE for the pair of QM9~30753 and 12511
($\Delta I=1.06$~eV; MACE-POLAR-1 in Supplementary Fig.~3c), relative to the integer-charge limit (star): thin line,
exact linear limit between integers; open orange circle, path minimum; small open blue circle, native charges evaluated on the scan; filled circle, native output; arrows, delocalization error ($-0.72$~eV, orange), non-variational error
($+0.31$~eV, slate blue) and constraint residual ($+0.04$~eV, grey).}
\label{fig:pairpath}
\end{figure}

\begin{figure}[!htbp]
\centering
\includegraphics[width=0.48\textwidth]{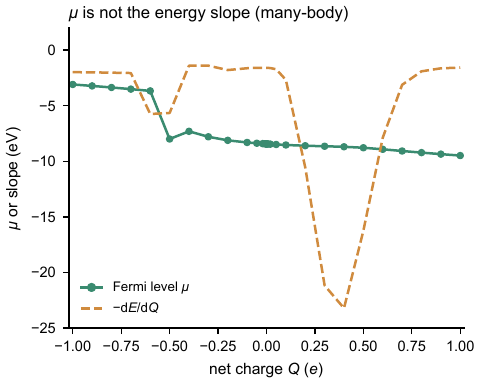}
\caption{\textbf{The Fermi level is not the energy slope} (many-body MACE-SCF model, neutral-vacancy cell of main-text
Fig.~4b; Supplementary Note~4). Fermi level of the fixed-$Q$ solution (green) against $-\mathrm dE/\mathrm dQ$ of its
own energy (orange, dashed); the two coincide in equilibrium wherever $E(Q)$ is differentiable.}
\label{fig:fermislope}
\end{figure}

%% file: jctc_numbers.tex
\newcommand{\nPairs}{\ensuremath{300}}

\newcommand{\nScan}{\ensuremath{47}}

\newcommand{\gridReplSixtyFour}{\ensuremath{-4.54}}

\newcommand{\aimReplSixtyFour}{\ensuremath{-4.44}}

\newcommand{\dftMaxAbsStwo}{\ensuremath{2.8}}

\newcommand{\polarSumG}{\ensuremath{10.3}}

\newcommand{\polarSumTot}{\ensuremath{-9.6}}

\newcommand{\polarKappaPct}{\ensuremath{7}}

\newcommand{\aimSumG}{\ensuremath{11.0}}

\newcommand{\aimSumTot}{\ensuremath{-10.4}}

\newcommand{\aimKappaPct}{\ensuremath{5}}

\newcommand{\forceNpairs}{\ensuremath{12}}

\newcommand{\moreDpaReplSixtyFour}{\ensuremath{+539}}

%% file: nc_numbers_nc.tex
\newcommand{\ctlNtrain}{\ensuremath{44{,}784}}
\newcommand{\ctlEpochs}{\ensuremath{40}}

\newcommand{\ctlNaug}{\ensuremath{10{,}000}}

\newcommand{\ipGapMax}{\ensuremath{3.8}}

\newcommand{\nScanMol}{\ensuremath{82}}
\newcommand{\nHolders}{\ensuremath{41}}

\newcommand{\dmPolarResHi}{\ensuremath{0.09}}

\newcommand{\dmAimResHi}{\ensuremath{0.28}}

\newcommand{\cutMeanJump}{\ensuremath{1.8}}
\newcommand{\cutPairJumpMin}{\ensuremath{1.4}}
\newcommand{\cutPairJumpMax}{\ensuremath{2.1}}

\newcommand{\pathNpairs}{\ensuremath{6}}

\newcommand{\dftClNmax}{\ensuremath{64}}
\newcommand{\dftClIPzero}{\ensuremath{8.59}}
\newcommand{\dftClIPmax}{\ensuremath{7.61}}

\newcommand{\clAgreeMax}{\ensuremath{0.22}}

\newcommand{\clPolarHoleTwoFiftySix}{\ensuremath{0.10}}

\newcommand{\disRadMax}{\ensuremath{4.9}}

\newcommand{\omolMinIP}{\ensuremath{-0.49}}
\newcommand{\dispMargin}{\ensuremath{4.2}}

\newcommand{\clPolarConQMax}{\ensuremath{0.87}}

\newcommand{\resCopyMeanMeV}{\ensuremath{1}}

\newcommand{\resSpreadMeanMeV}{\ensuremath{23}}

\newcommand{\resBothMeanMeV}{\ensuremath{33}}

\newcommand{\figOneBcMin}{\ensuremath{+9.3}}
\newcommand{\figOneBcMax}{\ensuremath{+9.5}}

\newcommand{\figOneHy}{\ensuremath{-0.3}}

\newcommand{\umaCopiesSixtyFour}{\ensuremath{+536}}

\newcommand{\accN}{\ensuremath{24}}

\newcommand{\accRatioMax}{\ensuremath{0.84}}
\newcommand{\qmRatioMin}{\ensuremath{0.59}}

\newcommand{\sioHullN}{\ensuremath{34}}
\newcommand{\sioHullTot}{\ensuremath{58}}
\newcommand{\sioHullMax}{\ensuremath{3.2}}

\newcommand{\sioBgC}{\ensuremath{1.4}}

\newcommand{\compPolar}{\ensuremath{-0.7}}
\newcommand{\compAim}{\ensuremath{-0.8}}
\newcommand{\selPricePolar}{\ensuremath{-0.69}}

\newcommand{\selPriceAim}{\ensuremath{-0.92}}
\newcommand{\selChoiceAim}{\ensuremath{+0.11}}
\newcommand{\selChoiceAimMax}{\ensuremath{0.62}}

\newcommand{\fracIPdevMax}{\ensuremath{0.4}}

\newcommand{\demoMu}{\ensuremath{-8.2}}
\newcommand{\demoQret}{\ensuremath{-0.18}}
\newcommand{\demoQpref}{\ensuremath{+0.20}}
\newcommand{\demoDOm}{\ensuremath{2.2}}

\newcommand{\randN}{\ensuremath{25}}

\newcommand{\randAbove}{\ensuremath{169}}
\newcommand{\randTot}{\ensuremath{175}}

\newcommand{\selAboveTwoPolar}{\ensuremath{15}}

\newcommand{\selAboveTwoAim}{\ensuremath{23}}

\newcommand{\fracHalfCatMin}{\ensuremath{0.37}}
\newcommand{\fracHalfCatMax}{\ensuremath{0.84}}

\newcommand{\accCopyN}{\ensuremath{24}}

\newcommand{\redoxPolarMed}{\ensuremath{0.29}}
\newcommand{\redoxPolarWrong}{\ensuremath{31}}
\newcommand{\redoxPolarBig}{\ensuremath{0.18}}
\newcommand{\redoxAimMed}{\ensuremath{0.44}}
\newcommand{\redoxAimWrong}{\ensuremath{47}}
\newcommand{\redoxAimBig}{\ensuremath{0.36}}

\newcommand{\gapPolarGone}{\ensuremath{8.55}}
\newcommand{\gapPolarSixtyFour}{\ensuremath{1.11}}
\newcommand{\gapPolarPct}{\ensuremath{13.4}}
\newcommand{\gapAimGone}{\ensuremath{8.37}}
\newcommand{\gapAimSixtyFour}{\ensuremath{0.69}}
\newcommand{\gapAimPct}{\ensuremath{8.9}}

\newcommand{\hetMol}{\ensuremath{82}}

\newcommand{\spinRadN}{\ensuremath{25}}

\newcommand{\spinLinNword}{\ensuremath{\mbox{six}}}

\newcommand{\spinLinDevPct}{\ensuremath{1.2}}
\newcommand{\spinErrMax}{\ensuremath{83}}

\newcommand{\mechDftCl}{\ensuremath{-0.97}}
\newcommand{\mechDftPw}{\ensuremath{-1.08}}

\newcommand{\mechNdimer}{\ensuremath{112}}

\newcommand{\mechPolarQw}{\ensuremath{0.42}}

\newcommand{\mechClAgree}{\ensuremath{0.27}}

\newcommand{\mechOthPwMin}{\ensuremath{-2.07}}
\newcommand{\mechOthPwMax}{\ensuremath{+6.99}}
\newcommand{\ecDftNmax}{\ensuremath{32}}
\newcommand{\ecDftIPone}{\ensuremath{11.14}}
\newcommand{\ecDftIPmax}{\ensuremath{9.53}}
\newcommand{\ecAgreeMax}{\ensuremath{0.48}}
\newcommand{\ecAimEight}{\ensuremath{3.4}}
\newcommand{\ecDftSpinMin}{\ensuremath{0.938}}
\newcommand{\ecPolarSiteUpTo}{\ensuremath{16}}

\newcommand{\ecPolarErrMax}{\ensuremath{0.65}}

\newcommand{\ecBigMin}{\ensuremath{6.0}}
\newcommand{\ecBigMax}{\ensuremath{12.5}}

\newcommand{\ecSixtyDft}{\ensuremath{9.66}}

\newcommand{\ecSixtyMissMin}{\ensuremath{0.9}}
\newcommand{\ecSixtyMissMax}{\ensuremath{3.6}}

\newcommand{\ecPartPolarErrAll}{\ensuremath{1.19}}

\newcommand{\ecPartAimErrAll}{\ensuremath{0.45}}

\newcommand{\clDftBigShift}{\ensuremath{0.26}}
\newcommand{\clDftBigSpin}{\ensuremath{0.99}}

\newcommand{\clModelErrTwoFiveSixMax}{\ensuremath{2.3}}

\newcommand{\ecSiteBaseAbove}{\ensuremath{0.17}}

\newcommand{\preOmolBad}{\ensuremath{8}}

\newcommand{\preDpaBad}{\ensuremath{9}}

\newcommand{\preOrbBad}{\ensuremath{6}}

\newcommand{\preUmaBad}{\ensuremath{2}}

\newcommand{\basisOffMin}{\ensuremath{0.04}}
\newcommand{\basisOffMax}{\ensuremath{0.16}}
\newcommand{\xcodeClMaxMeV}{\ensuremath{0.6}}

\newcommand{\trapPolarQone}{\ensuremath{0.66}}

\newcommand{\trapPolarErrMax}{\ensuremath{-2.5}}
\newcommand{\trapBcPerHost}{\ensuremath{7.1}}

\newcommand{\daPairs}{\ensuremath{276}}
\newcommand{\daPolarQmax}{\ensuremath{0.43}}

\newcommand{\daAimQmax}{\ensuremath{0.53}}

\newcommand{\trapAimQone}{\ensuremath{0.57}}
\newcommand{\trapAimQlast}{\ensuremath{0.01}}
\newcommand{\trapAimErrMax}{\ensuremath{-2.2}}
\newcommand{\trapPolarQlast}{\ensuremath{-0.03}}
\newcommand{\trapPolarNlast}{\ensuremath{32}}

\newcommand{\trapPartMaxMeV}{\ensuremath{27}}

\newcommand{\bndIonPairPolarMax}{\ensuremath{0.011}}

\newcommand{\bndIonBigPolarMax}{\ensuremath{0.126}}

\newcommand{\hesPolarTwoHundred}{\ensuremath{0.66}}

\newcommand{\hesAimMax}{\ensuremath{1.27}}

\newcommand{\diabSixteenMin}{\ensuremath{1.0}}
\newcommand{\diabSixteenMax}{\ensuremath{2.3}}

\newcommand{\diabGapPct}{\ensuremath{99.8}}
\newcommand{\diabJumpMax}{\ensuremath{7.3\times10^{-6}}}

\newcommand{\tcNtrain}{\ensuremath{240}}

\newcommand{\sioLevPbeWin}{\ensuremath{5.3}}

\newcommand{\sioLevIntPlusMax}{\ensuremath{0.1}}
\newcommand{\sioLevIntMinusMin}{\ensuremath{0.28}}
\newcommand{\sioLevIntMinusMax}{\ensuremath{0.64}}
\newcommand{\sioLevScfWinMin}{\ensuremath{2.5}}
\newcommand{\sioLevScfWinMax}{\ensuremath{3.3}}

\newcommand{\sioLevWinN}{\ensuremath{16}}

\newcommand{\sioLevEpAbove}{\ensuremath{1.1}}
\newcommand{\sioRlxEpQmin}{\ensuremath{+2.3}}
\newcommand{\sioRlxEpQmax}{\ensuremath{+3.0}}
\newcommand{\sioRlxEpAbove}{\ensuremath{2.1}}

\newcommand{\sioRlxWinMin}{\ensuremath{1.6}}
\newcommand{\sioRlxWinMax}{\ensuremath{2.6}}

\newcommand{\sioRlxFdMax}{\ensuremath{0.8}}

%% file: jctc_table_models.tex
\begin{table*}[t]
\centering
\footnotesize
\setlength{\tabcolsep}{3pt}
\caption{Size-consistency tests on public charge-aware potentials. Fragments 50~\AA\ apart (300 pairs; $N$-fragment systems: 47 parent pairs combining the lower-IP molecule $H$ with $N-1$ copies of itself or of its higher-IP partner, fragments $\geq 50$~\AA\ apart on a grid). Errors are relative to each model's own integer-charge (or integer-spin) dissociation limit. $S_2=E(A\sqcup B;\pm1)-\min[E(A;q_A)+E(B;q_B)]$ over integer charge assignments (signed; exact 0); $S_1=E(A\sqcup B;0)-E(A;0)-E(B;0)$, the neutral non-additivity (exact 0); $H$, the lower-IP molecule of a pair. Medians with 10th--90th percentiles in brackets.}
\label{tab:models}
\begin{tabular}{lccc}
\toprule
 & MACE-OMOL-0 & MACE-POLAR-1 & AIMNet2-NSE \\
conditioning & global embedding $(Q,M)$ & spin-channel Fukui norm. & spin-channel charge norm. \\
\midrule
$S_2$, $Q=+1$ (eV) & $+9.35\;[+8.57, +10.13]$ & $-0.75\;[-1.08, -0.42]$ & $-0.77\;[-1.12, -0.40]$ \\
$S_2$, $Q=-1$ (eV) & $+1.28\;[+1.01, +1.44]$ & $-0.62\;[-0.91, -0.42]$ & $-0.76\;[-1.16, -0.44]$ \\
$S_2<0$ (cation, anion) & 0/300, 4/300 & 300/300, 300/300 & 300/300, 300/300 \\
$+1$ on lower-IP fragment ($e$) & -- & $0.71\;[0.50, 0.85]$ & $0.56\;[0.48, 0.67]$ \\
$|S_1|$, neutral (meV) & $<0.01$ & $1.87$ & $6.43$ \\
error, 64 copies (eV) & $+575$ & $-4.54$ & $-4.44$ \\
error, $H$ + 63 spectators (eV) & $+562$ & $-3.95$ & $-4.06$ \\
triplet error, $Q=0$, $M=3$ (eV) & $+5.50$ & $-0.31$ & $-0.29$ \\
\bottomrule
\end{tabular}
\end{table*}

%% file: jctc_table_more.tex
\begin{table*}[t]
\centering
\footnotesize
\setlength{\tabcolsep}{2.6pt}
\caption{Size-consistency tests on further public charge-aware potentials (medians over the same pairs and $N$-fragment systems as in Supplementary Table~\ref{tab:models}; AceFF models take no spin input). Errors are relative to each model's own integer-charge limit; ``norm.\ charges'': atomic charges normalized to $Q$, with their Coulomb energy. Energies in eV. $^a$Energy read out from node features averaged over the whole system, which is additive for identical copies but not for unlike fragments. $^b$Mixture of linear experts (MoLE) whose coefficients depend on the elemental composition of the whole system (uma-s-1p2p1, OMol task): additive for fragments of the same composition, not for unlike ones. $^\dagger$Outside the scope of spin-independent models, because the ions of these tests are odd-electron doublets; shown for completeness and not used for conclusions (closed-shell tests of the AceFF models in Supplementary Table~\ref{tab:real}).}
\label{tab:more}
\begin{tabular}{llccccccc}
\toprule
model & conditioning & $S_2$, $+1$ & $S_2$, $-1$ & $|S_1|$ (meV) & 64 copies & $H$ + 63 & triplet & class \\
\midrule
OrbMol & $(Q,M)$ embedding & $+9.30$ & $+1.24$ & $3.58$ & $+541$ & $+595$ & $+5.18$ & embedding$^a$ \\
OrbMol-v2 & embedding${}+{}$norm.\ charges & $-0.34$ & $-0.39$ & $1.20$ & $+24.8$ & $+36.3$ & $+5.43$ & hybrid \\
AceFF-1.0 & $Q$ input & $-3.30$$^\dagger$ & $+0.67$$^\dagger$ & $0.01$ & $-251$$^\dagger$ & $-229$$^\dagger$ & n/a & embedding \\
AceFF-2.0 & norm.\ charges & $-1.60$$^\dagger$ & $-1.47$$^\dagger$ & $183$ & $-4.3$$^\dagger$ & $-3.3$$^\dagger$ & n/a & charge-norm. \\
DPA4-Plus & FiLM on $(Q,M)$ & $+9.48$ & $+1.28$ & $0.00$ & $+539$ & $+592$ & $+5.36$ & embedding \\
UMA & $(Q,M)$ embedding, MoLE & $+0.55$ & $+0.93$ & $3.81$ & $+536$ & $+602$ & $+0.73$ & embedding$^b$ \\
\bottomrule
\end{tabular}
\end{table*}

%% file: nc_table_routes.tex
\begin{table}[htbp]
\centering
\scriptsize
\setlength{\tabcolsep}{3pt}
\caption{Controlled backbone: eleven conditioning schemes trained with the same data and budget (GFN2-xTB, $Q=-1,0,+1$; means over three seeds, whose standard deviations are at most \ctlSeedMaeRel\% of the mean for MAE and \ctlSeedSixteenRel\% for $N=16$; per-seed values in the deposited data). MAE: energy error of charged test molecules (meV/atom). IP MAE: vertical ionization-energy MAE on test molecules (eV). $|S_1|$, $|S_2|$: mean absolute neutral non-additivity and charged size-consistency errors of test pairs 50~\AA\ apart. $N=2$, $N=16$: median $|$error$|$ of one molecule with $N-1$ neutral spectators sharing a $+1$ charge, relative to the model's own integer-charge limit (eV). $\Delta I_c$: median localization threshold from constrained-charge scans of the trained model (for per-group integer charges, of the continuous response within a group, which these models never use across groups). Augmented: trained with 10{,}000 additional pairs labelled by equation~(1).}
\label{tab:routes}
\resizebox{\textwidth}{!}{\begin{tabular}{llccccccc|ccc}
\toprule
 & & & & & & & & & \multicolumn{3}{c}{augmented} \\
scheme & family & MAE & IP MAE & $|S_1|$ (meV) & $|S_2|$ (eV) & $N=2$ & $N=16$ & $\Delta I_c$ (eV) & MAE & $N=2$ & $N=16$ \\
\midrule
input addition & global embedding & 16.8 & 0.40 & 0.0 & 7.72 & 13.39 & 199.3 & -- & 56.6 & 12.16 & 180.6 \\
addition at every layer & global embedding & 17.0 & 0.41 & 0.0 & 7.72 & 13.39 & 199.9 & -- & -- & -- & -- \\
FiLM & global embedding & 16.0 & 0.40 & 0.0 & 7.69 & 13.35 & 199.0 & -- & -- & -- & -- \\
global token & global pooling/routing & 9.3 & 0.17 & 71.1 & 1.39 & 0.68 & 161.9 & -- & 9.3 & 0.41 & 127.5 \\
MoLE (composition-routed) & global pooling/routing & 13.1 & 0.27 & 78.5 & 2.42 & 0.99 & 188.9 & -- & 15.7 & 0.44 & 175.4 \\
label $Q/n_\mathrm{atoms}$ & per-atom charge & 8.2 & 0.13 & 0.0 & 0.78 & 0.81 & 3.0 & -- & -- & -- & -- \\
normalization (no Coulomb) & charge-normalized & 11.8 & 0.25 & 43.9 & 1.72 & 1.45 & 3.6 & 7.6 & 12.4 & 1.19 & 3.9 \\
normalization + Coulomb & charge-normalized & 10.3 & 0.25 & 46.4 & 1.87 & 1.99 & 4.1 & 9.9 & 11.2 & 1.64 & 4.0 \\
charge equilibration & charge-normalized (var.) & 8.8 & 0.18 & 52.1 & 2.09 & 2.35 & 4.5 & 10.9 & 11.6 & 2.24 & 4.3 \\
per-group charges on input addition & per-group integer charges & 17.3 & 0.42 & 0.0 & 0.00 & 0.00 & 0.0 & -- & -- & -- & -- \\
per-group charges on normalization + Coulomb & per-group integer charges & 10.1 & 0.25 & 0.0 & 0.00 & 0.00 & 0.0 & 9.9 & -- & -- & -- \\
\bottomrule
\end{tabular}}
\end{table}

%% file: jctc_table_mechanism.tex
\begin{table}[t]
\centering
\small
\caption{Mechanism of the charge-normalization error from constrained-charge scans (47 pairs: 94 molecular instances, 82 distinct molecules) in MACE-POLAR-1 and AIMNet2-NSE. Medians; curvatures $c$ from $D(q)\approx -c\,q(1-q)$ with $q$ in units of $e$; initial-slope errors are $D_+'(0^+)=E'(0^+)-I$ (cation) and $D_-'(0^+)=A-E'(0^-)$ (anion), with $E'$ the derivative of the energy with respect to the charge, from dense scans near $q=0$. For AIMNet2-NSE, `electrostatic' is the Coulomb term of the predicted charges and `learned' the rest of the energy. Two fragments: pair curvature $c$ of the constrained pair scan, its Pearson correlation across pairs with $c_A+c_B-k_\mathrm{e}/R$ of the isolated molecules, and the share of $c$ from the electrostatic term; $S_2$ and its equation~(5) terms (IP-mismatch cost $P$, fractional-charge error $B$, Coulomb energy $E_\mathrm{C}$, remainder $r$) are medians of each quantity and need not add. Variational charges: the minimum of a cubic interpolation of the constrained scan, with its $S_2$ (Supplementary Table~\ref{tab:fourenergy} uses the sampled minimum, hence slightly smaller magnitudes), the correlation of native and variational charges across pairs, and the slope of the scan energy at the native charges, which is zero if the native charges are variational.}
\label{tab:mechanism}
\begin{tabular}{lcccc}
\toprule
 & \multicolumn{2}{c}{MACE-POLAR-1} & \multicolumn{2}{c}{AIMNet2-NSE} \\
\cmidrule(lr){2-3}\cmidrule(lr){4-5}
 & cation & anion & cation & anion \\
\midrule
\multicolumn{5}{l}{\emph{single molecule, fractional charge}} \\
curvature $c$, total (eV) & $2.54$ & $2.21$ & $2.72$ & $2.87$ \\
\quad electrostatic term (eV) & $2.35$ & $1.67$ & $2.68$ & $2.63$ \\
\quad learned electron term (eV) & $+0.12$ & $+0.40$ & $0.00$ & $+0.18$ \\
initial-slope error $D_\pm'(0^+)$ (eV/$e$) & $-5.0$ & $-4.6$ & $-4.9$ & $-5.4$ \\
\quad electrostatic term (eV/$e$) & $-2.2$ & $-1.7$ & $-2.4$ & $-2.6$ \\
\quad learned electron term (eV/$e$) & $-2.8$ & $-2.8$ & $-2.5$ & $-2.8$ \\
\multicolumn{5}{l}{\emph{two fragments, 50 \AA}} \\
pair curvature $c$ (eV) & $4.61$ & $4.17$ & $5.13$ & $5.47$ \\
\quad corr.\ with $c_A+c_B-k_\mathrm{e}/R$ & $0.999$ & $0.996$ & $1.000$ & $1.000$ \\
\quad electrostatic share (\%) & $97$ & $79$ & $98$ & $92$ \\
$S_2$ of the model (eV) & $-0.68$ & $-0.66$ & $-0.71$ & $-0.79$ \\
\quad IP-mismatch cost $P$ (eV) & $+0.23$ & $+0.13$ & $+0.39$ & $+0.33$ \\
\quad fractional-charge error $B$ (eV) & $-0.92$ & $-0.91$ & $-1.26$ & $-1.29$ \\
\quad Coulomb $E_\mathrm{C}$ (eV) & $+0.05$ & $+0.06$ & $+0.06$ & $+0.06$ \\
\quad remainder $r$ (eV) & $+0.01$ & $+0.03$ & $+0.04$ & $+0.06$ \\
$S_2$ with variational charges (eV) & $-0.70$ & $-0.76$ & $-0.94$ & $-1.06$ \\
corr.\ native vs variational charges & $0.76$ & $0.13$ & $0.54$ & $0.45$ \\
$|\mathrm{d}E/\mathrm{d}q|$ at native charges (eV/$e$) & $0.66$ & $0.69$ & $1.12$ & $1.15$ \\
\bottomrule
\end{tabular}
\end{table}

%% file: nc_table_real.tex
MACE-OMOL-0 & -1.19 & -1.19 & -1.19 & -1.79 & -1.79 & 7.95 & 6.99 (128) \\
OrbMol & +5.12 & +4.57 & +5.72 & -1.66 & -1.75 & 7.92 & -0.29 (512) \\
DPA4-Plus & -0.39 & -0.39 & -0.39 & -1.19 & -1.19 & 7.89 & 8.13 (128) \\
UMA & +18.39 & +69.43 & +144.49 & +1.90 & +4.12 & 7.80 & 8.52 (512) \\
AceFF-1.0$^\dagger$ & +0.23 & +0.23 & +0.23 & -0.68 & -0.68 & -3.78$^\ddagger$ & -85.36 (512)$^\ddagger$ \\
MACE-POLAR-1 & -0.08 & -0.08 & -0.27 & -0.09 & +0.01 & 7.88 & 8.69 (256) \\
AIMNet2-NSE & -0.34 & -0.45 & -- & -0.20 & -0.60 & 7.19 & 5.35 (512) \\
AceFF-2.0$^\dagger$ & -0.25 & -1.89 & +6.06 & +1.00 & -1.74 & 4.77$^\ddagger$ & 3.64 (512)$^\ddagger$ \\
OrbMol-v2 & -0.31 & -0.31 & -0.33 & -0.71 & -0.68 & 7.83 & 9.58 (512) \\
\bottomrule

%% file: nc_table_real2.tex
MACE-OMOL-0 & +2.34 & +0.13 & +1.96 & +0.41 & +0.05 & -1.38 & 271 & -8.7 \\
OrbMol & +3.61 & +0.11 & +4.91 & +0.06 & -1.38 & -1.28 & 230 & -3.1 \\
DPA4-Plus & +4.01 & -0.64 & +2.34 & -0.27 & +0.06 & -1.86 & 246 & -8.1 \\
UMA & -0.13 & +1.73 & -0.48 & +7.10 & -0.81 & -1.34 & 0 & +14.6 \\
AceFF-1.0$^\dagger$ & 0.00$^\ddagger$ & 0.00$^\ddagger$ & 0.00$^\ddagger$ & 0.00$^\ddagger$ & +0.60$^\ddagger$ & +4.70$^\ddagger$ & 600 & -2.3$^\ddagger$ \\
MACE-POLAR-1 & -0.04 & -0.01 & +3.56 & 0.00 & +1.18 & -0.19 & 0 & +14.7 \\
AIMNet2-NSE & +4.11 & 0.00 & +4.73 & 0.00 & -- & -0.44 & 0 & +14.6 \\
AceFF-2.0$^\dagger$ & 0.00$^\ddagger$ & 0.00$^\ddagger$ & 0.00$^\ddagger$ & 0.00$^\ddagger$ & +4.04$^\ddagger$ & -1.51$^\ddagger$ & 0 & +15.4$^\ddagger$ \\
OrbMol-v2 & +4.02 & -0.23 & +4.28 & -0.07 & +1.80 & -0.29 & 0 & +14.5 \\
\bottomrule

%% file: nc_table_labels.tex
MACE-OMOL-0 & 0.04 & 5.07 & 5.15 & -0.02 & +0.01 & +0.01 \\
OrbMol & 6.06 & 5.25 & 6.34 & +0.15 & +0.18 & +0.25 \\
DPA4-Plus & 0.01 & 4.96 & 4.89 & -0.01 & -0.01 & 0.00 \\
UMA & 8.53 & 7.19 & 5.70 & +2.64 & +2.89 & +0.43 \\
AceFF-1.0$^\dagger$ & 0.00 & -0.66 & -0.64 & 0.00 & -0.66 & -0.64 \\
MACE-POLAR-1 & 12.59 & 10.88 & 13.87 & +14.64 & +12.34 & +14.42 \\
AIMNet2-NSE & 12.65 & 11.01 & 13.75 & +12.73 & +11.75 & +13.90 \\
AceFF-2.0$^\dagger$ & 11.55 & 11.02 & 10.71 & +11.55 & +11.02 & +10.71 \\
OrbMol-v2 & 13.09 & 11.92 & 13.88 & +11.63 & +11.94 & +11.43 \\
\bottomrule

%% file: nc_table_cluster.tex
32 & 7.88 & -- & 0.74 & -- & 7.19 & -- & 0.16 & 0.26 & -- \\
64 & 7.83 & 8.30 & 0.58 & 0.80 & 6.61 & 7.17 & 0.09 & 0.18 & 0.22 \\
128 & 8.47 & 9.02 & 0.37 & 0.82 & 6.36 & 6.21 & 0.05 & 0.14 & 0.28 \\
256 & 8.69 & 9.61 & 0.10 & 0.87 & 5.64 & 4.56 & 0.03 & 0.11 & 0.28 \\
512 & -- & -- & -- & -- & 5.35 & 3.19 & 0.02 & 0.12 & 0.28 \\
\bottomrule

%% file: nc_table_singlet.tex
MACE-OMOL-0 & +1.17 & +2.34 & +2.34 & +0.98 & +1.96 & +1.96 \\
OrbMol & +1.83 & +3.67 & +3.61 & +2.44 & +4.88 & +4.91 \\
DPA4-Plus & +2.00 & +4.01 & +4.01 & +1.17 & +2.34 & +2.34 \\
UMA & -0.06 & -0.12 & -0.13 & -0.22 & -0.44 & -0.48 \\
MACE-POLAR-1 & -0.02 & -0.04 & -0.04 & +1.77 & +3.55 & +3.56 \\
AIMNet2-NSE & +2.05 & +4.11 & +4.11 & +2.37 & +4.73 & +4.73 \\
OrbMol-v2 & +2.01 & +4.01 & +4.02 & +2.16 & +4.32 & +4.28 \\
\bottomrule

%% file: nc_table_acceptors.tex
TCNE & 11.38 & 2.85 & 6.9 & 6.3 & 11.62 & 3.28 & 7.5 & 6.7 & 11.61 & 3.22 & $-$0.13 & $-$0.30 \\
TCNQ & 9.26 & 3.26 & 5.7 & 5.0 & 9.40 & 3.32 & 5.4 & 6.4 & 9.36 & 3.43 & $-$0.61 & $-$0.61 \\
F$_4$-TCNQ & 9.72 & 3.70 & 5.7 & 4.9 & 9.68 & 4.07 & 5.5 & 6.8 & 9.71 & 3.93 & $-$0.57 & $-$0.60 \\
p-benzoquinone & 10.20 & 1.44 & 6.9 & 5.4 & 10.14 & 1.77 & 7.0 & 6.9 & 10.54 & 1.74 & $+$0.26 & $-$0.22 \\
chloranil & 9.99 & 2.41 & 6.2 & 5.1 & 10.04 & 2.61 & 6.0 & 6.1 & 10.16 & 2.75 & $-$0.33 & $-$0.64 \\
fluoranil & 10.82 & 2.33 & 6.8 & 5.8 & 10.96 & 2.60 & 7.1 & 6.8 & 11.08 & 2.67 & $-$0.14 & $-$0.18 \\
DDQ & 10.43 & 3.20 & 5.7 & 5.1 & 10.82 & 3.45 & 6.4 & 5.5 & 10.79 & 3.58 & $-$0.40 & $-$0.59 \\
1,4-naphthoquinone & 9.68 & 1.37 & 6.6 & 5.1 & 9.50 & 1.52 & 6.6 & 6.2 & 9.70 & 1.58 & $-$0.57 & $-$0.48 \\
anthraquinone & 9.39 & 1.32 & 6.4 & 4.4 & 9.16 & 1.33 & 6.6 & 5.9 & 9.65 & 1.37 & $-$0.41 & $-$0.63 \\
maleic anhydride & 11.44 & 1.06 & 8.0 & 6.7 & 11.34 & 1.15 & 8.2 & 8.3 & 11.52 & 1.24 & $+$0.48 & $-$0.03 \\
PMDA & 11.16 & 1.99 & 6.9 & 5.5 & 10.93 & 2.09 & 7.2 & 6.3 & 11.13 & 2.36 & $-$0.62 & $-$0.38 \\
tetracyanobenzene & 10.84 & 2.27 & 7.0 & 5.6 & 10.85 & 2.47 & 7.2 & 5.4 & 11.19 & 2.40 & $-$0.24 & $-$0.51 \\
phthalonitrile & 10.25 & 0.65 & 7.3 & 6.1 & 10.23 & 0.76 & 7.1 & 6.6 & 10.21 & 0.75 & $-$0.33 & $-$0.37 \\
terephthalonitrile & 10.26 & 0.81 & 7.2 & 5.9 & 10.15 & 1.04 & 7.0 & 7.0 & 10.16 & 0.93 & $-$0.32 & $-$0.34 \\
fumaronitrile & 11.18 & 1.06 & 8.2 & 6.7 & 11.13 & 1.22 & 8.7 & 8.2 & 11.05 & 1.15 & $+$0.10 & $-$0.06 \\
nitrobenzene & 10.03 & 0.53 & 7.3 & 5.8 & 10.05 & 0.66 & 7.6 & 6.8 & 10.14 & 0.84 & $-$0.29 & $-$0.32 \\
1,3-dinitrobenzene & 10.69 & 1.30 & 7.2 & 5.6 & 10.67 & 1.41 & 7.8 & 5.1 & 10.84 & 1.50 & $-$0.47 & $-$0.24 \\
1,4-dinitrobenzene & 10.67 & 1.53 & 6.9 & 5.7 & 10.68 & 1.71 & 7.9 & 5.5 & 10.69 & 1.94 & $-$0.51 & $-$0.26 \\
1,3,5-trinitrobenzene & 11.22 & 2.03 & 7.3 & 5.6 & 11.09 & 2.11 & 8.5 & 5.7 & 11.43 & 2.09 & $-$0.69 & $-$0.35 \\
benzophenone & 8.99 & 0.01 & 6.5 & 5.4 & 9.17 & 0.16 & 6.4 & 6.1 & 8.93 & 0.20 & $-$1.09 & $-$0.64 \\
azulene & 7.50 & 0.48 & 5.9 & 6.1 & 7.32 & 0.17 & 6.6 & 6.5 & 7.44 & 0.39 & $-$0.50 & $-$0.52 \\
anthracene & 7.26 & 0.22 & 5.8 & 5.4 & 7.16 & 0.46 & 5.1 & 6.0 & 7.06 & 0.56 & $-$0.49 & $-$0.52 \\
tetracene & 6.71 & 0.72 & 5.0 & 4.8 & 6.72 & 1.00 & 4.1 & 5.7 & 6.51 & 1.15 & $-$0.60 & $-$0.62 \\
pentacene & 6.29 & 1.12 & 4.4 & 4.3 & 6.53 & 1.35 & 3.1 & 5.2 & 6.13 & 1.56 & $-$0.67 & $-$0.69 \\
\bottomrule

%% file: nc_table_recheck.tex
H$_2$O (G2) & 0.04 & 0.01 & 8.53 & 12.59 & 12.65 & 13.09 \\
H$_2$O, O--H $+5\%$ & 0.04 & 0.01 & 9.94 & 12.39 & 12.44 & 12.87 \\
H$_2$O, O--H $-5\%$ & 0.04 & 0.01 & 12.71 & 12.80 & 12.85 & 13.32 \\
H$_2$O (MMFF) & 0.04 & 0.01 & 8.52 & 12.59 & 12.65 & 13.11 \\
(H$_2$O)$_2$ & 11.19 & 11.07 & 11.35 & 11.31 & 11.56 & 11.35 \\
NH$_3$ & 5.07 & 4.96 & 7.19 & 10.88 & 11.01 & 11.92 \\
CH$_4$ & 5.15 & 4.89 & 5.70 & 13.87 & 13.75 & 13.88 \\
HF & 0.01 & 0.01 & 16.54 & 13.06 & 16.01 & 13.93 \\
CH$_3$OH & 5.13 & 0.91 & 11.11 & 10.90 & 11.01 & 11.53 \\
C$_2$H$_6$ & 5.11 & 5.16 & 10.44 & 12.28 & 12.42 & 12.71 \\
C$_2$H$_5$OH & 5.06 & 0.71 & 10.71 & 10.62 & 10.61 & 10.97 \\
acetone & 9.54 & 0.78 & 9.65 & 9.70 & 9.81 & 9.73 \\
HCOOH & 6.11 & 5.39 & 11.52 & 11.52 & 11.49 & 12.05 \\
C$_6$H$_6$ & 9.11 & 9.18 & 9.27 & 9.27 & 9.35 & 9.24 \\
CO$_2$ & 8.01 & 0.18 & 13.84 & 13.57 & 13.84 & 14.36 \\
\bottomrule

%% file: nc_table_frac.tex
QM9 130838 & $\omega$B97M-V & 11.24 & 1.82 & $-$0.010 & $+$0.027 & 0.07 & 0.00 \\
 & MACE-POLAR-1 & 11.45 & 1.65 & $-$0.650 & $-$0.859 & 7.20 & 7.52 \\
 & AIMNet2-NSE & 11.52 & 1.66 & $-$0.600 & $-$0.768 & 7.50 & 7.95 \\
\addlinespace[2pt]
QM9 27212 & $\omega$B97M-V & 7.44 & $-$1.09 & $+$0.039 & $-$0.039 & 0.00 & 0.41 \\
 & MACE-POLAR-1 & 7.43 & $-$0.80 & $-$0.715 & $-$0.707 & 6.81 & 6.07 \\
 & AIMNet2-NSE & 7.56 & $-$1.09 & $-$0.699 & $-$0.717 & 7.50 & 7.73 \\
\addlinespace[2pt]
QM9 13755 & $\omega$B97M-V & 9.96 & $-$0.61 & $+$0.030 & $+$0.020 & 0.00 & 0.00 \\
 & MACE-POLAR-1 & 9.90 & $-$0.57 & $-$0.557 & $-$0.617 & 6.84 & 7.10 \\
 & AIMNet2-NSE & 9.97 & $-$0.79 & $-$0.693 & $-$0.489 & 7.27 & 7.73 \\
\addlinespace[2pt]
QM9 125877 & $\omega$B97M-V & 9.32 & $-$1.35 & $+$0.040 & $-$0.033 & 0.00 & 0.37 \\
 & MACE-POLAR-1 & 9.14 & $-$1.45 & $-$0.573 & $-$0.565 & 7.55 & 6.23 \\
 & AIMNet2-NSE & 9.14 & $-$2.02 & $-$0.557 & $-$0.592 & 7.36 & 7.88 \\
\addlinespace[2pt]
QM9 80459 & $\omega$B97M-V & 9.12 & $-$0.96 & $+$0.063 & $+$0.029 & 0.00 & 0.00 \\
 & MACE-POLAR-1 & 8.95 & $-$0.98 & $-$0.611 & $-$0.501 & 7.41 & 6.38 \\
 & AIMNet2-NSE & 9.10 & $-$1.13 & $-$0.488 & $-$0.544 & 6.87 & 7.99 \\
\addlinespace[2pt]
QM9 94040 & $\omega$B97M-V & 9.86 & $-$1.46 & $+$0.009 & $-$0.045 & 0.00 & 0.42 \\
 & MACE-POLAR-1 & 9.74 & $-$1.43 & $-$0.365 & $-$0.193 & 7.71 & 5.34 \\
 & AIMNet2-NSE & 9.97 & $-$2.51 & $-$0.561 & $-$0.458 & 8.04 & 7.18 \\
\addlinespace[2pt]
p-benzoquinone & $\omega$B97M-V & 10.54 & 1.74 & $-$0.032 & $+$0.028 & 0.23 & 0.00 \\
 & MACE-POLAR-1 & 10.20 & 1.44 & $-$0.395 & $-$0.456 & 6.90 & 5.40 \\
 & AIMNet2-NSE & 10.14 & 1.77 & $-$0.736 & $-$0.441 & 7.00 & 6.93 \\
\addlinespace[2pt]
TCNE & $\omega$B97M-V & 11.61 & 3.22 & $+$0.016 & $+$0.038 & 0.00 & 0.00 \\
 & MACE-POLAR-1 & 11.38 & 2.85 & $-$0.672 & $-$0.651 & 6.89 & 6.30 \\
 & AIMNet2-NSE & 11.62 & 3.28 & $-$0.837 & $-$0.423 & 7.45 & 6.74 \\
\bottomrule

%% file: nc_table_ipacc.tex
2820$^\ast$ & C$_{4}$H$_{4}$N$_{2}$O & 10.52 & 10.41 & 10.42 & 10.51 & 10.56 & 10.50 & 10.57 & 10.43 \\
3570$^\ast$ & C$_{5}$H$_{7}$NO & 9.22 & 9.15 & 9.39 & 9.15 & 9.22 & 9.45 & 9.47 & 9.07 \\
8716$^\ast$ & C$_{5}$H$_{12}$O$_{3}$ & 9.57 & \textbf{1.10} & \textbf{6.97} & \textbf{$-$0.05} & 9.57 & 9.52 & 9.55 & 9.51 \\
9723$^\ast$ & C$_{7}$H$_{10}$O & 9.45 & 9.10 & 9.49 & 9.37 & 9.43 & 9.46 & 9.46 & 9.49 \\
13755 & C$_{4}$H$_{6}$N$_{2}$O$_{2}$ & 9.96 & 9.88 & 9.90 & 10.04 & 9.98 & 9.90 & 9.97 & 9.90 \\
16470$^\ast$ & C$_{6}$H$_{9}$NO & 8.89 & 8.79 & 8.80 & 8.95 & 8.83 & 8.93 & 8.95 & 8.85 \\
27212$^\ast$ & C$_{6}$H$_{6}$N$_{2}$O & 7.44 & 7.43 & 7.45 & 7.42 & 7.43 & 7.43 & 7.56 & 7.44 \\
43758$^\ast$ & C$_{6}$H$_{8}$N$_{2}$O & 9.67 & 9.52 & 9.54 & 9.64 & 9.58 & 9.48 & 9.36 & 9.46 \\
45237$^\ast$ & C$_{7}$H$_{8}$O$_{2}$ & 9.17 & \textbf{4.25} & 9.25 & \textbf{3.17} & 9.17 & 9.20 & 9.28 & 9.09 \\
45285$^\ast$ & C$_{7}$H$_{9}$NO & 8.97 & 8.85 & 8.94 & 8.94 & 9.01 & 8.76 & 8.80 & 8.86 \\
51550$^\ast$ & C$_{7}$H$_{10}$O$_{2}$ & 9.90 & 9.63 & 9.56 & 9.74 & 9.82 & 9.57 & 9.84 & 9.74 \\
64374$^\ast$ & C$_{7}$H$_{12}$O$_{2}$ & 9.73 & 8.88 & 9.76 & 9.73 & 9.72 & 9.58 & 9.67 & 9.65 \\
68514$^\ast$ & C$_{6}$H$_{7}$NO$_{2}$ & 9.30 & 9.00 & 9.03 & 9.19 & 9.11 & 9.11 & 9.42 & 8.90 \\
68897$^\ast$ & C$_{7}$H$_{10}$O$_{2}$ & 8.89 & 8.93 & 8.89 & 8.93 & 8.89 & 8.89 & 8.80 & 8.86 \\
70158$^\ast$ & C$_{6}$H$_{9}$NO$_{2}$ & 8.92 & 8.97 & 8.81 & 8.91 & 8.87 & 8.90 & 8.96 & 8.88 \\
80459$^\ast$ & C$_{7}$H$_{11}$NO & 9.12 & 8.93 & 8.92 & 9.10 & 9.08 & 8.95 & 9.10 & 8.95 \\
94040 & C$_{9}$H$_{14}$ & 9.86 & 9.78 & 9.87 & 9.85 & 9.88 & 9.74 & 9.97 & 9.77 \\
99674$^\ast$ & C$_{7}$H$_{10}$O$_{2}$ & 9.47 & \textbf{8.41} & 9.53 & 9.39 & 9.46 & 9.45 & 9.70 & 9.59 \\
106901$^\ast$ & C$_{7}$H$_{10}$O$_{2}$ & 9.27 & 9.25 & 9.19 & 9.27 & 9.29 & 9.33 & 8.96 & 9.03 \\
124403$^\ast$ & C$_{6}$H$_{6}$N$_{2}$O & 10.52 & 10.45 & 10.49 & 10.51 & 10.55 & 10.46 & 10.55 & 10.41 \\
125877 & C$_{6}$H$_{9}$N$_{3}$ & 9.32 & 9.26 & 9.48 & 9.31 & 9.31 & 9.14 & 9.14 & 9.28 \\
130838 & C$_{2}$HN$_{5}$O$_{2}$ & 11.24 & 11.25 & 11.28 & 11.25 & 11.26 & 11.45 & 11.52 & 11.27 \\
133558$^\ast$ & C$_{5}$H$_{6}$F$_{3}$N & 9.08 & 9.10 & 8.95 & 9.10 & 9.05 & 9.19 & 9.41 & 9.07 \\
\midrule
median $|\Delta|$ &  &  & 0.09 & 0.08 & 0.02 & 0.02 & 0.06 & 0.11 & 0.08 \\
$|\Delta|>1$~eV &  &  & 3 & 1 & 2 & 0 & 0 & 0 & 0 \\
\bottomrule

%% file: nc_table_fourenergy.tex
pairs & 47 & 47 \\
native error, $E_\mathrm{nat}-E_\mathrm{ref}$ & $-$0.68 [$-$1.13, $-$0.30] & $-$0.71 [$-$1.14, $-$0.34] \\
\quad delocalization error, $E_\mathrm{pref}-E_\mathrm{ref}$ & $-$0.69 [$-$1.13, $-$0.33] & $-$0.92 [$-$1.18, $-$0.60] \\
\quad non-variational error, $E_\mathrm{path}(t_\mathrm{nat})-E_\mathrm{pref}$ & $+$0.03 [$+$0.01, $+$0.11] & $+$0.11 [$+$0.02, $+$0.27] \\
\quad constraint residual, $E_\mathrm{nat}-E_\mathrm{path}(t_\mathrm{nat})$ & $-$0.01 [$-$0.08, $+$0.04] & $+$0.04 [$-$0.03, $+$0.24] \\
median $|$constraint residual$|$ (meV) & 38 & 55 \\
$E_\mathrm{nat}-E_\mathrm{pref}$ & $+$0.02 [$-$0.02, $+$0.07] & $+$0.21 [$+$0.01, $+$0.39] \\
pairs with non-variational error $>|$constraint residual$|$ & 27 & 28 \\
pairs with non-variational error $>2\,|$constraint residual$|$ & 15 & 23 \\
\bottomrule

%% file: nc_table_region.tex
16 & 0.90 & 9.77 & $+$1.10 & 0.52 & 3.93 & $-$1.44 \\
32 & 0.87 & 9.61 & $+$0.95 & 0.28 & 3.19 & $-$2.38 \\
64 & 0.77 & 9.40 & $+$0.75 & 0.14 & 3.90 & $-$2.12 \\
128 & 0.62 & 9.23 & $+$0.63 & 0.07 & 4.82 & $-$1.76 \\
\midrule
native & 0.10 & 8.69 & -- & 0.02 & 5.35 & -- \\
\bottomrule

%% file: nc_table_far.tex
50 & $-$0.678 [$-$1.125, $-$0.303] & 1.27 & 10.24 & $-$0.712 [$-$1.143, $-$0.339] & 1.07 & 4.81 \\
100 & $-$0.715 [$-$1.170, $-$0.317] & 0.60 & 4.35 & $-$0.744 [$-$1.175, $-$0.358] & 0.30 & 1.33 \\
200 & $-$0.741 [$-$1.193, $-$0.324] & 0.26 & 1.97 & $-$0.761 [$-$1.191, $-$0.368] & 0.09 & 0.35 \\
\bottomrule

%% file: nc_table_random.tex
1 & 52802 & 20334 & 9.05 & 10.72 & & 14 & 104702 & 13024 & 9.29 & 9.24 \\
2 & 4779 & 45285 & 7.53 & 8.97$^\ast$ & & 15 & 104702 & 37528 & 9.29 & 8.91 \\
3 & 62807 & 74564 & 9.55 & 8.87 & & 16 & 12244 & 12320 & 9.69 & 9.30 \\
4 & 122113 & 50421 & 9.65 & 9.21 & & 17 & 18577 & 64795 & 9.27 & 10.04 \\
5 & 36380 & 122113 & 9.91 & 9.65 & & 18 & 44167 & 113205 & 10.29 & 9.15 \\
6 & 18480 & 30490 & 6.83 & 8.35 & & 19 & 71776 & 840 & 6.69 & 7.88 \\
7 & 2820 & 4556 & 10.52$^\ast$ & 8.12 & & 20 & 58711 & 52186 & 9.11 & 10.60 \\
8 & 25920 & 52802 & 8.01 & 9.05 & & 21 & 79441 & 2393 & 9.58 & 8.68 \\
9 & 106657 & 22560 & 9.38 & 8.99 & & 22 & 132669 & 32012 & 8.71 & 8.57 \\
10 & 130869 & 52149 & 10.52 & 9.57 & & 23 & 46153 & 29117 & 9.34 & 9.06 \\
11 & 22170 & 76274 & 8.40 & 9.75 & & 24 & 54687 & 33893 & 9.54 & 8.75 \\
12 & 67630 & 16470 & 8.31 & 8.89$^\ast$ & & 25 & 33893 & 49727 & 8.75 & 8.99 \\
13 & 70594 & 133558 & 9.34 & 9.08$^\ast$ & &  & & & &  \\
\bottomrule

%% file: nc_table_precheck.tex
ethylene carbonate (EC) & 11.09 & \textbf{$-$10.94} & \textbf{$-$11.08} & $-$0.92 & \textbf{$-$1.27} & $+$0.39 & $+$0.02 & $+$0.08 \\
propylene carbonate (PC) & 10.93 & \textbf{$-$10.83} & \textbf{$-$10.92} & \textbf{$-$4.46} & $-$0.13 & $+$0.11 & $+$0.13 & $+$0.09 \\
fluoroethylene carbonate (FEC) & 11.44 & \textbf{$-$11.25} & \textbf{$-$11.43} & $+$0.06 & \textbf{$-$2.10} & $+$0.15 & $+$0.01 & $+$0.11 \\
vinylene carbonate (VC) & 9.88 & $+$0.35 & $+$0.02 & $+$0.05 & $-$0.01 & $+$0.02 & $+$0.07 & $+$0.10 \\
dimethyl carbonate (DMC) & 11.02 & \textbf{$-$10.95} & \textbf{$-$11.02} & \textbf{$-$1.39} & $+$0.01 & $-$0.04 & $-$0.09 & $+$0.05 \\
ethyl methyl carbonate (EMC) & 10.90 & \textbf{$-$10.22} & \textbf{$-$10.89} & \textbf{$-$2.56} & $+$0.01 & $-$0.21 & $-$0.02 & $+$0.06 \\
diethyl carbonate (DEC) & 10.77 & \textbf{$-$6.84} & \textbf{$-$10.74} & \textbf{$-$3.09} & $+$0.01 & $-$0.18 & $+$0.02 & $+$0.08 \\
1,2-dimethoxyethane (DME) & 9.65 & \textbf{$-$9.71} & \textbf{$-$9.65} & \textbf{$-$8.21} & $+$0.03 & $+$0.36 & $+$0.01 & $+$0.09 \\
acetonitrile (ACN) & 12.20 & $-$0.09 & \textbf{$-$12.10} & $-$0.03 & $+$0.03 & $-$0.02 & $+$0.03 & $-$0.07 \\
sulfolane (SL) & 10.40 & \textbf{$-$10.58} & \textbf{$-$10.42} & \textbf{$-$7.32} & $+$0.01 & $+$0.17 & $+$0.21 & $+$0.02 \\
\midrule
phenol & 8.53 & $-$0.16 & $-$0.07 & $+$0.02 & $-$0.01 & $+$0.00 & $+$0.05 & $+$0.01 \\
benzene & 9.29 & $-$0.17 & $-$0.11 & $-$0.05 & $-$0.02 & $-$0.05 & $+$0.07 & $-$0.02 \\
\bottomrule

%% file: nc_table_coupling.tex
Hand-set (first prototype) & 0 & 99 & 1.50 & 36 & 82 & 3 & 233 & 0/6 & 200 & 0.49 & 209 & +0.41\\
Same form, fitted & 2 & 9.9 & 1.27 & 9.7 & 11 & 62 & 287 & 0/6 & 254 & 0.52 & 12 & +0.41\\
Phaseless EHT populations & 2 & 10 & 1.56 & 4 & 9.3 & 74 & 254 & 0/6 & 226 & 0.88 & 35 & -0.05\\
EHT overlap, STO-3G & 1 & 7.3 & 4.51 & $6\times10^{-6}$ & 12 & 26 & 82 & 6/6 & 91 & 0.97 & 37 & -0.09\\
\quad + exponent per element & 6 & 9.5 & 2.49 & 0.034 & 12 & 54 & 93 & 6/6 & 98 & 0.98 & 39 & -0.15\\
Slater--Koster on EHT orbitals & 16 & 6.6 & 0.88 & 6.8 & 12 & 51 & 53 & 6/6 & 80 & 0.89 & 46 & -0.07\\
EHT overlap, exact Slater & 1 & 7.2 & 2.06 & 0.021 & 12 & 39 & 68 & 6/6 & 72 & 0.98 & 34 & -0.15\\
\quad + exponent per element & 6 & 10.0 & 1.64 & 0.97 & 12 & 54 & 102 & 6/6 & 101 & 0.98 & 40 & -0.20\\
\quad + diffuse overlap & 3 & 7.5 & 1.13 & 2.7 & 12 & 52 & 82 & 6/6 & 73 & 0.97 & 33 & -0.12\\
\quad power of overlap & 2 & 7.0 & 1.72 & 0.26 & 12 & 59 & 50 & 4/6 & 58 & 0.98 & 33 & -0.15\\
\quad power of envelope & 2 & 7.1 & 1.76 & 0.15 & 12 & 55 & 25 & 6/6 & 43 & 0.98 & 34 & -0.17\\
SC-EHT overlap, exact Slater$^b$ & 1 & 7.7 & 2.36 & 0.014 & 12 & 35 & 75 & 6/6 & 76 & 0.98 & 9.9 & +0.79\\
\quad + exponent per element & 6 & 12 & 1.58 & 1.5 & 10 & 46 & 68 & 6/6 & 58 & 0.96 & 9.6 & +0.62\\
\quad + diffuse overlap & 3 & 7.8 & 1.24 & 2 & 12 & 45 & 86 & 6/6 & 75 & 0.97 & 9.8 & +0.57\\
\quad power of overlap & 2 & 7.5 & 1.73 & 0.82 & 11 & 67 & 96 & 3/6 & 94 & 0.99 & 7.4 & +0.79\\
\quad \textbf{power of envelope (used)} & 2 & 7.5 & 1.77 & 0.46 & 12 & 57 & 52 & 6/6 & 57 & 0.98 & 7.6 & +0.78\\
Neural head, GFN2-xTB energies$^a$ & 20,802 & 830 & 0.95 & $3\times10^{4}$ & 903 & 0 & 649 & 0/4 & 1048 & -0.69 & -- & --\\
\bottomrule